\pdfoutput=1
\RequirePackage{amsmath}
\documentclass{assets/matterlab}
\usepackage{amsmath,amssymb}
\usepackage{xurl}
\usepackage{array}
\usepackage{colortbl}
\usepackage{acro}
\acsetup{make-links=false, first-style=long-short}
\DeclareAcronym{DFT}{short=DFT, long=density functional theory}
\DeclareAcronym{MLIP}{short=MLIP, long=machine learning interatomic potential}
\DeclareAcronym{HIP}{short=HIP, long=Hessian Interatomic Potentials}
\DeclareAcronym{OMol25}{short=OMol25, long=Open Molecules 2025}
\DeclareAcronym{RMSE}{short=RMSE, long=root-mean-square error}
\DeclareAcronym{SCF}{short=SCF, long=self-consistent field}
\DeclareAcronym{MAE}{short=MAE, long=mean absolute error}
\DeclareAcronym{IRC}{short=IRC, long=intrinsic reaction coordinate}
\DeclareAcronym{RRHO}{short=RRHO, long=rigid-rotor harmonic-oscillator}
\DeclareAcronym{GPU}{short=GPU, long=graphics processing unit}
\DeclareAcronym{FP32}{short=FP32, long=32-bit floating point}
\DeclareAcronym{FP16}{short=FP16, long=16-bit floating point}
\DeclareAcronym{FP64}{short=FP64, long=64-bit floating point}
\DeclareAcronym{BF16}{short=BF16, long=16-bit brain floating point}
\DeclareAcronym{TF32}{short=TF32, long=TensorFloat-32}
\DeclareAcronym{EMA}{short=EMA, long=exponential moving average}
\DeclareAcronym{HVP}{short=HVP, long=Hessian-vector product}
\DeclareAcronym{SLQ}{short=SLQ, long=stochastic Lanczos quadrature}
\DeclareAcronym{RKS}{short=RKS, long=restricted Kohn-Sham}
\DeclareAcronym{UKS}{short=UKS, long=unrestricted Kohn-Sham}
\DeclareAcronym{RFO}{short=RFO, long=rational function optimization}
\DeclareAcronym{P-RFO}{short=P-RFO, long=partitioned rational function optimization}
\DeclareAcronym{PCG}{short=PCG, long=preconditioned conjugate gradient}
\DeclareAcronym{CSR}{short=CSR, long=compressed sparse row}
\DeclareAcronym{OOD}{short=OOD, long=out-of-distribution}
\DeclareAcronym{ZPE}{short=ZPE, long=zero-point energy, long-plural-form=zero-point energies}
\DeclareAcronym{MSE}{short=MSE, long=mean squared error}
\DeclareAcronym{ASE}{short=ASE, long=Atomic Simulation Environment}
\DeclareAcronym{PDB}{short=PDB, long=Protein Data Bank}
\DeclareAcronym{L-BFGS}{short=L-BFGS, long=limited-memory Broyden-Fletcher-Goldfarb-Shanno}
\DeclareAcronym{ZBL}{short=ZBL, long=Ziegler-Biersack-Littmark}
\DeclareAcronym{OOM}{short=OOM, long=out of memory}
\DeclareAcronym{ASR}{short=ASR, long=acoustic sum rule}
\DeclareAcronym{TSR}{short=TSR, long=translational sum rule}

\newcommand{\na}{\textemdash}
\newcommand{\muted}[1]{{\color{paperink!55}\scriptsize #1}}

\renewcommand{\arraystretch}{1.15}
\title{
Scaling Hessian Interatomic Potentials via Self-Distillation
}
\author[1,2]{Andreas Burger}
\author[4,5]{Nikolaj R{\o}nne}
\author[1,2]{Luca Thiede}
\author[3]{Austin H. Cheng}
\author[3]{Abdulrahman Aldossary}
\authornewline[1]{Nandita Vijaykumar}
\author[1,6]{Varinia Bernales}
\author[4,5]{Arghya Bhowmik}
\author[4,5]{Tejs Vegge}
\author[1,2,3,6,7]{Al\'{a}n Aspuru-Guzik}

\affiliation[1]{University of Toronto, Canada}
\affiliation[2]{Vector Institute for Artificial Intelligence, Toronto, Canada}
\affiliation[3]{NVIDIA}
\affiliation[4]{Technical University of Denmark, Kongens Lyngby, Denmark}
\affiliation[5]{CAPeX Pioneer Center for Accelerating P2X Materials Discovery, Kongens Lyngby, Denmark}
\affiliation[6]{Acceleration Consortium, Toronto, Canada}
\affiliation[7]{Canadian Institute for Advanced Research (CIFAR), Toronto, Canada}

\newcommand{\repolink}[1]{\mbox{\footnotesize\href{https://#1}{\texttt{#1}}}}
\metadata{\repolink{github.com/BurgerAndreas/hip-uma}\\\repolink{github.com/BurgerAndreas/hip-orb}\\\repolink{huggingface.co/datasets/andreasburger/HIP-UMA-OMol25}\\\repolink{huggingface.co/datasets/andreasburger/HIP-OrbMol-OMol25}}
\abstract{
Molecular Hessians, the second derivatives of energy, are essential for geometry optimization, vibrational spectra, free energies, and transition-state search.
Yet no method combines accuracy, speed, and chemical breadth.
Semiempirical methods are fast yet inaccurate, whereas automatic differentiation of foundation potentials reaches density functional theory (DFT) accuracy but scales poorly with system size.
Prior Hessian Interatomic Potentials (HIP) provide speed, yet cover only small neutral organics due to the prohibitive cost of generating DFT Hessians at scale.
We find that potentials trained only on energies and forces already yield Hessians more accurate than semiempirical and low-cost DFT methods, so existing potentials can supply both representations and training labels.
We present HIP-UMA and HIP-Orb, which attach equivariant Hessian heads to frozen UMA and OrbMol backbones without altering energies or forces.
To achieve broad chemical coverage, we pretrain on 11 million Hessians generated by automatic differentiation.
Fine-tuning on a few thousand DFT Hessians further reduces error below automatic differentiation.
The resulting HIP models run over $1{,}000\times$ faster than automatic differentiation at 350 atoms, scale past 100{,}000 atoms on one GPU, cut reaction discovery from hours to minutes, and enable second-order protein relaxation and normal-mode analysis where force differentiation runs out of memory.
We release all weights, datasets, and code.
}

\let\oldaddcontentsline\addcontentsline
\renewcommand{\addcontentsline}[3]{}
\begin{document}
\maketitle
\acresetall
\acuse{GPU}

\section{Introduction}
\label{sec:introduction}

Chemical stability, thermodynamics, and reactivity reduce to locating and characterizing stationary points of the potential energy surface. Away from equilibrium, the molecular Hessian, the second derivatives of energy, guides second-order optimizers toward minima and transition states in far fewer steps than forces alone~\citep{cerjan1981,banerjee1985prfo,baker1986,hermes2022sella}. At stationary points, forces vanish and the Hessian becomes the leading term in the local expansion of the energy. Its eigenvalues yield harmonic vibrational frequencies~\citep{wilson1955vibrations} and \ac{RRHO} free energies at minima~\citep{mcquarrie2000statmech,grimme2012rrho}, and identify the reaction coordinate and transition-state rate at saddle points~\citep{eyring1935activated,truhlar1996tst}. Despite this utility, even analytical \ac{DFT} Hessians cost tens of times more than a single-point energy and force calculation~\citep{deglmann2002hessian}, so most geometry and reaction searches rely on quasi-Newton approximations~\citep{bofill1994,schlegel2011optimization,unsleber2020networks,grambow2020reactions}.

Semiempirical methods such as GFN2-xTB and g-xTB~\citep{bannwarth2019gfn2,froitzheim2025gxtb} evaluate Hessians rapidly across the periodic table, yet lack accuracy for quantitative frequencies, free energies, and transition states. \Acp{MLIP} instead approximate \ac{DFT} energies and forces $10^3\times$ to $10^5\times$ faster~\citep{behler2007,schutt2017schnet,batzner2022nequip,batatia2022mace,burger2025dequify,fu2025esen}. Foundation potentials such as UMA~\citep{wood2025uma} and OrbMol~\citep{orbmol,orbmolv2} train on over 100 million structures from \ac{OMol25}~\citep{levine2025omol} across 83 elements, variable charges, open-shell radicals, and metals. Differentiating their forces via automatic differentiation (autograd) yields \ac{DFT}-level second derivatives~\citep{yuan2024hessian}. However, autograd requires $3N$ backward passes ($O(N^2)$ runtime), whereas parallel autograd runs out of memory on even modest molecules (Section~\ref{sec:efficiency}).
% replicates the message-passing graph $3N$ times and

\begin{figure}[tbp]
\centering
\includegraphics[width=\linewidth]{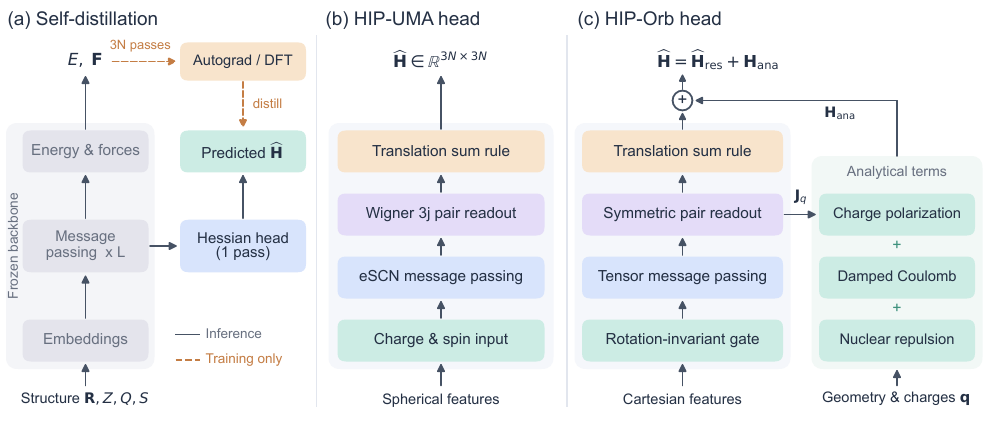}
\caption{Self-distilled Hessian heads on frozen foundation backbones (gray frozen, colored trained). (a) A compact head predicts $\widehat{\mathbf H}$ in one forward pass without altering $E$ or $\mathbf F$, trained on autograd and \ac{DFT} Hessians. (b) Spherical-harmonic HIP-UMA head. (c) Cartesian HIP-Orb head ($O(3)$-equivariant) with analytical nuclear repulsion and Coulomb derivatives (Appendix~\ref{app:architecture_details}, Figure~\ref{fig:architecture_extended}).}
\label{fig:architecture}
\label{fig:architecture_orb_main}
\end{figure}

Direct architectures such as \ac{HIP} predict accurate Hessians in one forward pass~\citep{burger2026hip}, yet remain restricted to narrow chemical domains. Public \ac{DFT} Hessian datasets such as HORM~\citep{cui2025horm} cover only small, neutral, closed-shell molecules of H, C, N, and O. Generating \ac{OMol25} already required six billion CPU hours for energies and forces alone~\citep{levine2025omol}, so computing analytical \ac{DFT} Hessians at the scale of foundation models is prohibitive. Predicting accurate molecular Hessians across broad chemistry in one forward pass therefore remains an open problem.

In this work, we avoid generating million-scale \ac{DFT} Hessian datasets by distilling second derivatives from existing foundation potentials. We freeze each backbone and attach a compact Hessian head to its internal features without altering energies or forces (Figure~\ref{fig:architecture}). Applying this design to both UMA (conservative and equivariant) and OrbMol (faster and non-equivariant) yields HIP-UMA and HIP-Orb and shows that self-distillation works across different backbone families. To scale linearly with system size, each head uses finite interaction cutoffs with built-in rotational and translational symmetries. Pretraining on 11 million autograd Hessians from its own backbone covers chemistry across 83 elements (Figure~\ref{fig:overview}), and a short fine-tuning stage on a few thousand analytical \ac{DFT} Hessians removes the residual curvature errors inherited from training on energies and forces alone.

We first show that autograd Hessians from UMA and OrbMol already outperform semiempirical and low-cost \ac{DFT} baselines across broad chemistry, so they provide reliable pretraining labels (Section~\ref{sec:autograd_dft}). Both distilled heads match their teachers in one forward pass, while \ac{DFT} fine-tuning pushes eigenvalue accuracy beyond autograd (Section~\ref{sec:accuracy}). Direct evaluation cuts Hessian computation from minutes to milliseconds on medium-sized molecules and scales to 200{,}000-atom complexes on one \ac{GPU} (Section~\ref{sec:efficiency}). Paired with batched and sparse solvers, \ac{HIP} accelerates automated reaction discovery and makes second-order relaxation and normal-mode analysis tractable on large proteins (Section~\ref{sec:downstream}). We release all model weights, solvers, and datasets.

\section{Self-Distilled Hessian Interatomic Potentials}
\label{sec:approach}

Second-order simulations such as geometry relaxations, transition-state searches, and vibrational analyses evaluate molecular Hessians repeatedly across diverse structures. For this reason, Hessian models must be both accurate and computationally efficient. We build self-distilled models on two frozen foundation backbones that trade off symmetry and speed, the conservative spherical-harmonic UMA-S-1.2~\citep{wood2025uma} and the faster Cartesian OrbMol-v2~\citep{orbmolv2}. Each backbone yields a purely self-distilled model (HIP-UMA and HIP-Orb) suited for reproducing the frozen energy surface and a \ac{DFT}-refined model (HIP-UMA-DFT and HIP-Orb-DFT) that is our default for downstream applications. Below, we introduce the Hessian head architectures, our two-stage pretraining and fine-tuning procedure, and the autograd and \ac{DFT} datasets constructed for each stage.

\subsection{Hessian Heads on Frozen Foundation Models}
\label{sec:heads}

\textbf{Physical symmetries.}
\label{sec:frozen}
\label{sec:direct}
\label{sec:hessian_head}
\label{sec:architecture}
For $N$ atoms with coordinates $\mathbf R\in\mathbb R^{N\times3}$ and energy $E(\mathbf R)$, the Cartesian Hessian $\mathbf H\in\mathbb R^{3N\times3N}$ consists of $3\times3$ atom-pair blocks $\mathbf H_{ij}=\partial^2 E/\partial\mathbf R_i\partial\mathbf R_j$. We write $\widehat{\mathbf H}$ for a predicted Hessian and $\mathbf H_{\mathrm{AD}}$ for an autograd Hessian. Freezing the backbone and training only a compact head (17.5M parameters for HIP-UMA and 22.7M for HIP-Orb) eliminates $3N$ backward passes and preserves \ac{OMol25} energies and forces without hurting Hessian accuracy (Appendix Table~\ref{tab:ablations}). A valid Hessian must satisfy pair symmetry ($\mathbf H_{ji}=\mathbf H_{ij}^\top$), rotational covariance ($\mathbf H_{ij}\mapsto \mathbf Q\mathbf H_{ij}\mathbf Q^\top$), and the \ac{TSR} ($\sum_j \mathbf H_{ij}=\mathbf 0$). Both heads enforce pair symmetry and set diagonal blocks via $\mathbf H_{ii}=-\tfrac{1}{2}\sum_{j\neq i}(\mathbf H_{ij}+\mathbf H_{ij}^\top)$ in the native equivariant basis of each backbone (Figure~\ref{fig:architecture}), while the rotational torque identity $\mathbf H(\boldsymbol\omega\times\mathbf R)=-\boldsymbol\omega\times\mathbf F$ is supervised during training (Section~\ref{sec:training}).

\textbf{HIP-UMA.}
\label{sec:hip_uma}
UMA-S-1.2 builds on eSEN~\citep{wood2025uma,fu2025esen} and updates spherical-harmonic atom features via eSCN convolutions~\citep{passaro2023escn}. We freeze UMA-S-1.2 on its OMol task, condition on total charge and spin, and run trainable eSCN message-passing blocks. An equivariant readout on a longer-range pair graph, weighted by a radial envelope in inverse distance, then predicts $l=0,1,2$ spherical-harmonic features for each pair. A fixed Wigner $3j$ basis ($1\otimes1=0\oplus1\oplus2$) maps these features to the isotropic, antisymmetric, and symmetric traceless parts of $\mathbf H_{ij}$~\citep{burger2026hip}, guaranteeing rotational covariance (Appendix~\ref{app:architecture_details}).

\textbf{HIP-Orb.}
\label{sec:hip_orb}
OrbMol-v2 uses faster Cartesian message passing trained with random 3D rotation augmentation~\citep{orbmolv2}, so its internal channels mix rotation-invariant scalars with orientation-dependent features. We first downweight orientation-dependent backbone channels based on their rotational variance, then pass the gated features into an $O(3)$-equivariant Cartesian head modeled after TensorNet~\citep{simeon2023tensornet} (Appendix~\ref{app:architecture_details}). Each atom carries a $3\times 3$ matrix and a 3D vector updated by dense matrix products without spherical harmonics or local frames, and an undirected pair readout predicts symmetric residuals $\widehat{\mathbf H}_{\mathrm{res}}$. Because OrbMol-v2 already includes \ac{ZBL} nuclear repulsion and damped Coulomb electrostatics over latent charges $\mathbf q(\mathbf R)$~\citep{orbmolv2}, we add their analytical second derivatives to the learned residual,
\begin{equation}
 \widehat{\mathbf H}_{\mathrm{Orb}}(\mathbf R)
 =\widehat{\mathbf H}_{\mathrm{res}}(\mathbf R)
 +\mathbf H_{\mathrm{ZBL}}(\mathbf R)
 +\mathbf H_{\mathrm{C}}(\mathbf R;\mathbf q)
 +\mathbf H_{\mathrm{pol}}(\mathbf R;\mathbf q,\mathbf J_q),
 \label{eq:coulomb}
\end{equation}
where $\mathbf J_q=\partial \mathbf q/\partial \mathbf R$ denotes predicted short-range charge derivatives. This avoids having the local head relearn short-range repulsion and long-range electrostatics.

\textbf{Scaling to large systems.}
Scaling past the 350-atom limit of \ac{OMol25} introduces \ac{OOD} distances and charges alongside quadratic growth in \ac{GPU} memory. Both heads therefore use graphs with finite cutoffs and smooth radial envelopes (Appendix~\ref{app:range}) and normalize total charge and spin excess by atom count ($Q/N$ and $(S-1)/N$) so conditioning stays well-scaled on large biomolecules. For macromolecules, we evaluate edges in fixed-size chunks to keep peak memory within one \ac{GPU} (Appendix~\ref{app:inference}).

\subsection{Training Objective and \acs{DFT} Fine-Tuning}
\label{sec:training}
\label{sec:training_objective}

\textbf{Pretraining on autograd Hessians.}
Hessian blocks span orders of magnitude between stiff covalent bonds and distant nonbonded pairs that govern low-frequency modes. Standard entrywise \ac{MSE} therefore concentrates gradients on stiff bonds and degrades on soft modes and proteins (Appendix Table~\ref{tab:loss_ablations}). For $N$ atoms with error $\Delta\mathbf H=\widehat{\mathbf H}-\mathbf H_{\mathrm{AD}}$ and mass-weighted error $\Delta\widetilde{\mathbf H}=\mathbf M^{-1/2}\Delta\mathbf H\mathbf M^{-1/2}$, we average per-molecule losses equally across each batch using
\begin{equation}
 \mathcal L_{\mathrm{block}}=
 \frac{1}{N^2}\sum_{i,j=1}^{N}\tfrac{1}{3}\|\Delta\mathbf H_{ij}\|_{\mathrm F},
 \qquad
 \mathcal L_{\mathrm{comp}}=
 \sum_{i,j=1}^{N}\tilde w_{ij}\,\rho(\Delta\mathbf H_{ij})
 +\sum_{k=1}^{K}\mu_k\,\phi\!\big(\|\Delta\widetilde{\mathbf H}\,\mathbf q_k\|_2\big).
 \label{eq:loss}
\end{equation}
For HIP-UMA, $\mathcal L_{\mathrm{block}}$ extends vector $L_2$ force losses~\citep{chanussot2021oc20} to $3\times3$ blocks with unit-norm gradients per block~\citep{burger2026hip}. For HIP-Orb, $\mathcal L_{\mathrm{comp}}$ combines mass-weighted Charbonnier penalties $\tilde w_{ij}\,\rho(\Delta\mathbf H_{ij})$ on each block~\citep{charbonnier1997deterministic} with \ac{HVP} penalties $\phi$~\citep{czarnecki2017sobolev,amin2025distill} along $K=12$ collective motions $\mathbf q_k$. This speeds convergence across stiff and soft modes without eigendecompositions (Appendix~\ref{app:training}, Table~\ref{tab:loss_ablations}).

\textbf{Fine-tuning on \ac{DFT} Hessians.}
Because the frozen backbones were trained only on energies and forces, their autograd Hessians still have residual errors against analytical \ac{DFT} (Section~\ref{sec:autograd_dft}). After pretraining teaches each head chemistry across 83 elements, we fine-tune only the head on a few thousand disjoint \ac{DFT} structures (Section~\ref{sec:datasets}) with \ac{OMol25} autograd replay~\citep{koker2026pft} to correct these errors while keeping broad coverage. On conservative UMA-S-1.2, fine-tuning is insensitive to the choice of objective. We combine a Frobenius loss on the full matrix with \ac{HVP} penalties on the lowest modes, anchored to the pretrained weights by L2-SP regularization~\citep{li2018l2sp,li2025enhancing}. On non-conservative OrbMol-v2, we supervise the vibrational eigenvalues in Eckart coordinates and the rotational torque~\citep{eckart1935,born1954dynamical,barron2019general} through a differentiable projection that enforces translation and rotation sum rules~\citep{eriksson2019hiphive}, so the head refines vibrational frequencies while preserving rotational invariance (Appendix~\ref{app:training}, Table~\ref{tab:loss_ablations}).

\subsection{Datasets}
\label{sec:datasets}
\label{sec:training_data}
\label{sec:labels}
\label{sec:autograd_datasets}

\begin{figure}[tbp]
\centering
\includegraphics[width=\linewidth]{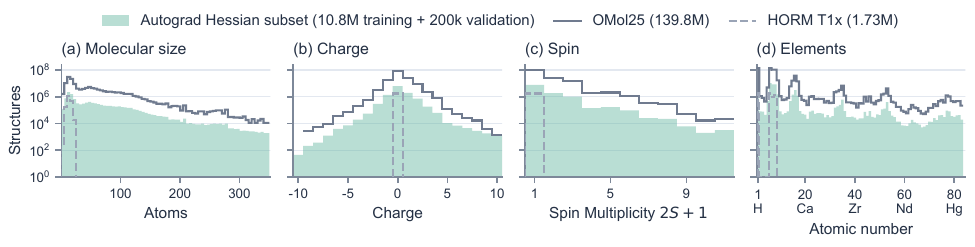}
\caption{Chemical diversity of our 11M autograd Hessian dataset, compared to \ac{OMol25} and the previously largest Hessian dataset HORM \citep{cui2025horm} (Appendix~\ref{app:data}).}
\label{fig:overview}
\end{figure}

To supply labels for both training stages and evaluate generalization, we assemble millions of autograd Hessians across chemical space alongside analytical \ac{DFT} references across molecular sizes. For pretraining, each head trains on autograd Hessians from its own frozen backbone over 10.8 million \ac{OMol25} structures~\citep{levine2025omol}, which span 83 elements, up to 350 atoms, charges from $-10$ to $+10$, and spin multiplicities up to 11 (Figure~\ref{fig:overview}, Appendix Table~\ref{tab:datasets}). We hold out 200{,}000 structures for validation and group all splits by molecular composition so no composition leaks across training, validation, or \ac{DFT} testing. To probe rare chemistries, the validation set oversamples charged species, open-shell radicals, and metal complexes (Appendix~\ref{app:validation_coverage}).

\label{sec:dft_data}
\label{sec:validation}
\label{sec:dft_datasets}
\label{sec:scaling_cohorts}
For \ac{DFT} fine-tuning and evaluation, we compute analytical $\omega$B97M-D4/def2-TZVPD Hessians~\citep{mardirossian2016wb97mv,caldeweyher2019d4,rappoport2010def2d} on unrelaxed \ac{OMol25} geometries. We substitute D4 for \ac{OMol25}'s VV10 dispersion because ORCA~\citep{orca2022} lacks analytical VV10 Hessians. Fine-tuning uses 3{,}451 disjoint structures, and held-out testing uses 895 structures after filtering outliers with extreme charges or unstable spins (full 1{,}018-structure results in Appendix~\ref{app:reasonable_chemistry}). To test size extrapolation past 350 atoms, we add 36 molecules (100 to 140 atoms) with analytical \ac{DFT} Hessians, 72 clusters up to 675 atoms with finite-difference \ac{DFT} \acp{HVP} probes, and 52 \ac{OOD} \ac{PDB} proteins up to 14{,}724 atoms evaluated against \acp{HVP} of the frozen backbones (Appendix~\ref{app:data}).

\section{Results}
\label{sec:results}
\FloatBarrier

\subsection{Accuracy of Autograd Hessians}
\label{sec:autograd_dft}

Our self-distillation strategy assumes that foundation potentials trained only on energies and forces already yield accurate \ac{DFT} Hessians. We test this by comparing autograd Hessians from UMA-S-1.2 and OrbMol-v2 against analytical \ac{DFT} on the held-out test set, alongside semiempirical GFN2-xTB~\citep{bannwarth2019gfn2}, g-xTB~\citep{froitzheim2025gxtb}, and cheaper \ac{DFT} baselines B3LYP-D3(BJ)/def2-SVP and r2SCAN-3c (Table~\ref{tab:hessian_accuracy}, Figure~\ref{fig:efficiency}a, Appendix~\ref{app:metrics} and~\ref{app:reference_accuracy}). Both foundation potentials beat all four baselines on every metric. UMA-S-1.2 and OrbMol-v2 cut median relative Frobenius error roughly $20\times$ below GFN2-xTB and $3\times$ below r2SCAN-3c, and the same advantage holds against AIMNet2-NSE~\citep{anstine2025aimnet2} and finite-difference references (Appendix Figure~\ref{fig:reference_baselines}). Autograd Hessians from frozen foundation potentials are therefore accurate enough to act as pretraining labels.

% Main accuracy table. All entries are medians over structures (correct negative count: percentage of structures).
% DFT block: data/hip_accuracy/dft1078_per_structure_metrics.parquet
%   Rows from tools/build_dft_tables.py (values: data/hip_accuracy/dft_table_values.json). Reference Hessians are
%   translation sum-rule corrected. Subsets use the recorded spin multiplicity.
%   895-structure set: reasonable_chemistry (Appendix app:reasonable_chemistry). Full 1,017-structure set and
%   subset baselines: tables/accuracy_subsets.tex.
% Autograd block: eval_hessians/results/val200k/{uma,orb,orb_dft}
%   (HIP-UMA: hip_uma; HIP-UMA-DFT: hip_uma_dft; HIP-Orb: hip_orb;
%    HIP-Orb-DFT: hip_orb_dft), 200,000 structures each.
\begin{table}[t]
\centering\scriptsize
\renewcommand{\arraystretch}{1.12}
\setlength{\tabcolsep}{2.2pt}
\caption{Median Hessian accuracy in the mass-weighted Eckart basis against $\omega$B97M-D4/def2-TZVPD on the held-out test set (left) and autograd of the frozen potential on the validation set (right). Eigenvalue \acp{MAE} are in eV/(\AA$^2$\,amu) and best values are bold
% (Appendix Tables~\ref{tab:accuracy_subsets} and~\ref{tab:orb_cart_v2_ablation})
.}
\label{tab:hessian_accuracy}
\begin{NiceTabular*}{\textwidth}{@{\extracolsep{\fill}}lcccccccc@{}}
\toprule
& \multicolumn{4}{c}{\acs{DFT} reference ($n = 895$)} & \multicolumn{4}{c}{Autograd val. ($n = 200\text{k}$)}\\
\cmidrule(lr){2-5}\cmidrule(l){6-9}
Method & RelFrob $\downarrow$ & Eig.\ \acs{MAE} $\downarrow$ & $|\cos \mathbf{v}_1|$ $\uparrow$ & Neg.\ (\%) $\uparrow$ & RelFrob $\downarrow$ & Eig.\ \acs{MAE} $\downarrow$ & $|\cos \mathbf{v}_1|$ $\uparrow$ & Neg.\ (\%) $\uparrow$\\
\midrule
GFN2-xTB & 0.10 & 0.72 & 0.867 & 28.9 & \na & \na & \na & \na\\
g-xTB & 0.048 & 0.24 & 0.960 & 32.5 & \na & \na & \na & \na\\
B3LYP-D3/SVP & 0.054 & 0.43 & 0.924 & 9.3 & \na & \na & \na & \na\\
r2SCAN-3c$^*$ & 0.015 & 0.12 & 0.969 & 13.4 & \na & \na & \na & \na\\
\midrule
UMA-S-1.2 (autograd) & \textbf{0.0043} & 0.037 & \textbf{0.998} & 50.7 & \na & \na & \na & \na\\
OrbMol-v2 (autograd) & 0.0052 & 0.040 & 0.997 & 50.6 & \na & \na & \na & \na\\
\midrule
\rowcolor{mintbg} HIP-UMA & 0.0056 & 0.036 & 0.984 & 42.2 & \textbf{0.0039} & \textbf{0.012} & 0.993 & 31.4\\
\rowcolor{mintbg} HIP-UMA-DFT & 0.0047 & 0.017 & 0.985 & 46.7 & 0.0050 & 0.035 & 0.990 & 20.4\\
\rowcolor{mintbg} HIP-Orb & 0.0059 & 0.040 & 0.989 & 45.3 & \textbf{0.0039} & 0.014 & \textbf{0.996} & \textbf{38.5}\\
\rowcolor{mintbg} HIP-Orb-DFT$^\dagger$ & 0.0046 & \textbf{0.015} & 0.993 & \textbf{56.9} & 0.0053 & 0.040 & 0.995 & 27.0\\
\bottomrule
\end{NiceTabular*}
\par\vspace{3pt}
\begin{minipage}{\linewidth}\scriptsize
$^*$890 of 895 converged. B3LYP-D3/SVP denotes B3LYP-D3(BJ)/def2-SVP. $^\dagger$Includes projection (Appendix Table~\ref{tab:orb_cart_v2_ablation}).
\end{minipage}
\end{table}

\subsection{Accuracy of \acs{HIP}}
\label{sec:accuracy}
\label{sec:autograd_agreement}
\label{sec:evaluation}

\begin{figure}[!tb]
\centering
\includegraphics[width=\linewidth]{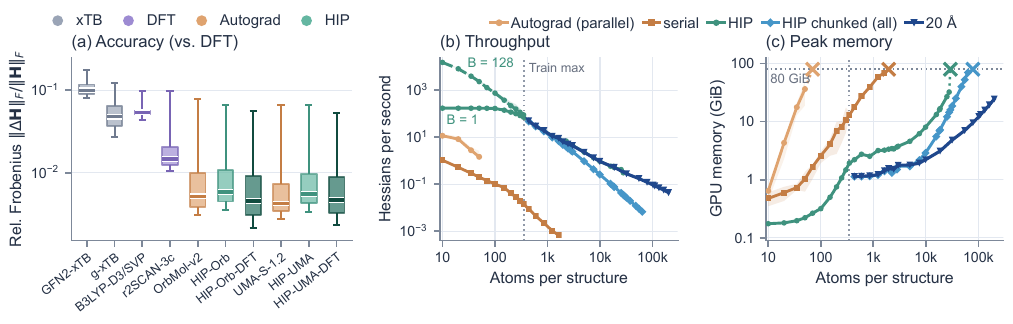}
\caption{Per-structure relative Frobenius error against analytical \ac{DFT} on the held-out test set (a, interquartile boxes, 5th to 95th percentile whiskers, and medians), alongside throughput (b) and peak memory at batch size 1 (c) of HIP-UMA versus UMA-S-1.2 autograd on one H100 \ac{GPU} (min-max bands across \ac{OMol25}). HIP-UMA with a 20\,\AA{} cutoff matches autograd accuracy, outperforms semiempirical and low-cost \ac{DFT} baselines, and scales past 200{,}000 atoms (Appendices~\ref{app:reference_accuracy} and~\ref{app:inference}).}
\label{fig:efficiency}
\end{figure}

\textbf{Agreement with autograd and \acs{DFT}.}
Having verified autograd Hessians from both foundation potentials, we evaluate \ac{HIP} on the held-out \ac{DFT} test set and the autograd validation set (Table~\ref{tab:hessian_accuracy}, Figure~\ref{fig:efficiency}a). Purely self-distilled HIP-UMA and HIP-Orb reproduce the autograd Hessians of their frozen potentials and outperform every semiempirical and low-cost \ac{DFT} baseline without any \ac{DFT} Hessian labels. Lightweight \ac{DFT} fine-tuning with autograd replay then halves the eigenvalue \ac{MAE} for both families, placing HIP-UMA-DFT and HIP-Orb-DFT more than $2\times$ below autograd while keeping broad chemical coverage. On vibrational thermochemistry, HIP-Orb-DFT halves median frequency error relative to OrbMol-v2 autograd and cuts \ac{ZPE} error sevenfold, while vibrational free-energy error falls by half because quasi-\ac{RRHO} entropy depends logarithmically on soft modes (Appendix Table~\ref{tab:orb_cart_v2_ablation}).

\textbf{Open-shell chemistry and symmetries.}
On the open-shell subset, autograd error of the base models rises four- to fivefold over closed-shell singlets due to spin sensitivity, yet both \ac{DFT}-refined heads still beat autograd and also improve over autograd on outlier structures (Appendix Table~\ref{tab:accuracy_subsets}). On broken-symmetry singlets, switching between restricted and unrestricted \ac{DFT} shifts frequencies by 62\,cm$^{-1}$ and limits agreement whenever the reference electronic state is ambiguous (Appendix~\ref{app:scf_charge_spin}). Confirming the architectural symmetries in Section~\ref{sec:heads}, HIP-Orb adds no rotational variance beyond frozen OrbMol-v2, and the sum-rule projection enforces translational invariance to numerical tolerance (Appendix Tables~\ref{tab:symmetry} and~\ref{tab:ablations}).

\begin{figure}[!tb]
\centering
\includegraphics[width=\linewidth]{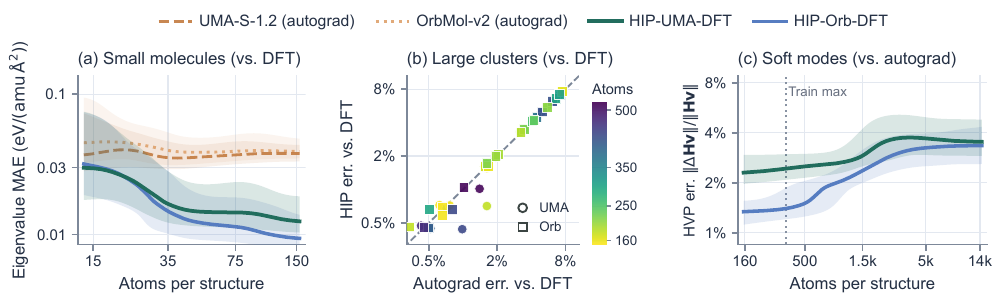}
\caption{Hessian accuracy across molecular size. (a) Eigenvalue \ac{MAE} versus analytical \ac{DFT} (smoothed medians and interquartile bands). (b) \ac{HVP} error on random probes against finite-difference \ac{DFT} for \ac{HIP} versus autograd on large clusters, colored by atom count. (c) \ac{HVP} error on soft modes against autograd across clusters and proteins up to 14{,}724 atoms. \ac{HIP} matches autograd larger than seen during training \ac{OMol25} (dotted line in c, Appendix~\ref{app:data}, Figure~\ref{fig:small_mol_metrics_vs_size}, Table~\ref{tab:an100_accuracy}).}
\label{fig:accuracy_vs_size}
\end{figure}

\textbf{Extrapolation to larger clusters and proteins.}
To test whether finite cutoffs and size-normalized conditioning hold past the training sizes in \ac{OMol25}, we evaluate accuracy across four orders of magnitude in system size (Figure~\ref{fig:accuracy_vs_size}). On molecules with analytical \ac{DFT} Hessians (Figure~\ref{fig:accuracy_vs_size}a), larger structures are less strained and have lower relative Frobenius error for all models. Autograd from potentials trained only on energies and forces still has a residual eigenvalue error across sizes, whereas \ac{DFT} fine-tuning reduces it and brings \ac{HIP} $3\times$ to $4\times$ below autograd on the largest molecules (Appendix Figure~\ref{fig:small_mol_metrics_vs_size}, Table~\ref{tab:orb_cart_v2_ablation}). On large clusters evaluated against finite-difference \ac{DFT} (Figure~\ref{fig:accuracy_vs_size}b), both \ac{HIP}-DFT heads track their autograd teachers along the parity line across sizes up to 513 atoms (Appendix Table~\ref{tab:an100_accuracy}). On soft collective modes across clusters and \ac{OOD} proteins up to 14{,}724 atoms (Figure~\ref{fig:accuracy_vs_size}c, Appendix Table~\ref{tab:ablations}), median \ac{HVP} error against autograd stays near 2\% to 3\%. Heads with finite cutoffs therefore generalize from small molecules to macromolecules without loss of accuracy.

\subsection{Computation Time and Memory Use}
\label{sec:efficiency}

\textbf{Small and medium molecules.}
Accurate Hessians expand chemical simulation only if they can be computed quickly and fit in memory (Figure~\ref{fig:efficiency}b and~c, Appendix Figure~\ref{fig:efficiency_orb}, Appendix~\ref{app:inference}). On one NVIDIA H100 \ac{GPU}, parallel autograd runs \acl{OOM} even on modest molecules, leaving serial autograd as the only baseline for larger systems. At 350 atoms, HIP-UMA and HIP-Orb run $4{,}900\times$ and $1{,}200\times$ faster than serial autograd with $4\times$ to $7\times$ less memory (Appendix~\ref{app:inference}). For a 50-step optimization at 350 atoms, Hessian evaluation drops from nearly one hour to under two seconds.

\textbf{Macromolecular scaling.}
On larger biomolecules, serial UMA-S-1.2 autograd takes 25\,min near 1{,}600 atoms before running \acl{OOM}. With edge chunking and the 20\,\AA{} interaction cutoff, HIP-UMA removes quadratic memory growth and evaluates the 200{,}662-atom human 26S proteasome in 23\,s on one 80\,GB \ac{GPU} (Appendix~\ref{app:inference}). Macromolecular Hessians can therefore be computed in seconds on a single device.

\subsection{Downstream Applications}
\label{sec:downstream}
\label{sec:reaction_discovery}
\label{sec:macromolecules}

\begin{figure}[tbp]
\centering
\includegraphics[width=\linewidth]{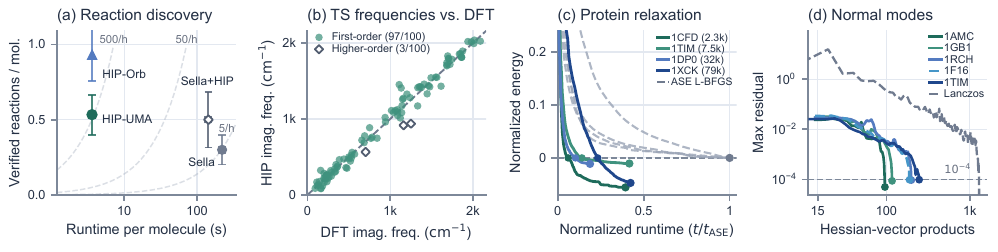}
\caption{Downstream reaction discovery and macromolecular applications on one \ac{GPU}. (a) Single-ended reaction discovery on Matched-30 ($\pm 1$ SE bars). (b) Analytical \ac{DFT} versus HIP-UMA-DFT imaginary frequencies on 100 verified saddles without re-optimization. (c) Normalized protein relaxation trajectories for HIP-L-BFGS versus \acs{ASE} \acs{L-BFGS} (dashed). (d) HIP-Davidson normal-mode convergence across five proteins versus unpreconditioned Lanczos on 1AMC (Appendices~\ref{app:reaction_discovery} to~\ref{app:large_nma}).}
\label{fig:downstream}
\end{figure}

Because \ac{HIP} combines \ac{DFT}-level accuracy with fast inference and low memory use, we next evaluate its utility for locating and characterizing stationary points across reaction discovery and protein modeling (Figure~\ref{fig:downstream}).

\textbf{High-throughput reaction discovery.}
Single-ended reaction discovery starts from a reactant alone, locates transition states, verifies connectivity with bidirectional \ac{IRC} paths, and computes quasi-\ac{RRHO} barriers~\citep{grimme2012rrho}. On held-out \ac{OMol25} molecules (Scale-600 and Matched-30), we compare Sella~\citep{hermes2022sella} against \ac{GPU}-batched solvers driven by HIP-UMA-DFT and HIP-Orb-DFT under identical seeds and thresholds (Figure~\ref{fig:downstream}a, Appendix~\ref{app:reaction_discovery}). Supplying \ac{HIP} Hessians to Sella accelerates saddle search, yet total runtime barely improves because validation and \ac{IRC} stay serial. Batching all stages on the \ac{GPU} removes that overhead, raising \ac{IRC} convergence on Matched-30 from 42\% to 96\% where Sella fails on internal coordinates during bond breaking and on torsional saddles. Across Scale-600, Batched HIP-UMA-DFT runs $76\times$ faster than Sella and discovers 58\% more verified unique reactions with lower median barriers. Swapping in Cartesian HIP-Orb-DFT without retuning discovers more reactions in every size bin, exceeding 1{,}000 verified reactions per \ac{GPU}-hour on one A100, over $200\times$ above serial Sella on an H100. Without re-optimization, both UMA-S-1.2 autograd and analytical \ac{DFT} confirm 97\% of checked HIP-UMA-DFT transition states as first-order saddles with sub-kcal/mol barrier errors, while OrbMol-v2 autograd confirms 99\% for HIP-Orb-DFT and 100\% for distilled HIP-Orb (Figure~\ref{fig:downstream}b, Appendix Table~\ref{tab:reaction_discovery}).

\textbf{Large-protein geometry optimization.}
Sparse Hessians from \ac{HIP} also enable second-order methods on proteins far above the memory limit of UMA-S-1.2 autograd, where standard relaxation relies on first-order \ac{L-BFGS}. Our HIP-L-BFGS solver preconditions \ac{RFO} with a sparse HIP-UMA-DFT Hessian while taking energies and forces from frozen UMA-S-1.2~\citep{liu1989lbfgs,banerjee1985prfo,dauphin2014sfn}, so every converged point is a true minimum of UMA-S-1.2 (Figure~\ref{fig:downstream}c, Appendix Table~\ref{tab:large_relaxation}). Across six converged proteins, HIP-L-BFGS crosses the final energy of \ac{ASE} \ac{L-BFGS} $6\times$ to $16\times$ faster and escapes shallow barriers to locate 2 to 9\,eV deeper minima on five targets. On four larger complexes up to 78{,}530 atoms, it beats multi-hour \ac{ASE} runs $3\times$ to $10\times$ faster (Appendix~\ref{app:large_relaxation}).

\textbf{Preconditioned normal-mode analysis.}
Individual low-frequency modes are more sensitive to Hessian error than optimization steps, so normal modes from HIP-UMA-DFT alone produce spurious imaginary modes on equilibrium proteins due to small non-integrable discrepancies with the frozen forces. To recover converged modes of UMA-S-1.2, we precondition Davidson iteration~\citep{davidson1975,olsen1990} with the sparse HIP-UMA-DFT Hessian using finite-difference UMA \acp{HVP} (Figure~\ref{fig:downstream}d, Appendix Table~\ref{tab:large_nma}). Across five benchmark proteins, HIP-Davidson matches autograd frequencies within 0.002\,cm$^{-1}$ with 1.000 subspace overlap and the same number of imaginary modes, running $4\times$ to $11\times$ faster where autograd fits in memory. Above the autograd memory limit, HIP-Davidson converges 1TIM\_AB in roughly 1\% of its modes, whereas unpreconditioned Lanczos stalls on every protein larger than 1AMC (harmonic thermodynamics via \acl{SLQ}~\citep{ubaru2017slq,hutchinson1989} in Appendix~\ref{app:large_thermo}, Table~\ref{tab:large_thermo_calorimetry}). \ac{HIP} therefore makes second-order optimization, saddle search, and vibrational analysis tractable across molecular scales.

\section{Related Work}
\label{sec:related}
\label{sec:related_work}

\textbf{Hessians from \acp{MLIP}.}
Differentiable \acp{MLIP} yield autograd Hessians to accelerate transition-state search~\citep{yuan2024hessian} and regularize training~\citep{rodriguez2025hessian,amin2025distill}. Local sparse derivatives improve scaling on short-range architectures~\citep{thiede2026sparse}, yet autograd remains costly for message-passing foundation models. Direct heads predict Hessians without backward differentiation~\citep{domenichini2023hessian,zou2023qm9s,li2026senk,burger2026hip}, yet prior models train only on \ac{DFT} Hessians of small molecules. We pair equivariant spherical-harmonic and Cartesian heads with frozen foundation backbones to achieve \ac{DFT} accuracy, inference efficiency, and generalization across broad chemistry.

\textbf{Hessian datasets.}
Prior \ac{DFT} Hessian datasets cover small organic molecules at equilibrium~\citep{hessianqm9,zou2023qm9s,yuan2025qme14s} or along reaction paths~\citep{rodriguez2025hessian,cui2025horm,brunken2026mlip}, while the largest prior collection uses semiempirical GFN2-xTB labels on 9.6M Transition1x structures~\citep{yin2026himlip}. Self-distilling Hessians from foundation models matches that scale with far higher accuracy against \ac{DFT} across \ac{OMol25} chemistry (Appendix~\ref{app:related}, Table~\ref{tab:hessian_datasets}).

\textbf{Hessian distillation and ML reaction search.}
Recent work distills second-order derivatives into potentials to improve spectra and phonons~\citep{amin2025distill,gonnheimer2025hessians,loew2025phonons,koker2026pft}. We invert that direction, distilling Hessians from a frozen backbone into a fast head without modifying the potential. In reaction discovery~\citep{grambow2020reactions,unsleber2020networks,hermes2022sella,marks2026ts}, pairing \ac{HIP} with batched \ac{GPU} solvers removes the cost of serial Hessian evaluation across search, verification, and thermochemistry.

\section{Limitations}
\label{sec:limitations}

Because \ac{HIP} predicts Hessians separately from frozen energies and forces, its output is not the analytical second derivative of the potential energy surface. In geometry optimization and transition-state search, this non-integrability does not hinder convergence because the underlying frozen potential still determines the stationary point and the Hessian acts purely as a preconditioner. For vibrational spectroscopy and thermochemistry, however, small discrepancies between the predicted Hessian and the frozen forces can perturb low-frequency modes unless paired with preconditioned subspace iteration (Section~\ref{sec:downstream}). Fine-tuning on \ac{DFT} Hessians also improves \ac{DFT} eigenvalues at a small cost to agreement with autograd.

Both heads inherit the isolated-molecule domain of \ac{OMol25}, so condensed-phase solids, surfaces, and biomolecules in explicit solvent require distilling periodic or solvated backbones. Cutoffs truncate long-range Hessian couplings beyond the cutoff radius. Accuracy on open-shell radicals and transition-metal complexes remains limited by the frozen potentials, and broken-symmetry singlets depend on the choice of restricted versus unrestricted \ac{DFT} references (Appendix~\ref{app:scf_charge_spin}). Finally, analytical \ac{DFT} Hessian references are tractable only for smaller unrelaxed molecules, so validation on larger systems relies on finite-difference \ac{DFT} probes or experimental data (Appendices~\ref{app:data} and~\ref{app:large_thermo}).

% Previous Limitations:
% Because \ac{HIP} predicts Hessians separately from frozen energies and forces, its output is not the analytical second derivative of the potential energy surface. In geometry optimization and transition-state search, this non-integrability does not hinder convergence because the underlying frozen potential still determines the stationary point. For vibrational spectroscopy and thermochemistry, however, small discrepancies between the predicted Hessian and the frozen forces can perturb low-frequency modes. Fine-tuning on \ac{DFT} Hessians also improves \ac{DFT} eigenvalues at a small cost to agreement with autograd.
%
% Both heads inherit the isolated-molecule domain of \ac{OMol25}, so condensed-phase solids, surfaces, and biomolecules in explicit solvent require training. Accuracy on open-shell radicals and transition-metal complexes remains limited by the frozen potentials, and broken-symmetry singlets depend on the choice of restricted versus unrestricted \ac{DFT} references (Appendix~\ref{app:scf_charge_spin}). Finally, analytical \ac{DFT} Hessian references are tractable only for smaller unrelaxed molecules, so validation on larger systems relies on finite-difference \ac{DFT} probes or experimental data (Appendices~\ref{app:data} and~\ref{app:large_thermo}).

\section{Discussion and Conclusion}
\label{sec:discussion}

Training foundation potentials on energies and forces across over a hundred million diverse structures implicitly yields accurate \ac{DFT} Hessians, even in non-conservative architectures. Self-distilling those derivatives into a compact head on the frozen backbone, then refining on a few thousand \ac{DFT} structures, improves accuracy beyond the teacher's own autograd in one forward pass.

Extending self-distillation to periodic and solvated foundation models will bring direct Hessian prediction to phonons, elastic tensors, and heterogeneous catalysis. At the same time, richer analytical \ac{DFT} benchmarks are needed for open-shell metal complexes and biomolecular assemblies. Reducing Hessian prediction to the cost of a force evaluation places second-order exploration of stationary points on the same computational footing as first-order dynamics.

% Previous Discussion and Conclusion:
% Our central finding is that foundation potentials trained solely on energies and forces already encode accurate \ac{DFT} Hessians across broad chemistry. Distilling those Hessians into a frozen backbone's own representation space, then refining on a few thousand \ac{DFT} Hessians, turns second-order derivatives from an expensive post-processing step into a millisecond forward pass that scales to macromolecules.
%
% Extending this self-distillation approach to periodic foundation models will bring direct Hessian prediction to phonons, elastic tensors, and heterogeneous catalysis. Alongside broader analytical \ac{DFT} Hessian benchmarks for open-shell metal complexes and biomolecules, these advances point toward widespread second-order modeling across chemistry and structural biology.

\section*{Data and Code Availability}

Autograd datasets are released at \url{https://huggingface.co/datasets/andreasburger/HIP-UMA-OMol25} under the FAIR Chemistry License v1 and \url{https://huggingface.co/datasets/andreasburger/HIP-OrbMol-OMol25} under Apache 2.0, alongside \ac{DFT} validation Hessians (CC BY 4.0). Model checkpoints and training code are available at \url{https://github.com/BurgerAndreas/hip-uma} under MIT and \url{https://github.com/BurgerAndreas/hip-orb} under Apache 2.0, and solvers for geometry optimization and transition-state search are available at \url{https://github.com/BurgerAndreas/HIPO} under MIT.

\section*{Acknowledgements}

We are thankful for funding by the Pioneer Center for Accelerating P2X Materials Discovery (CAPeX), DNRF grant number P3.
A.A.-G. thanks Anders G. Frøseth for his generous support.
A.B. acknowledges support from the NSERC-Alliance grant ALLRP 587.
% A.B. and L.T. acknowledge the AIST support to the Matter lab for the project titled "SIP project - Quantum Computing".
% A.B. is thankful for support through the Google NSERC IRC award.
% L.T. thanks the NSERC for the support through the Discovery Grant.
%
% This work was supported by NVIDIA.
% We also thank the  NVIDIA compute infrastructure and cluster operations teams for providing and supporting  the compute resources used for our experiments.
%
This research is part of the University of Toronto's Acceleration Consortium, which receives funding from the CFREF-2022-00042 Canada First Research Excellence Fund.
% Computations were performed on the Acceleration Consortium AMD Tacozoid cluster.
Resources used in preparing this research were provided, in part, by the Province of Ontario, the Government of Canada through CIFAR, and companies sponsoring the Vector Institute.
This research was enabled in part by the Digital Research Alliance of Canada (\url{https://www.alliancecan.ca}).

\bibliographystyle{assets/plainnat}
\bibliography{references}

\clearpage
\let\addcontentsline\oldaddcontentsline
\appendix
\setcounter{tocdepth}{2}
\renewcommand{\contentsname}{Appendix Table of Contents}
\addto\captionsenglish{\renewcommand{\contentsname}{Appendix Table of Contents}}
\tableofcontents
\clearpage
\section{Extended Related Work}
\label{app:related}
\FloatBarrier

Table~\ref{tab:hessian_datasets} compares our datasets with existing molecular Hessian datasets. Equilibrium datasets~\citep{domenichini2023hessian,hessianqm9,zou2023qm9s,yuan2025qme14s,khan2024vqm24} cover optimized small molecules. Reactive datasets~\citep{rodriguez2025hessian,cui2025horm,brunken2026mlip} cover minima, transition states, and reaction paths. HORM is the largest public \ac{DFT} Hessian dataset, with 1.84 million Hessians of molecules with up to ten heavy atoms. Yin et al.~\citep{yin2026himlip} recompute 11.3 million reaction-path structures with GFN2-xTB. All of these datasets contain small molecules, and none contains transition-metal complexes or open-shell species.

Our autograd dataset spans the chemistry of \ac{OMol25} across 83 elements, charges from $-10$ to $+10$, spin multiplicities from 1 to 11, and molecules with up to 350 atoms. Its labels come from foundation models whose relative Frobenius errors against \ac{DFT} are roughly $20\times$ lower than GFN2-xTB (Section~\ref{sec:autograd_dft}). Our \ac{DFT} test set is smaller, yet extends analytical \ac{DFT} Hessians to transition-metal complexes, open-shell species, diverse charges, and larger molecules. Only Brunken et al.~\citep{brunken2026mlip} use a comparable level of theory, for organic molecules with up to 31 atoms, and their Hessians are not public. Our benchmark is the largest public collection of Hessians computed with a range-separated hybrid meta-generalized gradient approximation functional or higher-level method.

\begin{table}[tbp]
\centering\scriptsize
\setlength{\tabcolsep}{3pt}
\renewcommand{\arraystretch}{1.15}
\caption{Comparison of molecular Hessian datasets across dataset size, electronic-structure level, geometry sampling, and chemical scope. Our autograd and \ac{DFT} datasets extend Hessian coverage from small neutral organic molecules to 83 elements, charged and open-shell species, transition-metal complexes, and systems up to 350 atoms.}
\label{tab:hessian_datasets}
\begin{tabular}{@{}>{\raggedright\arraybackslash}p{.19\linewidth}>{\raggedright\arraybackslash}p{.14\linewidth}>{\raggedright\arraybackslash}p{.19\linewidth}>{\raggedright\arraybackslash}p{.19\linewidth}>{\raggedright\arraybackslash}p{.23\linewidth}@{}}
\toprule
Dataset & Hessians & Level of theory & Geometries & Chemistry\\
\midrule
Domenichini and Dellago~\citep{domenichini2023hessian} & 6{,}810 & B3LYP/cc-pVDZ & Equilibrium & QM7 molecules (H, C, N, O, S), $\le$7 heavy atoms\\
Hessian QM9~\citep{hessianqm9} & 41{,}645 $\times$ 4 & $\omega$B97X/6-31G* & Equilibrium, vacuum and 3 implicit solvents & H, C, N, O, $\le$9 heavy atoms\\
QM9S~\citep{zou2023qm9s} & 133{,}885 & B3LYP/def-TZVP & Equilibrium & H, C, N, O, F, $\le$9 heavy atoms\\
QMe14S~\citep{yuan2025qme14s} & 186{,}102 equilibrium, $\approx$600{,}000 dynamics & B3LYP/TZVP & Equilibrium and molecular dynamics & 14 elements, small organic molecules\\
VQM24~\citep{khan2024vqm24} & $\approx$577{,}000$^{a}$ & $\omega$B97X-D3/cc-pVDZ & Equilibrium & 9 p-block elements, $\le$5 heavy atoms, neutral, closed shell\\
Rodriguez et al.~\citep{rodriguez2025hessian} & 35{,}087 & $\omega$B97X-D/6-31G(d) & Minima and transition states & H, C, N, O\\
HORM~\citep{cui2025horm} & 1{,}836{,}206 & $\omega$B97X/6-31G(d) & Reaction paths & H, C, N, O, $\le$10 heavy atoms\\
Brunken et al.~\citep{brunken2026mlip} & $\approx$51{,}000$^{b}$ & $\omega$B97M-V/def2-TZVPD & SPICE, reaction paths, minima, and transition states & H, C, N, O, $\le$31 atoms\\
T1x-xTB-Hess~\citep{yin2026himlip} & $\approx$9.6 million & GFN2-xTB & Reaction paths & H, C, N, O, $\le$7 heavy atoms\\
HORM-xTB-Hess~\citep{yin2026himlip} & $\approx$1.7 million & GFN2-xTB & Reaction paths & H, C, N, O, $\le$10 heavy atoms\\
\midrule
Autograd (this work) & 11 million per model & UMA-S-1.2, OrbMol-v2 & \acs{OMol25} structures & 83 elements, charges $-10$ to $+10$, multiplicities 1 to 11, 2 to 350 atoms\\
\acs{DFT} (this work) & 1{,}018 valid (895 primary test, 1{,}078 completed) & $\omega$B97M-D4/def2-TZVPD & Held-out \acs{OMol25} structures & Five \acs{OMol25} domains incl.\ metal complexes, charges $-10$ to $+7$, multiplicities 1 to 11, 4 to 175 atoms\\
\bottomrule
\end{tabular}
\par\vspace{2pt}
\begin{minipage}{\linewidth}\scriptsize
Counts marked $\approx$ are approximate values reported by the source or estimated from its sampling protocol. $^{a}$Releases vibrational frequencies and normal modes rather than confirmed full Hessian matrices. $^{b}$Not publicly released.
\end{minipage}
\end{table}

\section{Training Details and Hyperparameters}
\label{app:training}

In both training stages, we update only the added Hessian head while keeping the foundation-model parameters and buffers frozen in evaluation mode. Table~\ref{tab:hyperparameters} summarizes the architecture and training hyperparameters for both \ac{HIP} families. Self-distilled HIP-UMA trains for 2{,}000{,}000 steps and self-distilled HIP-Orb trains for 1{,}000{,}000 steps on 10.8 million \ac{OMol25} autograd structures with no \ac{DFT} Hessians. The default checkpoints (HIP-UMA-DFT and HIP-Orb-DFT) add \ac{DFT} fine-tuning with autograd replay on 3{,}451 analytical \ac{DFT} structures disjoint from the 1{,}078-structure test benchmark. Both default checkpoints evaluate \ac{EMA} head weights.
% Verified against checkpoint configs (hip-uma, hip-orb feat/pure-cartesian-v2 config.json)
% and DFT fine-tuning configs (hip-uma-dft, submit_cart_v2_polish_eval.py rw012_eig135).
\begin{table}[p]
\centering\footnotesize
\setlength{\tabcolsep}{3pt}
\caption{Architecture and two-stage training hyperparameters for HIP-UMA and Cartesian HIP-Orb. Neither family alters backbone energies or forces.}
\label{tab:hyperparameters}
\begin{tabular}{@{}l>{\centering\arraybackslash}p{.34\linewidth}>{\centering\arraybackslash}p{.35\linewidth}@{}}
\toprule
Setting & HIP-UMA & HIP-Orb (Cartesian)\\
\midrule
Frozen backbone & UMA-S-1.2 & OrbMol-v2 (last 3 GNS layers + edges)\\
Representation & Spherical harmonics (eSCN) & Cartesian rank $\le 2$ ($1\oplus3\oplus5$, $1^-$)\\
Backbone purity gating & \na & Peter-Weyl $SO(3)$ (64 mols $\times$ 16 rots, slope 4.0)\\
Hessian graph & 12\,\AA{} message, 20\,\AA{} readout & 7\,\AA{} msg, 12\,\AA{} readout, 6\,\AA{} charge-flux\\
Analytical physics terms & \na & \acs{ZBL} (\acs{FP64}), damped Coulomb, charge-flux pol.\\
Sum-rule invariance & Structural \acs{ASR} & Structural \acs{ASR} (+ optional rigid-body proj.)\\
Charge and spin conditioning & Intensive ($Q/N$, $(S-1)/N$) & Intensive $Q/N$, $(S-1)/N$, centered $\phi_i$, $\mathbf{E}_i$, $e_{\mathrm{atom}}$\\
Trainable head parameters & 17{,}527{,}394 & 22{,}665{,}061\\
Feature / readout width & 256 / 512 (FFN) & 256 ($N\times 12\times 256$) / 512 (undirected readout)\\
Added layers & 2 eSCN blocks & 3 Cartesian message blocks\\
Radial basis & Gaussian (12\,\AA{}), $1/r$ (20\,\AA{}) & Bessel + $1/(1+(r/s)^2)$ + $\log(1+r)$\\
Readout decay envelope & $1/(1+(r/6)^3)$ & $1/(1+(r/3.5)^3)$ $\cdot$ quintic poly.\ env.\\
\midrule
\multicolumn{3}{@{}l}{\textit{Stage 1, \acs{OMol25} autograd distillation (0 \acs{DFT} Hessians)}}\\
Objective & Block \acs{RMSE} & MW Charbonnier + 0.5 \acs{MAE} + $K=12$ \acs{HVP}/torque\\
\acs{HVP} / torque weights & \na & $\lambda_{\mathrm{rot}}=0.5$, $\lambda_{\mathrm{hvp}}=0.5$, $\epsilon_{\mathrm{hvp}}=5\times10^{-4}$\\
Optimizer & AdamW, weight decay 0 & Fused AdamW, weight decay 0\\
Adam $(\beta_1,\beta_2)$, $\epsilon$ & $(0.9,0.999)$, $10^{-8}$ & $(0.9,0.95)$, $10^{-8}$\\
Learning-rate schedule & Cosine & Cosine (min ratio 0.04)\\
Peak learning rate & $10^{-3}$ & $6.5\times10^{-4}$ ($7\times10^{-4}$ at 100k, 300k)\\
Warm-up & 500 steps & 4{,}000 steps (1{,}500 at 100k, 2{,}500 at 300k)\\
Gradient clip / \acs{EMA} decay & Default / \na & 6.0 / 0.9997 (0.9993 at 100k, 0.9995 at 300k)\\
Geometries / atom budget & 64 / 2{,}560 (393{,}216 pair microbatch) & 36 / 960 (1.8M max Hessian elements)\\
Rotation augmentation & Random Haar SO(3), 1 view & Random Haar SO(3), 1 view\\
Training precision & Mixed \acs{FP16} (\acs{FP32} radial and reductions) & \acs{TF32} + \acs{BF16} head GEMMs (\acs{FP32} val./eval.)\\
Random seed & 7 & 7\\
Training corpus & 10{,}800{,}000 \acs{OMol25} ($N=2$ to 350) & 10{,}800{,}000 \acs{OMol25} ($N=2$ to 350)\\
Distillation steps & 2{,}000{,}000 & 1{,}000{,}000 (100k and 300k ablated)\\
\midrule
\multicolumn{3}{@{}l}{\textit{Stage 2, \acs{DFT} fine-tuning with autograd replay (-DFT recommended defaults)}}\\
\acs{DFT} training corpus & 3{,}451 $\omega$B97M-D4/def2-TZVPD & 3{,}451 $\omega$B97M-D4/def2-TZVPD\\
Steps / \acs{EMA} decay & 1{,}000 (0.995) & 3{,}500 (0.995)\\
Optimizer & AdamW & Fused AdamW, weight decay 0, grad clip 5.0\\
Peak / min learning rate & $5\times 10^{-5}$ / $5\times 10^{-6}$ (100 warm-up) & $3\times10^{-5}$ OneCycle (8\% warm-up)\\
\acs{DFT} loss & Whole-matrix Frobenius + $k=8$ low-mode \acs{HVP} ($\alpha$ auto, $0.5\times$) & Lorentzian spectral ($w_{\mathrm{eig}}=1.35$) + torque\\
Projection in training & \na & End-to-end 6-step \acs{PCG} rigid-body proj.\\
Projector table refresh & \na & Every 500 steps on 3{,}451 \acs{DFT} structures\\
\acs{OMol25} replay anchor & Block \acs{RMSE} $5.0\times$ ($N=80$ to 350), $r>10$\,\AA{} tail ($30\times$/$250\times$) & Weight 0.12 every 2 steps ($N\le 200$, 768 atoms/batch)\\
L2-SP regularization & 0.3 & None (replay-only anchoring)\\
Eval precision & Mixed / \acs{FP32} & Strict \acs{FP32} (\acs{TF32} off, \acs{FP64} SVD/eigh)\\
Backbone E/F drift & 0 & 0\\
\bottomrule
\end{tabular}
\par\vspace{3pt}
\begin{minipage}{\linewidth}\scriptsize
Counts cover trainable head parameters only (MW denotes mass-weighted). Stage-1 and Stage-2 objectives are ablated in Table~\ref{tab:loss_ablations}.
\end{minipage}
\end{table}

\subsection{Stage-1 Pretraining}
Because molecular sizes vary widely across \ac{OMol25}, we pack batches to an atom budget rather than a fixed molecule count. For HIP-UMA, large batches split into microbatches of at most 393{,}216 pair edges for gradient accumulation. We minimize the batch-averaged block objective $\mathcal L_{\mathrm{block}}$ (Eq.~\ref{eq:loss}) with random Haar $SO(3)$ rotation augmentation and the schedule in Table~\ref{tab:hyperparameters}.

For HIP-Orb, we use the same rotation augmentation with the fused AdamW schedule in Table~\ref{tab:hyperparameters}. Expanding the composite objective $\mathcal L_{\mathrm{comp}}$ (Eq.~\ref{eq:loss}) across a batch of $B$ molecules with $\Delta\mathbf H_b=\widehat{\mathbf H}_b-\mathbf H_{\mathrm{AD},b}$ and diagonal atomic mass matrix $\mathbf M_b$ gives
\begin{equation}
 \mathcal L_{\mathrm{comp}}=
 \frac{1}{B}\sum_{b=1}^{B}\Bigg(
  \sum_{i,j=1}^{N_b}\tilde w_{b,ij}\,\rho_\epsilon(\Delta\mathbf H_{b,ij})
  +\sum_{k=1}^{K}\mu_k\,\phi_\eta\!\big(\big\|\mathbf M_b^{-1/2}\Delta\mathbf H_b\mathbf M_b^{-1/2}\mathbf q_{b,k}\big\|_2\big)
 \Bigg),
 \label{eq:loss_orb}
\end{equation}
where $\tilde w_{b,ij}=w_{b,ij}/\sum_{p,q=1}^{N_b}w_{b,pq}$ with $w_{b,ij}=\tfrac{1}{2}+6/\sqrt{m_i m_j}$. The per-block error uses $\rho_\epsilon(\Delta\mathbf H_{b,ij})=\sqrt{\tfrac{1}{9}\|\Delta\mathbf H_{b,ij}\|_{\mathrm F}^2+\epsilon^2}-\epsilon+\tfrac{1}{18}\|\Delta\mathbf H_{b,ij}\|_1$ ($\epsilon=10^{-3}$), and $\phi_\eta(z)=\sqrt{z^2+\eta^2}-\eta$ ($\eta=5\times 10^{-4}$) is a Charbonnier penalty~\citep{charbonnier1997deterministic}. Modes $k\in\{1,2,3\}$ are orthonormal rigid-rotation generators weighted by $\mu_k=\lambda_{\mathrm{rot}}/3$. Modes $k\in\{4,\dots,12\}$ comprise six affine breathing and shear modes plus three random transverse shear waves orthogonalized to the six rigid modes, weighted by $\mu_k=\lambda_{\mathrm{hvp}}/9$ ($\lambda_{\mathrm{rot}}=\lambda_{\mathrm{hvp}}=0.5$) for algebraic \ac{HVP} supervision~\citep{czarnecki2017sobolev,amin2025distill}.

\textbf{Numerical precision.}
We generate all autograd Hessian labels in \ac{FP32}. During pretraining, HIP-UMA runs edge operations in mixed \ac{FP16} while keeping parameters, radial layers, and reductions in \ac{FP32}. HIP-Orb pretrains with \ac{TF32} and \ac{BF16} head matrix products, and we run all validation and reported accuracy evaluations in strict \ac{FP32} with \ac{TF32} disabled and \ac{FP64} eigendecomposition.

\subsection{Stage-2 \acs{DFT} Fine-Tuning}
Fine-tuning updates only the head parameters $\theta$ on disjoint \ac{DFT} structures with autograd \ac{OMol25} replay and optional starting-point regularization toward the pretrained weights $\theta_0$,
\begin{equation}
 \mathcal L_{\mathrm{FT}}(\theta)=
 \mathcal L_{\mathrm{DFT}}(\widehat{\mathbf H},\mathbf H_{\mathrm{DFT}})
 +\lambda_{\mathrm{rep}}\,\mathcal L_{\mathrm{S1}}(\widehat{\mathbf H},\mathbf H_{\mathrm{AD}})
 +\tfrac{1}{2}\lambda_{\mathrm{SP}}\|\theta-\theta_0\|_2^2.
 \label{eq:ft_loss}
\end{equation}
Because the 3{,}451 \ac{DFT} fine-tuning molecules are smaller than large \ac{OMol25} systems and \ac{OOD} proteins, HIP-UMA-DFT pairs \ac{DFT} supervision with long-range \ac{OMol25} replay and L2-SP anchoring toward $\theta_0$~\citep{li2018l2sp} to prevent drift on distant couplings. Specializing Eq.~\eqref{eq:ft_loss} with $\mathbf E_b=\widehat{\mathbf H}_b-\mathbf H_{\mathrm{DFT},b}$ and the $k=8$ lowest mass-weighted Eckart \ac{DFT} modes $\mathbf u_{b,m}$~\citep{eckart1935,burger2026hip,li2025enhancing}, HIP-UMA-DFT runs 1{,}000 steps minimizing
\begin{equation}
 \mathcal L_{\mathrm{FT}}^{\mathrm{UMA}}(\theta)=
 \frac{1}{B}\sum_{b=1}^{B}\Bigg(
  \|\mathbf E_b\|_{\mathrm F}
  +\frac{\alpha}{k\sqrt{3N_b}}\sum_{m=1}^{k}\big\|\mathbf M_b^{-1/2}\mathbf E_b\mathbf M_b^{-1/2}\mathbf u_{b,m}\big\|_2
 \Bigg)
 +\mathcal L_{\mathrm{rep}}^{\mathrm{UMA}}(\widehat{\mathbf H},\mathbf H_{\mathrm{AD}})
 +\tfrac{1}{2}\lambda_{\mathrm{SP}}\|\theta-\theta_0\|_2^2,
 \label{eq:ft_loss_uma}
\end{equation}
where $\alpha$ is calibrated over 64 batches to $0.5$ times the ratio of mean block \ac{RMSE} to mean low-mode \ac{HVP} error and L2-SP regularization ($\lambda_{\mathrm{SP}}=0.3$) anchors parameters toward the pretrained head weights $\theta_0$~\citep{li2018l2sp}. On replayed \ac{OMol25} autograd batches ($N_b=80$ to 350)~\citep{koker2026pft}, $\mathcal L_{\mathrm{rep}}^{\mathrm{UMA}}$ adds Frobenius penalties on off-diagonal blocks beyond $r_{\mathrm c}=10$~\AA{} and \ac{HVP} penalties on $P=4$ smooth sinusoidal probes orthogonal to rigid modes,
\begin{align}
 \mathcal L_{\mathrm{rep}}^{\mathrm{UMA}}(\widehat{\mathbf H},\mathbf H_{\mathrm{AD}})
 &=\lambda_{\mathrm{rep}}\,\mathcal L_{\mathrm{block}}(\widehat{\mathbf H},\mathbf H_{\mathrm{AD}})
 +\frac{1}{B}\sum_{b=1}^{B}\Bigg(
  \lambda_{\mathrm{tf}}\big\|\Delta\mathbf H_b^{(>r_{\mathrm c})}\big\|_{\mathrm F} \nonumber\\
 &\qquad\qquad\quad
  +\frac{\lambda_{\mathrm{th}}}{P}\sum_{p=1}^{P}\Big(\big\|\overline{\Delta\mathbf H}_b^{(>r_{\mathrm c})}\mathbf v_{b,p}\big\|_2+2\big|\mathbf v_{b,p}^\top\overline{\Delta\mathbf H}_b^{(>r_{\mathrm c})}\mathbf v_{b,p}\big|\Big)
 \Bigg),
 \label{eq:uma_s2_replay}
\end{align}
where $\Delta\mathbf H_b^{(>r_{\mathrm c})}$ keeps off-diagonal blocks with $r_{ij}>r_{\mathrm c}$, $\overline{\Delta\mathbf H}_b^{(>r_{\mathrm c})}$ restores its diagonal blocks by the \ac{ASR}, and $(\lambda_{\mathrm{rep}},\lambda_{\mathrm{tf}},\lambda_{\mathrm{th}})=(5.0,30.0,250.0)$.

Because OrbMol-v2 is non-conservative, its raw predictions can violate the rotational-torque identity and drift across stiff and soft vibrational scales. HIP-Orb-DFT therefore differentiates through a weighted sum-rule projection and minimizes a Lorentzian spectral loss anchored by \ac{OMol25} composite replay ($N_b\le 200$) every two steps at $\lambda_{\mathrm{rep}}^{\mathrm{Orb}}=0.12$. It specializes Eq.~\eqref{eq:ft_loss} ($\lambda_{\mathrm{SP}}=0$) across 3{,}500 steps of AdamW (OneCycle peak $3\times 10^{-5}$, 8\% warm-up, zero weight decay, gradient clipping at 5.0, \ac{EMA} decay 0.995). Before computing spectral losses, we apply the weighted sum-rule projection~\citep{born1954dynamical,eriksson2019hiphive},
\begin{equation}
 \min_{\mathbf H=\mathbf H^\top}\;\|\mathbf H-\widehat{\mathbf H}\|_{\mathbf W}^2
 \quad\text{subject to}\quad
 \mathbf H\mathbf e_\alpha=\mathbf 0,\quad
 \mathbf H(\boldsymbol\omega_\alpha\times\mathbf R)=-\boldsymbol\omega_\alpha\times\mathbf F,
 \label{eq:rigid_proj}
\end{equation}
for $\alpha\in\{x,y,z\}$. We differentiate through six preconditioned conjugate-gradient steps of Eq.~\eqref{eq:rigid_proj}, using a 96-entry table of empirical block variances refreshed every 500 steps on the 3{,}451 training structures. This produces the projected Hessian $\widetilde{\mathbf H}_b$ and its Eckart vibrational projection $\widetilde{\mathbf K}_b=\mathbf U_b^\top\mathbf M_b^{-1/2}\widetilde{\mathbf H}_b\mathbf M_b^{-1/2}\mathbf U_b$ of dimension $d_b$ with sorted eigenvalues $\widetilde{\boldsymbol\lambda}_b$. Let $\mathbf K_b=\mathbf V_b\operatorname{diag}(\boldsymbol\lambda_b)\mathbf V_b^\top$ denote the \ac{DFT} vibrational Hessian and $\widetilde{\mathbf E}_b=\mathbf V_b^\top\widetilde{\mathbf K}_b\mathbf V_b-\operatorname{diag}(\boldsymbol\lambda_b)$ its error in the \ac{DFT} eigenbasis. With $\{\mathbf d_{b,a}\}_{a=1}^{k_4}$ ($k_4=\min(4,d_b)$) denoting the normalized softest Cartesian \ac{DFT} modes, $\Delta\mathbf R_b$ the centered coordinates, and $\psi_s(z)=\log(1+z/s)$ a Lorentzian robust loss~\citep{barron2019general}, HIP-Orb-DFT minimizes
\begin{align}
 \mathcal L_{\mathrm{FT}}^{\mathrm{Orb}}
 &=\frac{1}{B}\sum_{b=1}^{B}\Bigg(
  0.75\,\psi_{0.015}\!\Big(\tfrac{\|\widetilde{\mathbf K}_b-\mathbf K_b\|_{\mathrm F}}{\|\mathbf K_b\|_{\mathrm F}}\Big)
  +0.75\,\psi_{0.004}\!\Big(\tfrac{1}{d_b^2}\|\widetilde{\mathbf K}_b-\mathbf K_b\|_1\Big)
  +1.35\,\psi_{0.030}\!\Big(\tfrac{1}{d_b}\|\widetilde{\boldsymbol\lambda}_b-\boldsymbol\lambda_b\|_1\Big) \nonumber\\
 &\quad
  +0.55\,\psi_{0.050}\!\Big(\tfrac{1}{k_8}\sum_{a=1}^{k_8}\|(\widetilde{\mathbf E}_b)_{:,a}\|_2\Big)
  +0.20\,\psi_{0.035}\!\Big(\tfrac{1}{d_b}\sum_{a=1}^{d_b}|(\widetilde{\mathbf E}_b)_{aa}|\Big) \nonumber\\
 &\quad
  +0.35\,\psi_{0.300}\!\Big(\tfrac{1}{k_4}\sum_{a=1}^{k_4}\frac{\|(\widetilde{\mathbf H}_b-\mathbf H_{\mathrm{DFT},b})\mathbf d_{b,a}\|_2}{\|\mathbf H_{\mathrm{DFT},b}\mathbf d_{b,a}\|_2}\Big) \nonumber\\
 &\quad
  +0.35\,\psi_{0.040}\!\Big(\tfrac{1}{9N_b\sqrt{3N_b}}\sum_{\alpha\in\{x,y,z\}}\big\|\widehat{\mathbf H}_b(\boldsymbol\omega_\alpha\times\Delta\mathbf R_b)+\boldsymbol\omega_\alpha\times\mathbf F_b\big\|_1\Big)
 \Bigg)
 +\lambda_{\mathrm{rep}}^{\mathrm{Orb}}\,\mathcal L_{\mathrm{comp}}(\widehat{\mathbf H},\mathbf H_{\mathrm{AD}}),
 \label{eq:ft_loss_orb}
\end{align}
with $k_8=\min(8,d_b)$ and frozen OrbMol-v2 forces $\mathbf F_b$.

\subsection{Architecture and Training Ablations}
Tables~\ref{tab:ablations} and~\ref{tab:orb_cart_v2_ablation} compare our equivariant Cartesian HIP-Orb head against a non-equivariant attention head and a spherical-harmonic $SO(2)$ head, alongside training-step scaling (100k, 300k, and 1M steps), rigid-body projection, and backbone unfreezing across the test, scaling, and protein \ac{OOD} cohorts. Unfreezing the backbone yields little improvement in eigenvalue \ac{MAE} (Table~\ref{tab:ablations}) while breaking preservation of backbone energies and forces.

\begin{table}[tbp]
\centering\scriptsize
\setlength{\tabcolsep}{3.2pt}
\caption{Fine-tuning and backbone-training ablations for \ac{HIP} on the 895 primary \ac{DFT} structures (RelFrob in percent, eigenvalue \ac{MAE} in meV/(\AA$^2$\,amu), and $|\cos\mathbf{v}_1|$) and five \ac{OOD} proteins up to 13{,}212 atoms against autograd references (Cartesian relative \ac{RMSE} in percent). Bold marks the best value in each column. H-only updates the backbone on Hessians alone, E+F+H trains energies, forces, and Hessians jointly, and DFT-FT denotes \ac{DFT} fine-tuning with autograd replay.}
\label{tab:ablations}
\begin{tabular}{@{}lccccccccc@{}}
\toprule
& & \multicolumn{3}{c}{\acs{DFT} ($n=895$, median)} & \multicolumn{5}{c}{Protein \acs{OOD} (Cartesian rel.\ \acs{RMSE}, \%)}\\
\cmidrule(lr){3-5}\cmidrule(l){6-10}
Variant & Backbone & \shortstack{RelFrob\\(\%)$\downarrow$} & \shortstack{Eig.\\(meV)$\downarrow$} & $|\cos\mathbf{v}_1|$ $\uparrow$ & \shortstack{1AMC\\(438)} & \shortstack{1D3Z\\(1,231)} & \shortstack{1CFD\\(2,262)} & \shortstack{1F16\\(2,977)} & \shortstack{5CSC\\(13,212)}\\
\midrule
\multicolumn{10}{@{}l}{\textit{HIP-UMA (UMA-S-1.2 backbone)}}\\
Distilled (2M steps) & Frozen & 0.56 & 36 & 0.984 & 3.1 & 5.6 & 8.2 & 3.5 & 8.3\\
+ DFT-FT (1k steps, default) & Frozen & 0.47 & 17 & 0.985 & 3.0 & 5.6 & \textbf{7.7} & 3.5 & 8.3\\
\midrule
\multicolumn{10}{@{}l}{\textit{HIP-Orb (OrbMol-v2 backbone, Cartesian head $C=256$)}}\\
\rowcolor{mintbg} Cartesian Stage 1 (1M, raw) & Frozen & 0.59 & 40 & 0.989 & \textbf{1.8} & \textbf{5.4} & 8.8 & \textbf{3.2} & \textbf{8.2}\\
\rowcolor{mintbg} + DFT-FT (3.5k, proj.) & Frozen & \textbf{0.46} & \textbf{15} & \textbf{0.993} & 1.9 & \textbf{5.4} & 7.8 & 3.3 & \textbf{8.2}\\
\midrule
\multicolumn{10}{@{}l}{\textit{HIP-Orb (OrbMol-v2 backbone, non-equivariant attention head)}}\\
Distilled (2M steps) & Frozen & 1.16 & 47 & 0.896 & 5.6 & 6.5 & 13.0 & 4.9 & 9.3\\
+ DFT-FT (1k steps) & Frozen & 1.16 & 47 & 0.901 & 5.7 & 6.5 & 11.0 & 5.0 & 9.3\\
Unfrozen H-only (1M steps) & Unfrozen & \na & 46 & 0.920 & \na & \na & \na & \na & \na\\
Unfrozen H-only (1M) + DFT-FT & Unfrozen & \na & 44 & 0.922 & \na & \na & \na & \na & \na\\
Unfrozen E+F+H (1 epoch) & Unfrozen & \na & 48 & 0.914 & 5.5 & 6.4 & 13.5 & 4.8 & 9.3\\
\bottomrule
\end{tabular}
\par\vspace{3pt}
\begin{minipage}{\linewidth}\scriptsize
Protein columns report Cartesian relative \ac{RMSE} against autograd (Figure~\ref{fig:accuracy_vs_size}c reports moderate-charge $|Q|\le 9$ soft-mode \ac{HVP} errors).
\end{minipage}
\end{table}

% Curated from tools/sync_orb_cart_v2.py (ACTIVE_HORIZON = 1m).
\begin{table}[tbp]
\centering\scriptsize
\setlength{\tabcolsep}{2.2pt}
\caption{Cartesian HIP-Orb architecture, step-scaling, and projection ablations in strict \ac{FP32}. Relative errors are in percent and eigenvalue \acp{MAE} in meV/(\AA$^2$\,amu). Bold marks the best trained head in each column and shading marks the released 1M checkpoints.}
\label{tab:orb_cart_v2_ablation}
\begin{NiceTabular*}{\textwidth}{@{\extracolsep{\fill}}l*{10}{r}@{}}
\toprule
& \multicolumn{3}{c}{Primary ($n=895$)} & \multicolumn{3}{c}{100 to 140 ($n=36$)} & \multicolumn{3}{c}{FD-\acs{HVP} ($N=154$ to 675)} & \multicolumn{1}{c}{Protein}\\
\cmidrule(lr){2-4}\cmidrule(lr){5-7}\cmidrule(lr){8-10}\cmidrule(l){11-11}
Model & \shortstack{RelFrob\\(\%)$\downarrow$} & \shortstack{Eig.\\(meV)$\downarrow$} & $|\cos \mathbf{v}_1|\uparrow$ & \shortstack{RelFrob\\(\%)$\downarrow$} & \shortstack{Eig.\\(meV)$\downarrow$} & $|\cos \mathbf{v}_1|\uparrow$ & \shortstack{Smooth\\(\%)$\downarrow$} & \shortstack{vs.\ T.\\(\%)$\downarrow$} & \shortstack{Lat.\\(ms)} & \shortstack{5CSC\\(\%)$\downarrow$}\\
\midrule
OrbMol-v2 (autograd) & 0.52 & 40.5 & 0.997 & 0.40 & 37.7 & 0.999 & 0.82 & \na & 127 & \na\\
Attention head (3M, DFT-FT) & 0.85 & 43.0 & 0.947 & 0.64 & 39.8 & 0.979 & 4.44 & 4.56 & 165 & \na\\
\midrule
SO(2) $C=192$ (80k, Stage 1) & 0.76 & 46.8 & 0.983 & 0.58 & 43.0 & 0.994 & 0.85 & 0.92 & 180 & 8.3 \muted{(19.4s)}\\
SO(2) $C=192$ (80k, DFT-FT) & 0.61 & 19.1 & 0.988 & 0.40 & 11.2 & 0.995 & 0.86 & 1.03 & 179 & 8.3 \muted{(19.4s)}\\
Cartesian $C=256$ (100k, Stage 1) & 0.76 & 45.9 & 0.983 & 0.58 & 41.4 & 0.993 & \textbf{0.78} & 0.94 & 83 & 8.4 \muted{(6.8s)}\\
Cartesian $C=256$ (100k, DFT-FT) & 0.61 & 19.1 & 0.988 & 0.41 & 11.1 & 0.997 & 0.88 & 1.03 & 82 & 8.4 \muted{(6.9s)}\\
\midrule
Cartesian $C=256$ (300k, Stage 1) & 0.64 & 38.7 & 0.987 & 0.48 & 35.4 & 0.997 & 0.83 & 0.80 & 83 & 8.3 \muted{(6.8s)}\\
Cartesian $C=256$ (300k, DFT-FT) & 0.53 & 16.4 & 0.991 & 0.34 & 9.6 & \textbf{0.998} & \textbf{0.78} & 0.90 & 82 & 8.3 \muted{(6.8s)}\\
\rowcolor{mintbg} Cartesian $C=256$ (1M, Stage 1) & 0.59 & 39.8 & 0.989 & 0.46 & 37.5 & 0.997 & 0.90 & \textbf{0.70} & 82 & \textbf{8.2} \muted{(6.8s)}\\
\rowcolor{mintbg} Cartesian $C=256$ (1M, DFT-FT) & \textbf{0.46} & \textbf{14.8} & \textbf{0.993} & \textbf{0.30} & \textbf{8.6} & \textbf{0.998} & 0.85 & 0.83 & 82 & 8.3 \muted{(6.5s)}\\
\bottomrule
\end{NiceTabular*}

\vspace{6pt}

\begin{NiceTabular*}{\textwidth}{@{\extracolsep{\fill}}l*{8}{r}@{}}
\toprule
Model & \shortstack{RelFrob\\(\%)$\downarrow$} & \shortstack{Eig.\\(meV)$\downarrow$} & $|\cos \mathbf{v}_1|\uparrow$ & \shortstack{Freq\\(cm$^{-1}$)$\downarrow$} & \shortstack{$\ge$500\\(cm$^{-1}$)$\downarrow$} & \shortstack{ZPE\\(kcal)$\downarrow$} & \shortstack{$G_{\mathrm{vib}}$\\(kcal)$\downarrow$} & \shortstack{Lat.\\(ms)}\\
\midrule
\multicolumn{9}{@{}l}{\textit{Primary test ($n=895$)}}\\
OrbMol-v2 (autograd) & 0.52 & 40.5 & 0.997 & 5.5 & 4.8 & 0.69 & 0.70 & 3{,}024\\
Cartesian 1M Stage 1 (raw) & 0.59 & 39.8 & 0.989 & 6.0 & 4.9 & 0.77 & 0.68 & 35\\
Cartesian 1M DFT-FT (raw) & 0.47 & 15.0 & 0.991 & 2.5 & \textbf{1.8} & \textbf{0.09} & 0.36 & 35\\
\rowcolor{mintbg} Cartesian 1M DFT-FT (proj.) & \textbf{0.46} & \textbf{14.8} & \textbf{0.993} & \textbf{2.4} & \textbf{1.8} & \textbf{0.09} & \textbf{0.33} & 58\\
\midrule
\multicolumn{9}{@{}l}{\textit{100 to 140 atoms ($n=36$)}}\\
OrbMol-v2 (autograd) & 0.40 & 37.7 & 0.999 & 5.5 & 4.7 & 1.90 & 1.09 & 9{,}879\\
Cartesian 1M Stage 1 (raw) & 0.46 & 37.5 & 0.997 & 6.1 & 4.8 & 2.09 & 1.39 & 46\\
Cartesian 1M DFT-FT (raw) & \textbf{0.30} & 8.7 & 0.997 & 1.4 & \textbf{1.0} & 0.15 & 0.81 & 47\\
\rowcolor{mintbg} Cartesian 1M DFT-FT (proj.) & \textbf{0.30} & \textbf{8.6} & \textbf{0.998} & \textbf{1.3} & \textbf{1.0} & \textbf{0.12} & \textbf{0.64} & 78\\
\midrule
\multicolumn{9}{@{}l}{\textit{Outlier cohort ($n=183$)}}\\
OrbMol-v2 (autograd) & 2.62 & 63.5 & 0.967 & 10.2 & 7.9 & 0.76 & 0.89 & 2{,}414\\
Cartesian 1M Stage 1 (raw) & 2.53 & 59.2 & 0.936 & 10.0 & 7.9 & 0.69 & 0.89 & 34\\
Cartesian 1M DFT-FT (raw) & \textbf{2.21} & 52.2 & 0.940 & \textbf{9.1} & \textbf{6.2} & \textbf{0.37} & \textbf{0.73} & 34\\
\rowcolor{mintbg} Cartesian 1M DFT-FT (proj.) & \textbf{2.21} & \textbf{51.8} & \textbf{0.942} & 9.3 & \textbf{6.2} & \textbf{0.37} & 0.74 & 57\\
\bottomrule
\end{NiceTabular*}
\begin{minipage}{\textwidth}
\vspace{3pt}\scriptsize
Entries are medians (ZPE and $G_{\mathrm{vib}}$ in kcal/mol). Smooth error measures Rayleigh curvature error across $n=71$ structures, vs.\ T.\ measures vibrational \ac{HVP} relative error against OrbMol-v2 across 115 probes, and 5CSC uses 8.8\,GiB for Cartesian versus 16.3\,GiB for $SO(2)$.
\end{minipage}
\end{table}

\subsection{Loss Function Ablations}
We compare six Stage-1 pretraining objectives at matched short step budgets (25{,}000 steps for HIP-Orb and 20{,}000 steps for HIP-UMA on its 20~\AA{} Gaussian-readout head, seed 7, with identical batch sequences across 842{,}847 \ac{OMol25} molecules for HIP-UMA) in Table~\ref{tab:loss_ablations} (top). Unnormalized \ac{MSE} concentrates gradients on stiff diagonal blocks and collapses on soft modes and proteins for both families. Whole-Hessian normalization (global or relative Frobenius) accelerates stiff-mode convergence on HIP-UMA, yet weakens distant couplings at the 20~\AA{} cutoff and raises five-protein error above 8.1\%.

% Curated from tools/build_loss_ablations.py.
\begin{table}[!tbp]
\centering\scriptsize
\setlength{\tabcolsep}{2.0pt}
\caption{Stage-1 autograd distillation (top) and Stage-2 \ac{DFT} fine-tuning (bottom) loss ablations in strict \ac{FP32} (Appendix~\ref{app:training}). Relative errors are in percent, eigenvalue \acp{MAE} in meV/(\AA$^2$\,amu), and frequency \acp{MAE} in cm$^{-1}$. Bold marks the best trained objective in each block and shading marks default objectives.}
\label{tab:loss_ablations}
\begin{NiceTabular*}{\textwidth}{@{\extracolsep{\fill}}l*{10}{r}@{}}
\toprule
& \multicolumn{2}{c}{Teacher val.\ (mean)} & \multicolumn{4}{c}{\acs{DFT} test ($n=895$, med.)} & \multicolumn{1}{c}{100--140} & \multicolumn{1}{c}{FD-\acs{HVP}} & \multicolumn{2}{c}{Protein \acs{OOD} (\%)}\\
\cmidrule(lr){2-3}\cmidrule(lr){4-7}\cmidrule(lr){8-8}\cmidrule(lr){9-9}\cmidrule(l){10-11}
Stage-1 objective & \shortstack{RelFrob\\(\%)$\downarrow$} & \shortstack{Eig.\\(meV)$\downarrow$} & \shortstack{RelFrob\\(\%)$\downarrow$} & \shortstack{Eig.\\(meV)$\downarrow$} & \shortstack{Freq.\\(cm$^{-1}$)$\downarrow$} & $|\cos\mathbf{v}_1|\uparrow$ & \shortstack{Eig.\\(meV)$\downarrow$} & \shortstack{vs.\ T.\\(\%)$\downarrow$} & 5-prot.$\downarrow$ & 5CSC$\downarrow$\\
\midrule
\multicolumn{11}{@{}l}{\textit{HIP-Orb (OrbMol-v2 backbone, 25{,}000 steps, seed 7)}}\\
\acs{MSE} & 2.65 & 79.1 & 2.20 & 92.3 & 14.3 & 0.450 & 66.6 & 7.12 & 16.56 & 13.51\\
Global Frobenius & 1.59 & 43.7 & 1.22 & 54.7 & 8.3 & 0.908 & 43.9 & 3.21 & 10.05 & 9.91\\
Relative Frobenius & 1.43 & 38.7 & 1.09 & 53.3 & 8.4 & 0.913 & 43.9 & 2.67 & 9.31 & 9.46\\
Block \acs{RMSE} & 1.40 & 41.0 & 0.99 & 51.3 & 8.3 & 0.941 & 41.1 & 2.37 & 8.96 & 9.69\\
Mass Charbonnier & 1.37 & 39.0 & \textbf{0.94} & 50.7 & 7.4 & 0.941 & 43.6 & 2.34 & 9.44 & 9.65\\
\rowcolor{mintbg} Composite (default) & \textbf{1.33} & \textbf{36.7} & 0.95 & \textbf{49.2} & \textbf{7.0} & \textbf{0.968} & \textbf{39.6} & \textbf{1.22} & \textbf{6.15} & \textbf{8.67}\\
\midrule
\multicolumn{11}{@{}l}{\textit{HIP-UMA (UMA-S-1.2 backbone, 20{,}000 steps, seed 7, identical batch sequence)}}\\
\acs{MSE} & 2.90 & 105.2 & 2.32 & 89.5 & 16.1 & 0.448 & 72.5 & \na & 28.51 & 22.81\\
Global Frobenius & 1.52 & \textbf{44.2} & 1.09 & 52.1 & 9.5 & 0.915 & 46.7 & \na & 8.11 & 9.64\\
Relative Frobenius & 1.54 & 47.3 & 1.03 & \textbf{43.3} & \textbf{7.4} & 0.919 & \textbf{39.3} & \na & 8.32 & 9.57\\
\rowcolor{mintbg} Block \acs{RMSE} (2M default) & 2.15 & 116.2 & 1.62 & 110.0 & 11.5 & 0.926 & 100.5 & \na & 6.37 & \textbf{8.78}\\
Mass Charbonnier & 1.82 & 80.1 & 1.49 & 99.7 & 10.1 & 0.940 & 89.1 & \na & 6.70 & 9.12\\
Composite & \textbf{1.51} & 46.3 & \textbf{1.01} & 57.1 & 8.7 & \textbf{0.965} & 54.6 & \na & \textbf{6.10} & 8.84\\
\bottomrule
\end{NiceTabular*}

\vspace{6pt}

\begin{NiceTabular*}{\textwidth}{@{\extracolsep{\fill}}lr*{9}{r}@{}}
\toprule
& & \multicolumn{4}{c}{\acs{DFT} test ($n=895$, med.)} & \multicolumn{1}{c}{Outlier} & \multicolumn{1}{c}{100--140} & \multicolumn{1}{c}{FD-\acs{HVP}} & \multicolumn{2}{c}{Protein \acs{OOD} (\%)}\\
\cmidrule(lr){3-6}\cmidrule(lr){7-7}\cmidrule(lr){8-8}\cmidrule(lr){9-9}\cmidrule(l){10-11}
Stage-2 objective & Steps & \shortstack{RelFrob\\(\%)$\downarrow$} & \shortstack{Eig.\\(meV)$\downarrow$} & \shortstack{Freq.\\(cm$^{-1}$)$\downarrow$} & $|\cos\mathbf{v}_1|\uparrow$ & \shortstack{RelFrob\\(\%)$\downarrow$} & \shortstack{Eig.\\(meV)$\downarrow$} & \shortstack{vs.\ T.\\(\%)$\downarrow$} & 5-prot.$\downarrow$ & 5CSC$\downarrow$\\
\midrule
\multicolumn{11}{@{}l}{\textit{HIP-Orb (initialized from 300{,}000-step Stage-1 Composite checkpoint)}}\\
Stage-1 base (raw) & 300k & 0.64 & 38.7 & 5.3 & 0.987 & 2.69 & 35.4 & 0.80 & 5.95 & 8.26\\
Block \acs{RMSE} + replay & 3.5k & 0.57 & 20.6 & 3.3 & 0.990 & 2.48 & 13.2 & 1.02 & 6.10 & 8.29\\
Composite + replay & 3.5k & 0.56 & 19.9 & 3.1 & 0.990 & 2.48 & 12.4 & 0.99 & 6.00 & 8.28\\
Spectral, no proj.\ train & 3.5k & \textbf{0.53} & 16.5 & \textbf{2.7} & \textbf{0.991} & \textbf{2.42} & 9.7 & \textbf{0.89} & \textbf{5.62} & \textbf{8.26}\\
Spectral, no replay & 3.0k & \textbf{0.53} & \textbf{16.3} & \textbf{2.7} & \textbf{0.991} & \textbf{2.42} & \textbf{9.5} & 0.90 & 5.64 & 8.27\\
\rowcolor{mintbg} Spectral (Lorentzian, default) & 3.5k & \textbf{0.53} & 16.4 & \textbf{2.7} & \textbf{0.991} & \textbf{2.42} & 9.6 & 0.90 & 5.64 & 8.27\\
\midrule
\multicolumn{11}{@{}l}{\textit{HIP-UMA (initialized from 2{,}000{,}000-step Stage-1 Block \acs{RMSE} Gaussian-readout checkpoint)}}\\
Stage-1 base (raw) & 2M & 0.58 & 39.0 & 5.9 & 0.985 & 2.48 & 39.3 & \na & 5.97 & 8.35\\
Block \acs{RMSE} + replay & 1.0k & \textbf{0.47} & 17.0 & 3.1 & \textbf{0.986} & 2.37 & 13.2 & \na & 5.89 & 8.38\\
Global \acs{RMSE} + replay & 1.0k & \textbf{0.47} & 17.0 & 3.1 & \textbf{0.986} & 2.33 & 11.6 & \na & 6.00 & 8.39\\
Composite + replay & 1.0k & 0.48 & 17.3 & 3.1 & \textbf{0.986} & \textbf{2.32} & 12.7 & \na & 5.77 & \textbf{8.34}\\
Spectral ($\mathrm{asinh}$) + replay & 1.0k & \textbf{0.47} & \textbf{16.2} & \textbf{3.0} & 0.985 & \textbf{2.32} & \textbf{10.0} & \na & 5.95 & 8.36\\
Frob.\ + \acs{HVP}, no replay & 1.0k & \textbf{0.47} & 17.0 & 3.1 & \textbf{0.986} & 2.33 & 10.5 & \na & 5.91 & 8.36\\
\rowcolor{mintbg} Frob.\ + \acs{HVP} + tail (default) & 1.0k & 0.48 & 17.7 & 3.2 & 0.985 & 2.45 & 11.4 & \na & \textbf{5.71} & \textbf{8.34}\\
\bottomrule
\end{NiceTabular*}
\begin{minipage}{\textwidth}
\vspace{3pt}\scriptsize
Teacher val.\ reports means on held-out \ac{OMol25} autograd sets ($n=512$ for OrbMol-v2, $n=10{,}000$ for UMA-S-1.2), and all other columns report medians. Stage-2 HIP-Orb rows share evaluation-time rigid-body projection, and Stage-2 HIP-UMA rows report the best primary-test checkpoint over 1{,}000 steps (released HIP-UMA in Tables~\ref{tab:hessian_accuracy} and~\ref{tab:ablations} uses the 20\,\AA{} inverse-distance readout).
\end{minipage}
\end{table}

Per-block norms protect those distal couplings, though stiff modes converge more slowly. Adding rotational-torque and collective \ac{HVP} terms ($\lambda_{\mathrm{rot}}=\lambda_{\mathrm{hvp}}=0.5$) to a mass-weighted block loss combining Charbonnier and $0.5$ L1 recovers both scales at short budgets. This composite objective lowers five-protein error to 6.1\% on both families and nearly halves finite-difference \ac{HVP} error relative to the teacher on HIP-Orb. At 2{,}000{,}000 steps, default HIP-UMA trained with block \ac{RMSE} reaches 0.58\% \ac{DFT} relative Frobenius error and 6.0\% five-protein error (0.56\% with the released inverse-distance readout in Table~\ref{tab:ablations}), so the composite objective speeds multi-scale convergence without invalidating the longer run.

We next evaluate six Stage-2 \ac{DFT} objectives starting from the 300{,}000-step HIP-Orb and 2{,}000{,}000-step HIP-UMA checkpoints (Table~\ref{tab:loss_ablations}, bottom). On the conservative UMA-S-1.2 backbone, all six 1{,}000-step runs stay within 0.47\% to 0.48\% relative Frobenius error on the 895-structure \ac{DFT} test set. An Eckart spectral loss with signed $s\,\mathrm{asinh}(w/s)$ compression ($s=0.03$) slightly improves small-molecule eigenvalues, whereas our default objective keeps the lowest five-protein error (5.7\%) through heavy replay and L2-SP anchoring.

On the non-conservative OrbMol-v2 backbone, the objective family drives accuracy. Switching from block \ac{RMSE} to the Eckart spectral and torque loss (Eq.~\ref{eq:ft_loss_orb}) lowers eigenvalue \ac{MAE} by 20\%, frequency \ac{MAE} by 19\%, and 100 to 140 atom eigenvalue \ac{MAE} by 27\% (Table~\ref{tab:loss_ablations}). Dropping differentiable rigid-body projection or replay shifts these small-cohort metrics by at most 0.1~meV/(\AA$^2$\,amu), yet we keep both terms to enforce the rotational-torque identity (Table~\ref{tab:symmetry}) and limit drift on unseen \ac{OMol25} chemistries.
\FloatBarrier

\section{Model Architecture Details}
\label{app:architecture_details}

\begin{figure}[tbp]
\centering
\includegraphics[width=\linewidth]{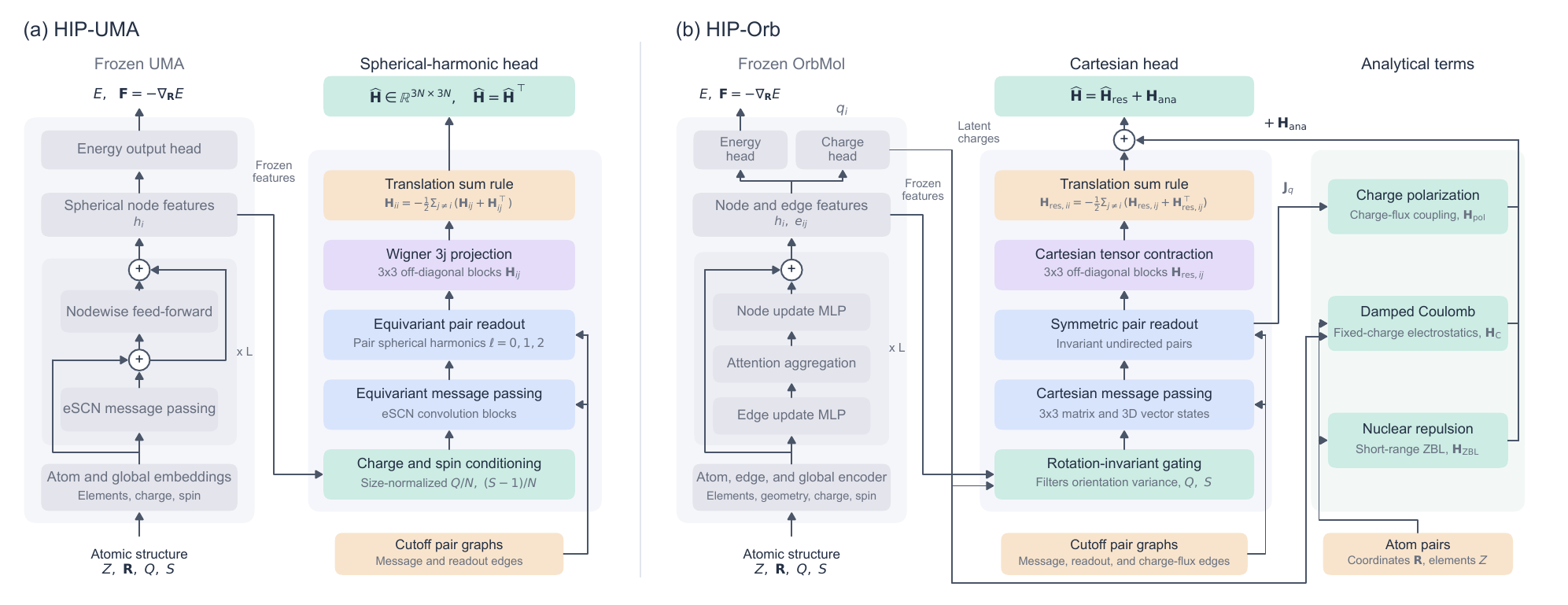}
\caption{Detailed layer-level diagrams of the Hessian heads on frozen foundation backbones (gray frozen, colored trained). (a) HIP-UMA reads frozen spherical-harmonic node features, applies size-normalized charge and spin conditioning, runs trainable eSCN message passing with a Wigner $3j$ pair readout, and enforces the translational sum rule. (b) HIP-Orb gates orientation-dependent backbone channels, updates Cartesian tensor states with an undirected pair readout, and adds analytical Hessians for \ac{ZBL} repulsion, damped Coulomb electrostatics, and charge polarization.}
\label{fig:architecture_extended}
\end{figure}

Figure~\ref{fig:architecture} and Figure~\ref{fig:architecture_extended} summarize how each head converts frozen features into Hessian blocks.

HIP-UMA processes spherical-harmonic features on finite cutoff graphs and assembles Cartesian blocks through a structural \ac{ASR}. HIP-Orb combines an $O(3)$-equivariant Cartesian head on a finite cutoff graph with analytical Hessians for \ac{ZBL} pair repulsion, damped Coulomb interactions over fixed charges, and short-range charge polarization. In both models, the backbone parameters stay frozen in evaluation mode and its energy and force heads stay fixed (Table~\ref{tab:hyperparameters}).

\subsection{Hessian Cutoff Graphs}
Because short-range bonded curvature decays faster than longer-range pair couplings and electrostatics, each head separates compact message-passing graphs from wider pair readouts without altering the backbone graph. HIP-UMA builds a 12~\AA{} message graph with a smooth cutoff envelope for its trainable eSCN blocks and a 20~\AA{} readout graph with inverse-distance features for off-diagonal blocks. HIP-Orb builds a 7~\AA{} directed message graph, a 12~\AA{} undirected readout graph, and a 6~\AA{} undirected charge-flux graph while evaluating analytical damped Coulomb over all pairs and \ac{ZBL} over covalent pair cutoffs. Pairs from different molecules in a batch are never connected.

\subsection{HIP-UMA Head}
The head reads the final node embedding $h_i^{(L)}$ of the frozen UMA-S-1.2 backbone, which holds spherical-harmonic coefficients of each atom. It first applies intensive charge and spin conditioning via $Q/N$ and $(S-1)/N$. Multiplicative channel gains bounded by $\tanh$ scale the features, and additive offsets shift only the rotation-invariant $l=0$ component to keep conditioning well-behaved on large or highly charged systems. A linear projection doubles the feature width ($2\times$ width), and two added eSCN blocks~\citep{passaro2023escn} process the expanded features on the 12~\AA{} message graph. Each message edge receives a Gaussian radial expansion concatenated with the frozen atomic-number embeddings of its source and target atoms, computes messages in a local edge-aligned frame using Wigner rotations, and scales them by a smooth 12~\AA{} cutoff envelope. Each block consists of an edgewise eSCN convolution followed by a node-wise feed-forward layer with residual connections.

After final normalization, an equivariant edgewise eSCN readout operates on the 20~\AA{} graph using an inverse-distance radial basis (scale 6~\AA{}) and a $1/(1+(r/6)^3)$ envelope truncated at 20~\AA{}. It projects each directed pair $i\neq j$ to the $1+3+5=9$ spherical-harmonic coefficients $\mathbf c_{ij}$ of orders $l=0,1,2$. A fixed basis of Wigner $3j$ symbols $C^{(l)}_{\alpha\beta m}$ maps these coefficients to $3\times3$ off-diagonal Cartesian blocks,
\begin{equation}
 (\mathbf H_{ij})_{\alpha\beta}=\sum_{l=0}^{2}\sum_{m=-l}^{l} C^{(l)}_{\alpha\beta m}\, c_{ij,lm},
 \label{eq:wigner_blocks}
\end{equation}
which implements the decomposition $1\otimes1=0\oplus1\oplus2$. The $l=0$, $l=1$, and $l=2$ terms give the isotropic, antisymmetric, and symmetric traceless parts of each block. Because the coefficients rotate as spherical harmonics, each block transforms as $\mathbf Q\mathbf H_{ij}\mathbf Q^{\mathsf T}$ under a rotation $\mathbf Q$. During assembly, the blocks of the two directed edges of each pair are averaged with their transposes so that $\mathbf H_{ji}=\mathbf H_{ij}^{\mathsf T}$, and each diagonal block is set structurally via the \ac{ASR} $\mathbf H_{ii}=-\sum_{j\neq i}\mathbf H_{ij}$.

\subsection{HIP-Orb Cartesian Head}
The head reads the last three frozen OrbMol-v2 node layers ($h_i^{(L-2..L)}$, width 256), final edge features $e_{ij}$, latent atomic charges $q_i$, and denormalized per-atom energies $e_{\mathrm{atom},i}$. Because OrbMol-v2 is non-equivariant, Peter-Weyl $SO(3)$ scalar purity gates are calibrated once before training across 64 molecules and 16 Haar-uniform rotations each. Calibration measures the rotational variance fraction of each channel $p_c = \mathrm{mean}_{\mathrm{atoms}}\,\mathrm{Var}_{\mathbf Q}(X_c) / \mathrm{Var}_{\mathbf Q,\mathrm{atoms}}(X_c)$ and applies the elementwise gate $g_c = \mathrm{clamp}(1 - 4.0\,p_c, 0, 1)$ to frozen node and edge channels before normalization. Centered analytical electrostatic potentials $\phi_i$ and fields $\mathbf E_i$ (scaled by 0.1) combine with atomic-number embeddings, gated Orb layers, $q_i$, $e_{\mathrm{atom},i}$, and intensive $Q/N$, $(S-1)/N$ conditioning to initialize a global Cartesian atom state of shape $(N, 12, C)$ with $C=256$. Slots 0 to 8 store a parity-even $3\times 3$ matrix $\mathbf X_i$ decomposed into trace $0^+$ (1), skew $1^+$ (3), and symmetric traceless $2^+$ (5), while slots 9 to 11 store a parity-odd polar vector $\mathbf p_i$ ($1^-$).

Three message blocks operate on the 7~\AA{} directed graph. Their radial features concatenate trainable Bessel sines, inverse-distance rational terms $1/(1+(r/s)^2)$, and $\log(1+r)$, all scaled by a $C^2$ quintic cutoff envelope. On each directed edge $j \to i$ with unit vector $\mathbf u$, the layer computes gated rank-$\le 2$ contractions $\Delta\mathbf X = g_0(\mathbf X_j\mathbf Y_i) + g_1\mathbf X_j + g_2(\mathbf p_j\mathbf u^\top) + g_3(\mathbf u\mathbf u^\top - \mathbf I/3) + g_4\mathbf I$ and $\Delta\mathbf p = g_5(\mathbf X_j\mathbf u) + g_6\mathbf p_j + g_7\mathbf u$, followed by an equivariant atom-wise quadratic feed-forward layer and residual normalization. We run these updates inside bidirectional-\ac{CSR} Triton kernels without spherical harmonics, local edge frames, or atomic additions.

The undirected readout evaluates each pair $i<j$ once within 12~\AA{}, which halves node memory reads relative to directed readout. It forms nine swap-even and five swap-odd $O(3)$-invariant contractions per channel and passes them through a parity-separated FiLM MLP (hidden width 512, bias-free odd branch). The MLP predicts $19C$ contraction weights plus two radial terms for the complete rank-2 contraction over 12 tensor families to form $\mathbf H_{\mathrm{res},ij}$, which satisfies $\mathbf H_{\mathrm{res},ji}=\mathbf H_{\mathrm{res},ij}^\top$ by design. Each pair is weighted by $(1+(r/3.5)^3)^{-1}$ times the 12~\AA{} quintic envelope, and diagonal residual blocks obey the structural \ac{ASR} $\mathbf H_{\mathrm{res},ii} = -\tfrac{1}{2}\sum_{j\neq i}(\mathbf H_{\mathrm{res},ij} + \mathbf H_{\mathrm{res},ij}^\top)$. A short-range bilateral branch ($r<6$~\AA{}) emits polar charge-flux vectors $\mathbf J_q = \partial \mathbf q/\partial \mathbf R$ weighted by the cutoff envelope, with zero-sum translation and charge-neutrality projections.

\subsection{Analytical Repulsion, Electrostatics, and Rigid-Body Projection}
HIP-Orb adds three analytical, parameter-free Hessian terms to $\widehat{\mathbf H}_{\mathrm{res}}$ (Eq.~\ref{eq:coulomb}). First, \ac{ZBL} nuclear pair repulsion is evaluated in \ac{FP64} with the same cutoff as OrbMol-v2. Second, the erf-damped Coulomb term for fixed charges evaluates all-pair derivatives of $k q_i q_j\,\mathrm{erf}(r_{ij}/(\sigma\sqrt{2}))/r_{ij}$ (reducing to undamped $r^{-3}$ blocks when $\sigma$ is absent). Third, the polarization term from charge flux assembles the Coulomb potential matrix $K_{ab}=k/r_{ab}$ and potential-gradient matrix $\mathbf G_{ab}=k q_b(\mathbf R_a-\mathbf R_b)/r_{ab}^3$ (diagonal set by translation invariance) to add $\mathbf H_{\mathrm{pol}} = \mathbf J^\top(\mathbf K\mathbf J + \mathbf G) + \mathbf G^\top\mathbf J$ in \ac{FP32} or \ac{FP64} with autocast disabled. All three terms satisfy symmetry and translation invariance individually.

For Stage-2 \ac{DFT} fine-tuning and optional inference projection, rigid-body projection (Eq.~\ref{eq:rigid_proj}) enforces both translation invariance ($\mathbf H\mathbf e_\alpha=\mathbf 0$) and the rotational-torque identity at fixed geometry ($\mathbf H(\boldsymbol\omega\times\mathbf R) = -\boldsymbol\omega\times\mathbf F$). It solves the weighted symmetric update via six steps of block-diagonal \ac{PCG} in \ac{FP64}, using a table of positive empirical block variances (96 entries across three element classes and 32 distance bins) fitted exclusively on the 3{,}451 \ac{DFT} training structures. Stage-2 differentiates gradients through the six \ac{PCG} iterations on \ac{DFT} batches (not replay batches).

\section{Data Generation and Coverage}
\label{app:data}

For every structure, we store the atomic numbers, coordinates, total charge, spin multiplicity, and \ac{OMol25} source identifier, along with the model identifier and predicted energy and forces for autograd labels. All Hessians are stored in eV/\AA$^2$ in the coordinate atom order. For \ac{DFT} Hessians, we convert from Hartree/Bohr$^2$ once on the full Cartesian matrix, and we verify geometry alignment before comparing autograd and \ac{DFT} matrices.

Before saving each Hessian, we symmetrize the matrix to remove floating-point asymmetry. Because symmetrization cannot catch a wrong atom order, wrong electronic state, or failed calculation, we separately check for finite values, matching inputs, electronic convergence, and matrix dimensions. We inspect outlying spectra individually and keep records whose only unusual feature is negative curvature.

To save storage without loss of precision, we store only the upper triangle and diagonal of each Hessian in \ac{FP32} with lossless compression. All 11 million Hessians (10.8 million training and 200{,}000 validation) occupy 1~TB per model before compression (949~GB for training and 52~GB for validation). For label generation, UMA-S-1.2 evaluates one molecule per forward pass and differentiates up to 96 Hessian columns per backward pass in \ac{FP32} with \ac{TF32} disabled. OrbMol-v2 groups equal-sized molecules for batched differentiation using PyTorch matrix-multiplication precision \texttt{high}.

\begin{table}[tbp]
\centering\small
\setlength{\tabcolsep}{4pt}
\caption{Overview of the \ac{OMol25} Hessian datasets used for training, fine-tuning, and testing. The \ac{DFT} fine-tuning and test partitions are disjoint (Appendix~\ref{app:reasonable_chemistry}).}
\label{tab:datasets}
\begin{tabular}{@{}lrrl@{}}
\toprule
Partition & Selected & Available & Reference\\
\midrule
Autograd training & 10{,}800{,}000 & 10{,}800{,}000 & UMA-S-1.2 / OrbMol-v2 derivatives\\
Autograd validation & 200{,}000 & 200{,}000 & UMA-S-1.2 / OrbMol-v2 derivatives\\
\acs{DFT} fine-tuning (disjoint) & 3{,}451 & 3{,}451 & $\omega$B97M-D4/def2-TZVPD (2 to 98 atoms)\\
\acs{DFT} test representative & 1{,}000 & \multirow{3}{*}{1{,}078 (1{,}018 valid, 895 subset)} & $\omega$B97M-D4/def2-TZVPD\\
\acs{DFT} test coverage & 500 & & $\omega$B97M-D4/def2-TZVPD\\
\acs{DFT} test reserves & 300 & & Replace failed structures\\
\bottomrule
\end{tabular}
\end{table}

\subsection{Training and Validation Coverage}\label{app:training_coverage}
\begin{figure}[htbp]
\centering
\includegraphics[width=\linewidth]{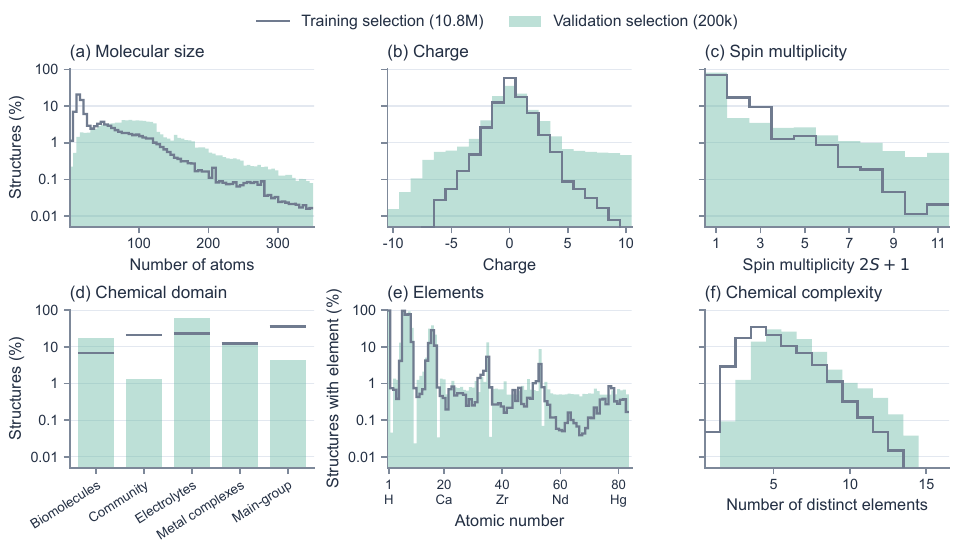}
\caption{Normalized chemical diversity of the training and validation partitions across (a) molecular size, (b) net charge, (c) spin multiplicity $2S+1$, (d) chemical domain, (e) element coverage, and (f) number of distinct elements. Panel (e) counts each structure once per element present, so percentages do not sum to 100\%.}
\label{fig:validation_distribution}
\end{figure}

Figure~\ref{fig:overview} compares the chemical diversity of all 11 million structures labelled with autograd Hessians (10.8 million training and 200{,}000 validation, shared by UMA-S-1.2 and OrbMol-v2) against \ac{OMol25} and HORM T1x. The \ac{OMol25} and HORM curves estimate population counts from independent samples. Figure~\ref{fig:validation_distribution} gives separate normalized distributions for the 10.8 million training and 200{,}000 validation structures.

\textbf{Validation partition.}\label{app:validation_coverage}
The validation set contains 87{,}058 molecular compositions. Every composition lies entirely in one partition, so no composition in the validation set appears in training. The validation structures are also drawn from compositions that do not appear in the \ac{DFT} test selection, including its reserves.

To evaluate rare chemistries, the selection oversamples them. It first targets at least 1{,}000 structures per element, charge, multiplicity, chemistry flag, size bin, and force quartile, capped by availability. Charge-multiplicity and domain-size combinations target at least 100 structures. Complete composition groups fill these targets, followed by domain-size quotas and single-structure groups to reach 200{,}000. The selection uses no model errors and a fixed random seed (20261022). Because the sample is not weighted, its aggregate errors describe the validation set and do not estimate errors over the \ac{OMol25} population.

The selected structures contain 2 to 350 atoms, with a median of 93 atoms and an interquartile range of 61 to 127 atoms, including 36{,}072 structures above 150 atoms. The set covers all 83 elements from hydrogen through bismuth, charges from $-10$ to $+10$, and multiplicities from 1 to 11, with 35\% neutral structures and 82\% singlets across all five \ac{OMol25} domains (Figure~\ref{fig:validation_distribution}).

\subsection{\acs{DFT} Fine-Tuning, Test, and Scaling Cohorts}\label{app:dft_coverage}
For Stage-2 fine-tuning, we assemble 3{,}451 analytical $\omega$B97M-D4/def2-TZVPD Hessians in ORCA from \ac{OMol25} structures disjoint from the 1{,}078-structure test benchmark. These fine-tuning structures span 2 to 98 atoms (median 22 atoms, 90th percentile 53 atoms, with 30 structures above 80 atoms) and include 1{,}503 charged species, 1{,}437 open-shell states, and 1{,}350 neutral singlets (Table~\ref{tab:datasets}).

\begin{figure}[tbp]
\centering
\includegraphics[width=\linewidth]{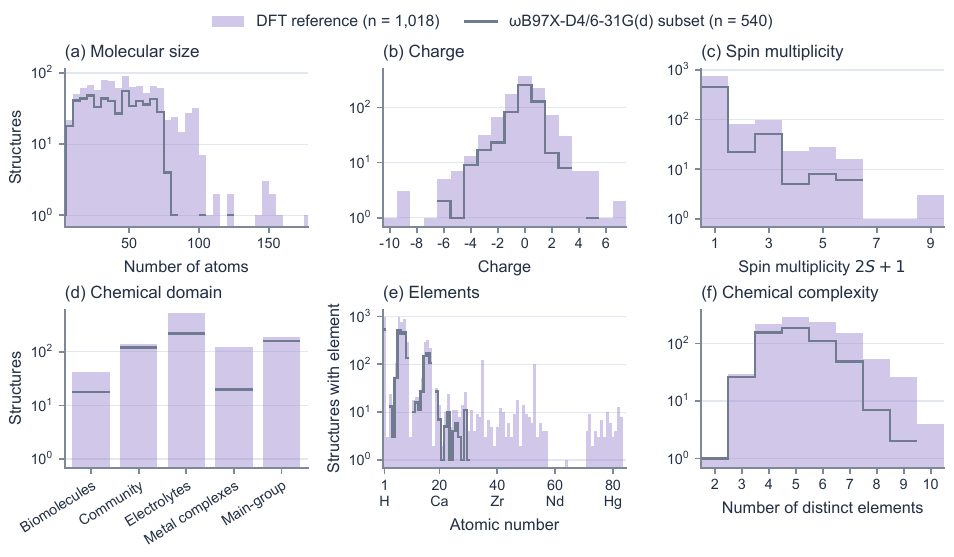}
\caption{Chemical diversity of the 1{,}018 valid \ac{DFT} test Hessians (filled) and the 540-structure small-basis $\omega$B97X-D4/6-31G(d) subset (outline) across (a) molecular size, (b) net charge, (c) spin multiplicity, (d) chemical domain, (e) element coverage, and (f) number of distinct elements. The small-basis subset closely matches the composition of the full test set.}
\label{fig:dft_coverage}
\end{figure}

Figure~\ref{fig:dft_coverage} shows the chemical diversity of the 1{,}018 \ac{DFT} test Hessians that pass the quality checks, alongside the 540-structure subset that also has $\omega$B97X-D4/6-31G(d) Hessians (interatomic pair-distance distributions appear in Appendix~\ref{app:range}, Figure~\ref{fig:pairwise_distances}). The test selection contains 1{,}000 structures with at most 75 atoms, 250 with 76 to 100 atoms, and 14 with 101 to 175 atoms from a size-stratified cohort (Section~\ref{sec:dft_data}).

\textbf{Scaling and macromolecular cohorts.}
For the size-scaling evaluation in Figure~\ref{fig:accuracy_vs_size}a, we combine the 895 filtered test structures with 36 additional 100 to 140 atom analytical $\omega$B97M-D4/def2-TZVPD structures ($n=931$). Figure~\ref{fig:accuracy_vs_size}b tests 72 larger \ac{OMol25} and cluster structures from 154 to 675 atoms with net charges $-4$ to $+9$ using central-difference \ac{DFT} \acp{HVP}. This cohort spans 65 $\omega$B97M-V/def2-TZVPD and 7 solvated $\omega$B97M-D4/def2-TZVPD systems, plus a paired $N=405, q=+5$ versus Cl$^{-}$-neutralized $N=410, q=0$ control. Figure~\ref{fig:accuracy_vs_size}c evaluates 52 moderate-charge ($|Q|\le 9$) \ac{OOD} \ac{PDB} structures spanning 363 to 14{,}724 atoms against finite-difference \acp{HVP} of the backbone. In Section~\ref{sec:macromolecules}, geometry optimization covers 10 proteins from 2{,}262 to 78{,}530 atoms (Appendix~\ref{app:large_relaxation}), and normal-mode analysis covers 5 equilibrium proteins from 438 to 7{,}516 atoms (Appendix~\ref{app:large_nma}). Vibrational thermodynamics evaluates conformer ensembles from 73 to 855 atoms, 9 dry globular proteins up to 102{,}089 atoms, and 3 molecular crystals (Appendix~\ref{app:large_thermo}).

\subsection{Filtered Test Subset}\label{app:reasonable_chemistry}
To evaluate models on standard molecular regimes without extreme gas-phase outliers, we define an 895-structure subset of the 1{,}018 valid \ac{DFT} Hessians (cutoffs overlaid in Figure~\ref{fig:scf_charge_spin_accuracy}). A structure enters this subset if it passes the reference quality check, satisfies the size-dependent charge cutoff $|Q| \le 2 + N/50$ for atom count $N$, has spin multiplicity $2S + 1 \le 6$ ($S \le 5/2$), and has maximum atomic force $f_{\max} \le 10~\text{eV/\AA}$. These three element-agnostic cutoffs reflect both chemical scope and reference reliability. High-charge outliers beyond the charge envelope are unscreened multi-ion electrolyte clusters in the gas phase reaching $|Q| = 10$, while high-spin states with $2S + 1 \ge 7$ fail ORCA reference checks at 76\% (19 of 25). No periodic-table exclusion is required. The reference quality check removes 43 of 52 lanthanide structures (83\% failure rate, or 43 of the 60 total reference failures). The charge, spin, and force cutoffs remove 4 of the remaining 9, so 5 closed-$f$-shell La/Lu complexes remain alongside 161 $d$-block transition-metal structures (95\% reference pass rate).

The resulting 895 structures span 455 electrolytes, 182 main-group reactivity structures, 115 metal complexes, 100 community structures, and all 43 biomolecules, and all evaluated methods converge on every structure. Relative to the full 1{,}017-structure set, filtering lowers 90th-percentile backbone errors by roughly 20\% while leaving method rankings unchanged. Table~\ref{tab:hessian_accuracy} and Figure~\ref{fig:reference_baselines} report primary accuracy on this 895-structure subset, while Table~\ref{tab:accuracy_subsets} reports the full 1{,}017-structure set. We release the full 1{,}078-structure index and its per-criterion flags as part of the benchmark.
\FloatBarrier

\section{Inference Protocol}
\label{app:inference}

\subsection{Hardware, Workload, and Autograd Baselines}
We run all inference benchmarks on a single H100 80~GB \ac{GPU} (79~GiB usable memory). For UMA, HIP-Orb, and UMA autograd, we evaluate the same ten \ac{OMol25} geometries at each of eleven atom counts (10, 20, 35, 50, 70, 100, 150, 200, 250, 300, and 350), whereas the OrbMol-v2 autograd curves use three geometries per size. For every geometry, we run one warm-up call followed by three timed calls, synchronizing the \ac{GPU} before and after each call. Batched \ac{HIP} timings repeat a single geometry at fixed composition, charge, spin, and task. Our timings include host-to-device input transfer, graph building, a fresh backbone pass, head evaluation, and dense Hessian assembly for \ac{HIP}, while warm-up and expert-merge setup stay outside measured prediction time.

\textbf{Autograd baselines.}
For UMA-S-1.2, we benchmark the official FAIRChem 2.21.0 scalar-loop and vectorized Hessian implementations in \ac{FP32} with \ac{TF32} disabled. We use pre-merged experts and enable activation checkpointing once uncheckpointed runs exhaust \ac{GPU} memory. A previous version of the implementation built an unnecessary third-order graph, so we apply the upstream fix that sets \texttt{create\_graph=False} on the outer derivative while keeping the force graph. We omit \texttt{torch.compile} because compilation failed our test. We evaluate OrbMol-v2 with the same differentiation methods.
% Both models complete scalar-loop differentiation through 350 atoms, whereas vectorized differentiation exceeds \ac{GPU} memory past 50 atoms for UMA-S-1.2 and past 70 atoms for OrbMol-v2.

\subsection{HIP-UMA and HIP-Orb Inference}
We benchmark HIP-UMA-DFT across \ac{OMol25} dense, protein dense, chunked all-pairs, and chunked 20~\AA{} modes on the frozen UMA-S-1.2 backbone with permanent expert merging. For inference speed, we use custom Triton kernels for dual-cutoff pair building, compact Wigner rotations, fused radial and message layers, fused block readout, and dense assembly tiled over edges. We verified that merged and unmerged experts produce identical predictions across all ten geometries in six precision, size, and batch configurations. In \ac{FP32} with \ac{TF32} disabled, the fused path uses no half-precision casts and matches eager \ac{FP32} to $4.7\times10^{-6}$ relative Frobenius error. In mixed precision, we run backbone matrix inputs and head edge operations in \ac{FP16} while keeping second-convolution outputs, final projections, and reductions in \ac{FP32}, which matches eager \ac{FP32} within $1.8\times10^{-4}$ relative Frobenius error. At 350 atoms and batch size one, HIP-UMA runs in 57~ms and 7.9~GiB (17~Hessians/s) in \ac{FP32}, compared with 14~ms and 1.9~GiB (71~Hessians/s) in mixed precision.

\textbf{HIP-Orb inference and chunked evaluation.}
For HIP-Orb, we run the frozen OrbMol-v2 backbone in \ac{FP32} with \ac{TF32} enabled and \ac{BF16} head matrix products. At 350 atoms and batch size one, dense HIP-Orb reaches 26~Hessians/s in 1.7~GiB, compared with 16~Hessians/s (1.8~GiB) with six-step rigid-body projection and 17~Hessians/s (3.1~GiB) in strict \ac{FP32} with \ac{TF32} disabled. To evaluate \acp{HVP} on large proteins without storing dense all-pair matrices, we combine row-blocked electrostatics and radius search, banded \ac{CSR} message passing, chunked undirected readout, matrix-free polarization from charge flux in \ac{FP64}, and sparse \ac{ZBL}. This path evaluates the 13{,}212-atom protein 5CSC (3.5M readout pairs) in 6.8\,s and 8.8\,GiB.

Standard dense evaluation keeps every per-edge activation of the Hessian graph in \ac{GPU} memory simultaneously. To remove this limit on large proteins, chunked HIP-UMA evaluates the same head modules over fixed-size edge chunks and accumulates node messages before each node update, so peak memory scales with chunk size and Hessian output rather than total edge count. Paired with Triton cell-list neighbor search at the 20~\AA{} readout cutoff, this path avoids both $O(E)$ activation memory growth and $O(N^2)$ dense matrix allocation.

\textbf{Precision sensitivity controls.}
To check whether \ac{TF32} degrades autograd Hessians, we run a paired comparison with \ac{TF32} on and off on the same H100 across each geometry and autograd method, alternating precision order across jobs. Across 46 successful pairs (20 vectorized pairs exhaust memory under both settings), the median relative Hessian Frobenius discrepancy is 0.03\%, but the maximum reaches 1.6\% on a 300-atom geometry (an 89~cm$^{-1}$ frequency shift, with up to 1.3\% repeat variation in \ac{TF32} scalar-loop runs). We therefore disable \ac{TF32} in the primary autograd benchmarks.

We also test HIP-UMA precision sensitivity on 10{,}027 held-out geometries using one fixed checkpoint on A100 80~GB \acp{GPU}. Relative to \ac{FP32}, mixed precision raises mean absolute entry error against autograd by under 1\% and eigenvalue \ac{MAE} by 3\%, while leaving mean lowest-mode overlap unchanged at 0.79.

\subsection{Aggregation and Memory Limits}
For each geometry, we report throughput $B/t$ from the median call time $t$ and peak allocated memory as the maximum across the three timed calls. Curves plot medians across geometries with min-max bands, and we plot a point only when every geometry at that atom count completes under the same configuration without extrapolating failed calls. We report peak memory in GiB for the full batch.

\begin{figure}[tbp]
\centering
\includegraphics[width=0.86\linewidth]{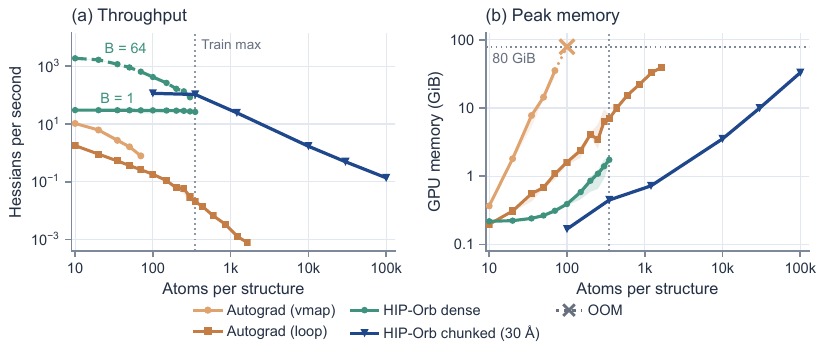}
\caption{Hessian throughput and peak memory of HIP-Orb and OrbMol-v2 autograd from 10 to 100{,}000 atoms on one H100 80~GB \ac{GPU} for (a) Hessians per second and (b) peak memory at batch size 1. Medians and min-max bands span \ac{OMol25} geometries up to 350 atoms and single proteins or \ac{PDB} 1AON assemblies beyond 350 atoms. Dense HIP-Orb reaches 26~Hessians/s at 350 atoms (batch size 1, 1.7~GiB) and 1{,}891~Hessians/s at 10 atoms (batch size 64).}
\label{fig:efficiency_orb}
\end{figure}

In dense mode, HIP-UMA-DFT completes all eleven atom counts through 350 atoms at every tested batch size without memory failures, peaking at 5.8~GiB at batch size 128 in mixed precision and 13~GiB at batch size 64 in \ac{FP32}. On single proteins at batch size one, dense HIP-UMA-DFT scales through 4{,}968 atoms (0.4~s, 4.6~GiB), chunked all-pairs through 63{,}536 atoms (147~s, 70~GiB), and chunked 20~\AA{} through the 200{,}662-atom proteasome (23~s, 24~GiB). In mixed precision, dense HIP-Orb completes all sizes through 350 atoms at batch size 32, 300 atoms at batch size 64, and 150 atoms at batch size 128 (Figure~\ref{fig:efficiency_orb}).

\section{Hessian and Vibrational Metrics}
\label{app:metrics}

\subsection{Vibrational Metrics and Aggregation}
We evaluate Hessian predictions in vibrational space by mass weighting the Hessian and projecting out rigid translations and rotations with the Eckart basis, which leaves the signed curvature in the molecular vibrational directions. Let $\mathbf M$ repeat each \ac{ASE}~\citep{larsen2017ase} standard atomic mass along its three Cartesian coordinates, and let $\mathbf U$ span the orthonormal complement of the mass-weighted rigid translations and rotations at the reference geometry. Applying these same masses and basis to each prediction and reference gives the reduced matrices
\begin{equation}
 \mathbf K=\mathbf U^{\mathsf T}\mathbf M^{-1/2}\mathbf H\mathbf M^{-1/2}\mathbf U,
 \qquad
 \widehat{\mathbf K}=\mathbf U^{\mathsf T}\mathbf M^{-1/2}\widehat{\mathbf H}\mathbf M^{-1/2}\mathbf U.
 \label{eq:vibrational}
\end{equation}
The number of vibrational directions is $d=3N-6$ for a nonlinear molecule and $d=3N-5$ for a linear molecule, and we use the same linearity criterion when constructing the projection and computing rotational thermochemistry.

We report two primary errors on the shared reduced matrices, namely their relative Frobenius error and the \ac{MAE} of their eigenvalues,
\begin{equation}
 \epsilon_F=\frac{\|\widehat{\mathbf K}-\mathbf K\|_F}{\|\mathbf K\|_F},
 \qquad
 \epsilon_\lambda=\frac{1}{d}\sum_{a=1}^{d}|\widehat\lambda_a-\lambda_a|.
\end{equation}
Eigenvalue \acp{MAE} are reported in eV/(\AA$^2$\,amu). We sort eigenvalues algebraically before comparison, including negative values. We omit a metric when the reference norm is zero or the vibrational space is empty, and otherwise each structure contributes one value before aggregation. Eq.~\ref{eq:loss} (expanded in Eq.~\ref{eq:loss_orb}) defines the Stage-1 pretraining objectives, whereas our accuracy metrics evaluate the projected vibrational matrix. At nonstationary geometries, the projected spectra measure local curvature rather than equilibrium vibrational frequencies.

After unit conversion, the eigenvalues of $\mathbf K$ determine the signed frequencies, with negative signed frequencies assigned to negative eigenvalues so that unstable curvature remains distinct from stable curvature. We measure lowest-mode overlap $|\cos(\mathbf v_1,\hat{\mathbf v}_1)|$ as the absolute inner product of the normalized eigenvectors of the lowest eigenvalue in the same mass-weighted basis. The overlap ranges from zero to one.

The rotation test measures whether a prediction transforms covariantly with the geometry by comparing the prediction for a rotated geometry with the transformed prediction for the original geometry. For a proper rotation $\mathbf Q$, the full Cartesian transformation is $\mathbf I_N\otimes\mathbf Q$, and after transforming both predictions into the same Cartesian frame, mass weighting and projection with a common Eckart basis give the normalized projected Frobenius discrepancy.

\textbf{Aggregation.}\label{app:statistics}
We first compute each metric for each structure and then report the median over structures, unless a table or figure states a different statistic. The \ac{DFT} selection has a representative part and a part that oversamples rare chemistries. We do not apply sampling weights, so aggregate errors describe the selected structures rather than the \ac{OMol25} population. Training and validation structures remain separate throughout model selection and evaluation.

\subsection{Symmetry Diagnostics of HIP-Orb}\label{app:symmetry_errors}
An analytical Hessian is rotation equivariant and translation invariant. Table~\ref{tab:symmetry} reports symmetry diagnostics for HIP-Orb across all 1{,}018 valid \ac{DFT} structures (averaged over three random $SO(3)$ rotations per structure). Because the Cartesian head is equivariant under $O(3)$ and pair-symmetric by design (median maximum asymmetry below $10^{-3}$~meV/\AA$^2$), pairing it with Peter-Weyl scalar purity gates lowers rotation \ac{RMSE} below OrbMol-v2 autograd and nearly an order of magnitude below a non-equivariant attention baseline. Setting diagonal blocks via the symmetric \ac{ASR} enforces zero global translational energy while leaving an antisymmetric off-diagonal residual on each atom, which rigid-body projection reduces below $0.1$~meV/\AA$^2$ (Table~\ref{tab:symmetry}).

\begin{table}[tbp]
\centering
\footnotesize
\caption{Rotational and translational symmetry errors of Cartesian HIP-Orb (1M) and OrbMol-v2 autograd Hessians across all 1{,}018 valid \ac{DFT} structures (medians in meV/\AA$^2$ over three Haar $SO(3)$ rotations per structure). Because the Cartesian head is equivariant under $O(3)$, end-to-end rotation \ac{RMSE} drops from 41\,meV/\AA$^2$ (non-equivariant attention head) to 5.3 to 5.6\,meV/\AA$^2$, below OrbMol-v2 autograd (7.1\,meV/\AA$^2$).}
\label{tab:symmetry}
\vspace{2pt}
\begin{NiceTabular}{@{}lccc@{}}
\toprule
Model & \shortstack{Rotation \acs{RMSE}\\(meV/\AA$^2$)$\downarrow$} & \shortstack{Zero-mode violation\\mean (meV/\AA$^2$)$\downarrow$} & \shortstack{Zero-mode violation\\max (meV/\AA$^2$)$\downarrow$}\\
\midrule
HIP-Orb (Cartesian, raw) & 5.6 & 59 & 246\\
HIP-Orb-DFT (Cartesian, raw) & 5.4 & 61 & 249\\
\rowcolor{mintbg} HIP-Orb-DFT (Cartesian, projected) & \textbf{5.3} & \textbf{$<$0.1} & \textbf{$<$0.1}\\
OrbMol-v2 autograd & 7.1 & $<$0.1 & $<$0.1\\
\bottomrule
\end{NiceTabular}
\par\vspace{3pt}
\begin{minipage}{\linewidth}\scriptsize
Rotation \ac{RMSE} compares $\mathbf H(\mathbf Q\mathbf x)$ with $(\mathbf I_N\otimes\mathbf Q)\mathbf H(\mathbf x)(\mathbf I_N\otimes\mathbf Q)^{\mathsf T}$, and zero-mode violation measures $\lVert\sum_j \mathbf{H}_{ij}\rVert_F$ per atom $i$. Rigid-body projection removes off-diagonal block curl to $1.7\times 10^{-3}$ mean and $4.6\times 10^{-3}$\,meV/\AA$^2$ max.
\end{minipage}
\end{table}

\section{Reference Accuracy Diagnostics}
\label{app:reference_accuracy}

\begin{figure}[tbp]
\centering
\includegraphics[width=\linewidth]{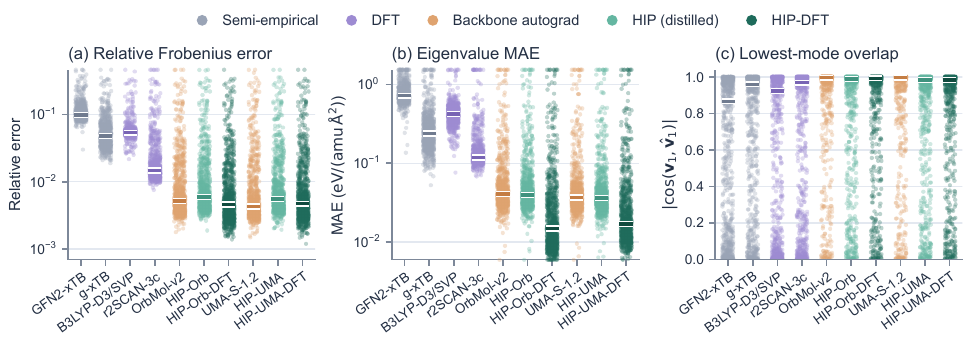}
\caption{Per-structure accuracy against $\omega$B97M-D4/def2-TZVPD Hessians on the primary test set of 895 structures across baseline, autograd, and \ac{HIP} models for (a) relative Frobenius error after Eckart projection, (b) eigenvalue \ac{MAE} in eV/(\AA$^2$\,amu), and (c) lowest-mode overlap $|\cos(\mathbf v_1,\hat{\mathbf v}_1)|$. Markers show individual structures (with out-of-range values clipped to plot edges) and horizontal bars mark unclipped medians. Both \ac{HIP}-DFT heads halve eigenvalue error relative to autograd and outperform every semiempirical and low-cost \ac{DFT} baseline.}
\label{fig:reference_baselines}
\end{figure}

\subsection{Reference Quality Checks and Sum-Rule Correction}
The full \ac{DFT} comparison in Table~\ref{tab:accuracy_subsets} uses 1{,}017 of the 1{,}078 completed \ac{DFT} Hessians, while Table~\ref{tab:hessian_accuracy} and Figure~\ref{fig:reference_baselines} report the 895-structure filtered subset (Appendix~\ref{app:reasonable_chemistry}). We first exclude 60 structures whose reference Hessian exceeds 300~eV/\AA$^2$ in any entry, 6.5~eV/\AA$^2$ in any translational row sum, or 50~eV/\AA{} in any force component. These quality checks use only the raw \ac{DFT} output, so selection does not depend on any model. Our ORCA inputs disabled translational-invariance projection (\texttt{TransInvar false}), which left an element-specific constant of up to 5.8~eV/\AA$^2$ on same-atom blocks for atomic numbers 18 to 36. After quality filtering, we apply the \ac{ASR} to all ORCA Hessians before every comparison by setting each same-atom block to minus the symmetrized sum of its pair blocks. Across 12 structures recomputed with the ORCA default, this correction matches ORCA within $5\times10^{-4}$~eV/\AA$^2$ in every entry.

\subsection{Baseline Protocols}
Of the 1{,}018 valid \ac{DFT} structures, one has no GFN2-xTB Hessian because its \ac{SCF} fails to converge. We compute GFN2-xTB Hessians using the numerical Hessian mode of \texttt{xtb} at the fixed geometry, with two structures converging at electronic temperatures of 1{,}000 or 5{,}000~K. For g-xTB~2.0.1, the built-in numerical Hessian did not reproduce central differences of its own analytical gradients on a 20-structure test because displaced geometries converge only to a loose default accuracy of 0.3 that \texttt{-{}-acc} does not override. We therefore compute g-xTB Hessians by symmetrized central differences of analytical gradients with a 0.005~bohr step. Each displaced calculation starts from the converged undisplaced wavefunction at tight accuracy (\texttt{-{}-acc 0.01}). Under these settings, 1{,}049 of 1{,}078 structures converge at 300~K, 25 require 1{,}000 to 5{,}000~K, and 4 converge at accuracy 0.1. Seventy-seven Hessians (72 open-shell) trigger the 0.97~eV/\AA$^2$ asymmetry warning before symmetrization and are flagged in the released metadata.

To compare with cheaper \ac{DFT}, we repeat the analysis on 540 structures with $\omega$B97X/6-31G(d) (the HORM level~\citep{cui2025horm}) and $\omega$B97X-D4/6-31G(d) Hessians (Table~\ref{tab:accuracy_subsets}). All \ac{HIP} models achieve lower median relative Frobenius error and eigenvalue \ac{MAE} than either small-basis \ac{DFT} method, and HIP-Orb-DFT leads in lowest-mode overlap.

% Full 1,017-structure DFT set and subset baselines against wB97M-D4/def2-TZVPD for HIP. Medians over structures (correct negative count: percentage).
% Source: data/hip_accuracy/dft1078_per_structure_metrics.parquet (tools/build_dft_tables.py, values in data/hip_accuracy/dft_table_values.json).
%   1,017-structure set: in_autograd_hip_dft_clipped;
%   540-structure set: in_all_methods_hip_dft_clipped; 616-structure set: in_autograd_hip_dft_clipped_aimnet2.
\begin{table}[tbp]
\centering\scriptsize
\renewcommand{\arraystretch}{1.08}
\setlength{\tabcolsep}{1.8pt}
\caption{Accuracy stratified by spin state on the 895 primary test structures (top) and comparisons against $\omega$B97M-D4/def2-TZVPD Hessians across all 1{,}017 valid \ac{DFT} structures, 540 structures with small-basis \ac{DFT} Hessians, and 616 structures supported by AIMNet2-NSE (bottom). Entries are medians over mass-weighted, Eckart-projected Hessians (\acp{MAE} in eV/(\AA$^2$\,amu), best row values bold). Including extreme charges, high-spin states above $2S+1=6$, and large forces preserves method rankings relative to Table~\ref{tab:hessian_accuracy}.}
\label{tab:accuracy_subsets}
\begin{tabular*}{\textwidth}{@{\extracolsep{\fill}}l*{10}{c}@{}}
\toprule
& \multicolumn{2}{c}{Semiempirical} & \multicolumn{2}{c}{Cheaper \acs{DFT}} & \multicolumn{2}{c}{Autograd} & \multicolumn{2}{c}{HIP-UMA} & \multicolumn{2}{c}{HIP-Orb}\\
\cmidrule(lr){2-3}\cmidrule(lr){4-5}\cmidrule(lr){6-7}\cmidrule(lr){8-9}\cmidrule(l){10-11}
Metric & \shortstack{GFN2-\\xTB} & g-xTB & \shortstack{B3LYP-\\D3/SVP} & \shortstack{r2SCAN-\\3c$^*$} & \shortstack{UMA-\\S-1.2} & \shortstack{OrbMol-\\v2} & Dist. & \shortstack{DFT-\\FT} & Dist. & \shortstack{DFT-\\FT}\\
\midrule
\multicolumn{11}{@{}l}{\textit{895 primary test structures, spin multiplicity one ($n = 703$)}}\\
RelFrob $\downarrow$ & 0.098 & 0.047 & 0.053 & 0.014 & \textbf{0.0038} & 0.0045 & 0.0049 & 0.0040 & 0.0052 & 0.0039\\
Eigenvalue \acs{MAE} $\downarrow$ & 0.71 & 0.24 & 0.42 & 0.12 & 0.034 & 0.037 & 0.034 & 0.015 & 0.037 & \textbf{0.012}\\
$|\cos \mathbf{v}_1|$ $\uparrow$ & 0.913 & 0.978 & 0.943 & 0.982 & \textbf{0.999} & 0.998 & 0.990 & 0.991 & 0.994 & 0.996\\
Correct negative count (\%) $\uparrow$ & 30.2 & 33.4 & 9.4 & 12.9 & 54.9 & 54.9 & 46.1 & 50.9 & 47.1 & \textbf{62.2}\\
\addlinespace[2pt]
\multicolumn{11}{@{}l}{\textit{895 primary test structures, spin multiplicity greater than one ($n = 192$)}}\\
RelFrob $\downarrow$ & 0.11 & 0.054 & 0.056 & 0.026 & \textbf{0.018} & 0.021 & 0.020 & 0.020 & 0.021 & 0.019\\
Eigenvalue \acs{MAE} $\downarrow$ & 0.80 & 0.25 & 0.46 & 0.15 & 0.061 & 0.085 & 0.064 & \textbf{0.052} & 0.083 & 0.054\\
$|\cos \mathbf{v}_1|$ $\uparrow$ & 0.459 & 0.835 & 0.793 & 0.882 & \textbf{0.941} & 0.934 & 0.774 & 0.790 & 0.804 & 0.865\\
Correct negative count (\%) $\uparrow$ & 24.5 & 29.2 & 8.9 & 15.0 & 35.4 & 34.9 & 28.1 & 31.2 & \textbf{38.5} & 37.5\\
\bottomrule
\end{tabular*}

\vspace{6pt}

\begin{tabular*}{\textwidth}{@{\extracolsep{\fill}}l*{11}{c}@{}}
\toprule
& \multicolumn{2}{c}{Semiempirical} & \multicolumn{2}{c}{\acs{DFT}, 6-31G(d)} & \multicolumn{3}{c}{Autograd} & \multicolumn{2}{c}{HIP-UMA} & \multicolumn{2}{c}{HIP-Orb}\\
\cmidrule(lr){2-3}\cmidrule(lr){4-5}\cmidrule(lr){6-8}\cmidrule(lr){9-10}\cmidrule(l){11-12}
Metric & \shortstack{GFN2-\\xTB} & g-xTB & $\omega$B97X & \shortstack{$\omega$B97X-\\D4} & \shortstack{AIMNet2-\\NSE} & \shortstack{UMA-\\S-1.2} & \shortstack{OrbMol-\\v2} & Dist. & \shortstack{DFT-\\FT} & Dist. & \shortstack{DFT-\\FT}\\
\midrule
\multicolumn{12}{@{}l}{\textit{All 1{,}017 valid \acs{DFT} structures (all six baselines converge)}}\\
RelFrob $\downarrow$ & 0.10 & 0.049 & \na & \na & \na & \textbf{0.0046} & 0.0057 & 0.0060 & 0.0052 & 0.0065 & 0.0051\\
Eigenvalue \acs{MAE} $\downarrow$ & 0.72 & 0.24 & \na & \na & \na & 0.037 & 0.041 & 0.037 & 0.019 & 0.040 & \textbf{0.017}\\
$|\cos \mathbf{v}_1|$ $\uparrow$ & 0.863 & 0.956 & \na & \na & \na & \textbf{0.997} & 0.996 & 0.981 & 0.984 & 0.988 & 0.993\\
Correct negative count (\%) $\uparrow$ & 28.3 & 32.4 & \na & \na & \na & 50.0 & 50.1 & 41.2 & 45.0 & 44.7 & \textbf{55.6}\\
\addlinespace[2pt]
\multicolumn{12}{@{}l}{\textit{\quad Spin multiplicity one, 764 structures}}\\
RelFrob $\downarrow$ & 0.099 & 0.047 & \na & \na & \na & \textbf{0.0039} & 0.0047 & 0.0051 & 0.0043 & 0.0054 & 0.0042\\
Eigenvalue \acs{MAE} $\downarrow$ & 0.71 & 0.24 & \na & \na & \na & 0.035 & 0.038 & 0.034 & 0.015 & 0.037 & \textbf{0.013}\\
$|\cos \mathbf{v}_1|$ $\uparrow$ & 0.910 & 0.977 & \na & \na & \na & \textbf{0.999} & 0.998 & 0.989 & 0.990 & 0.994 & 0.996\\
Correct negative count (\%) $\uparrow$ & 30.8 & 34.4 & \na & \na & \na & 55.9 & 56.3 & 46.1 & 50.7 & 47.9 & \textbf{62.0}\\
\addlinespace[2pt]
\multicolumn{12}{@{}l}{\textit{\quad Spin multiplicity greater than one, 253 structures}}\\
RelFrob $\downarrow$ & 0.11 & 0.060 & \na & \na & \na & 0.023 & 0.025 & 0.023 & \textbf{0.022} & 0.025 & \textbf{0.022}\\
Eigenvalue \acs{MAE} $\downarrow$ & 0.78 & 0.25 & \na & \na & \na & 0.065 & 0.086 & 0.065 & \textbf{0.055} & 0.083 & 0.057\\
$|\cos \mathbf{v}_1|$ $\uparrow$ & 0.478 & 0.816 & \na & \na & \na & 0.921 & \textbf{0.922} & 0.754 & 0.781 & 0.807 & 0.875\\
Correct negative count (\%) $\uparrow$ & 20.9 & 26.5 & \na & \na & \na & 32.4 & 31.6 & 26.5 & 28.1 & 35.2 & \textbf{36.0}\\
\midrule
\multicolumn{12}{@{}l}{\textit{540 structures with small-basis \acs{DFT} Hessians}}\\
RelFrob $\downarrow$ & 0.10 & 0.050 & 0.055 & 0.056 & \na & \textbf{0.0042} & 0.0051 & 0.0056 & 0.0049 & 0.0059 & 0.0048\\
Eigenvalue \acs{MAE} $\downarrow$ & 0.74 & 0.25 & 0.45 & 0.47 & \na & 0.036 & 0.039 & 0.036 & 0.018 & 0.038 & \textbf{0.017}\\
$|\cos \mathbf{v}_1|$ $\uparrow$ & 0.917 & 0.976 & 0.991 & 0.990 & \na & \textbf{0.999} & 0.998 & 0.988 & 0.990 & 0.993 & 0.996\\
Correct negative count (\%) $\uparrow$ & 32.2 & 36.5 & 21.3 & 16.1 & \na & 59.6 & 58.7 & 48.5 & 53.0 & 52.6 & \textbf{66.9}\\
\midrule
\multicolumn{12}{@{}l}{\textit{616 structures with elements supported by AIMNet2-NSE}}\\
RelFrob $\downarrow$ & 0.098 & 0.049 & \na & \na & 0.059 & \textbf{0.0039} & 0.0046 & 0.0051 & 0.0042 & 0.0054 & 0.0041\\
Eigenvalue \acs{MAE} $\downarrow$ & 0.71 & 0.25 & \na & \na & 0.28 & 0.035 & 0.038 & 0.035 & 0.016 & 0.038 & \textbf{0.013}\\
$|\cos \mathbf{v}_1|$ $\uparrow$ & 0.935 & 0.983 & \na & \na & 0.845 & \textbf{0.999} & 0.998 & 0.990 & 0.992 & 0.994 & 0.996\\
Correct negative count (\%) $\uparrow$ & 34.3 & 36.2 & \na & \na & 27.6 & 55.8 & 55.7 & 46.9 & 51.8 & 50.3 & \textbf{64.1}\\
\bottomrule
\end{tabular*}
\par\vspace{3pt}
\begin{minipage}{\linewidth}\scriptsize
$^*$r2SCAN-3c converged on 890 of 895 structures (703 singlets, 187 open-shell). B3LYP-D3/SVP denotes B3LYP-D3(BJ)/def2-SVP, and Dist.\ / DFT-FT denote distilled and \ac{DFT} fine-tuned \ac{HIP} checkpoints (Cartesian 1M for HIP-Orb).
\end{minipage}
\end{table}

\textbf{AIMNet2-NSE autograd Hessians.}
Table~\ref{tab:accuracy_subsets} also compares AIMNet2-NSE on the 616 valid reference structures containing only its supported elements (H, B, C, N, O, F, Si, P, S, Cl, As, Se, Br, and I). We evaluate member 0 of the four-member ensemble at the original geometry, total charge, and spin multiplicity, and recompute medians for all methods on this shared cohort. AIMNet2-NSE improves on GFN2-xTB in eigenvalue \ac{MAE} and sits close to g-xTB, though its lowest-mode overlap trails both semiempirical baselines and \ac{HIP}.

\textbf{Finite-difference baselines.}
Finite differences of the forces are the standard way to obtain a Hessian from a model without second derivatives. To test whether they are more accurate than autograd, we compute central-difference Hessians of UMA-S-1.2 and OrbMol-v2 on all 1{,}017 valid \ac{DFT} structures (Table~\ref{tab:accuracy_subsets}) using a 0.0025~\AA{} step ($6N$ force evaluations) in single precision and symmetrizing the result. Calibration on 96 structures selected this step to minimize error against autograd at $1.6\times10^{-4}$~eV/\AA$^2$ mean absolute entry error. Finite-difference and autograd Hessians match in accuracy against \ac{DFT}, with median entry differences under 0.4\% and lowest-mode overlap differences under 0.001 (0.997 for UMA-S-1.2 and 0.996 for OrbMol-v2). Both methods differ in cost rather than accuracy, so the autograd comparisons in Section~\ref{sec:results} also hold for finite differences.

\subsection{Large-Molecule and Cluster Accuracy}
\begin{figure}[tbp]
\centering
\includegraphics[width=\linewidth]{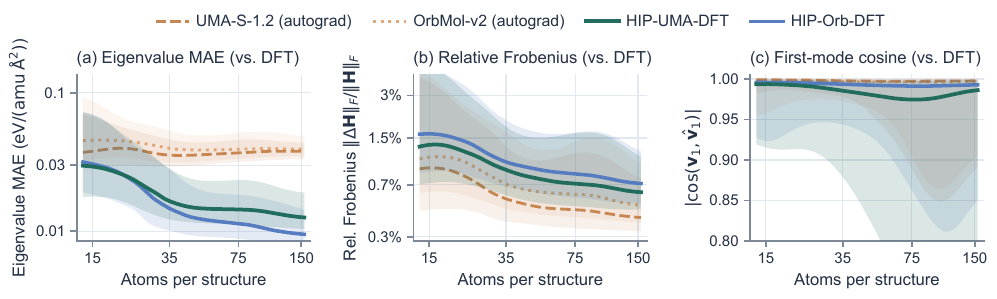}
\caption{Analytical \ac{DFT} accuracy versus molecular size across 931 structures ($N = 4$ to $175$, smoothed medians and interquartile bands) for (a) eigenvalue \ac{MAE}, (b) relative Frobenius error, and (c) lowest-mode overlap $|\cos(\mathbf v_1, \hat{\mathbf v}_1)|$. Relative Frobenius error falls with size for all four models, whereas only \ac{DFT}-refined \ac{HIP} follows that drop in eigenvalue \ac{MAE}.}
\label{fig:small_mol_metrics_vs_size}
\end{figure}

Figure~\ref{fig:small_mol_metrics_vs_size} breaks down analytical \ac{DFT} accuracy across molecular size on the 931-structure cohort ($N = 4$ to $175$). Relative Frobenius error falls roughly twofold with atom count for all four models as the test set shifts from strained small intermediates ($N \le 25$) to larger organic, electrolyte, and biomolecular systems, while lowest-mode overlap stays near 0.99. In eigenvalue \ac{MAE}, both autograd models stay near 0.04~eV/(\AA$^2$\,amu). We hypothesize that training only on energies and forces leaves a residual eigenvalue error that does not shrink with system size, which \ac{DFT} fine-tuning reduces so that HIP-UMA-DFT and HIP-Orb-DFT continue to improve on larger molecules.

Table~\ref{tab:an100_accuracy} details accuracy on the molecules of 100 to 140 atoms with analytical \ac{DFT} Hessians ($n=20$ filtered full-matrix spectra) and the 72 larger clusters of 154 to 675 atoms evaluated with finite-difference \ac{DFT} \acp{HVP}, including the paired $N=405, q=+5$ versus Cl$^{-}$-neutralized $N=410, q=0$ charge control. Both \ac{HIP}-DFT heads maintain flat curvature error across net charge $|q| = 0$ to $8$ and outperform autograd on the 100 to 140 atom analytical \ac{DFT} spectra.

\begin{table}[tbp]
\caption{Large-system \ac{DFT} scaling on 154 to 675 atom clusters (top, smooth-probe Rayleigh curvature and teacher \ac{HVP} errors in percent) and analytical $\omega$B97M-D4/def2-TZVPD Hessians on 100 to 140 atom molecules (bottom, eigenvalue \ac{MAE} in meV/(\AA$^2$\,amu), RelFrob in percent). Cartesian HIP-Orb-DFT matches OrbMol-v2 autograd on large-cluster probes and outperforms autograd on 100 to 140 atom spectra.}
\label{tab:an100_accuracy}
\centering\scriptsize
\setlength{\tabcolsep}{2.0pt}
\begin{NiceTabular*}{\textwidth}{@{\extracolsep{\fill}}l*{8}{c}@{}}
\toprule
\multicolumn{9}{@{}l}{\textit{Finite-difference \acs{HVP} accuracy on smooth probes vs.\ \acs{DFT} ($n=72$, 154 to 675 atoms) and vs.\ teacher ($N>350$, $n=9$ / 15 probes)}} \\
Model & Med (\%) & Mean (\%) & Max (\%) & \shortstack{Curv.\\Ratio} & $N=405$ & $N=410$ & $N=675$ & \shortstack{\acs{HVP} vs.\\Teacher (\%)} \\
\midrule
UMA-S-1.2 autograd & 0.93 & 1.51 & 9.79 & 1.003 & 1.18 & 1.19 & 0.17 & \na \\
HIP-UMA (unconstr.\ 100\,\AA) & 3.63 & 5.99 & 32.69 & 1.032 & 1.95 & 15.21 & 30.49 & 7.93 \\
\rowcolor{mintbg} HIP-UMA ($1/r$, distilled) & 1.34 & 1.93 & 8.63 & 1.005 & 2.70 & 0.96 & 1.78 & 3.11 \\
\rowcolor{mintbg} HIP-UMA-DFT$^*$ (20\,\AA{} $1/r$) & 1.59 & 2.26 & 9.47 & 1.012 & 3.14 & 1.65 & 5.31 & 3.11 \\
\midrule
OrbMol-v2 autograd & 0.82 & 1.46 & 9.89 & \textbf{1.002} & 0.16 & 0.28 & 0.05 & \na \\
HIP-Orb (unconstr.\ all-pair, legacy) & 4.59 & 7.35 & 37.81 & 1.011 & 26.49 & 23.15 & 31.76 & 11.54 \\
HIP-Orb (12\,\AA, legacy) & 1.78 & 2.23 & \textbf{7.59} & 0.986 & 0.19 & 1.11 & 1.40 & 5.97 \\
HIP-Orb-DFT (12\,\AA, legacy) & 2.45 & 2.81 & 8.27 & 0.977 & 0.12 & 1.39 & 2.32 & 5.92 \\
\rowcolor{mintbg} HIP-Orb (Cartesian, 1M)$^\ddagger$ & 0.90 & \textbf{1.43} & 9.78 & \na & 0.16 & 0.60 & 0.30 & 0.92 \\
\rowcolor{mintbg} HIP-Orb-DFT (Cartesian, 1M)$^\ddagger$ & \textbf{0.85} & 1.45 & 10.70 & \na & \textbf{0.11} & \textbf{0.25} & \textbf{0.22} & \textbf{0.90} \\
\bottomrule
\end{NiceTabular*}

\vspace{6pt}

\begin{NiceTabular*}{\textwidth}{@{\extracolsep{\fill}}l*{4}{c}@{}}
\toprule
\multicolumn{5}{@{}l}{\textit{Analytical $\omega$B97M-D4/def2-TZVPD Hessians ($n=20$, 100 to 140 atoms, Cartesian)$^\dagger$}} \\
Model & \shortstack{Vib.\ Eig.\ \acs{MAE}\\(meV/\AA$^2$, Med / Mean)} & \shortstack{RelFrob (\%)\\(Med / Mean)} & \shortstack{$|\cos \mathbf{v}_1|$\\(Med / Mean)} & \shortstack{\acs{TSR} Max (eV/\AA$^2$)\\(Med / Max)} \\
\midrule
UMA-S-1.2 autograd & 72.0 \muted{/ 121.2} & \textbf{0.37} \muted{/ 0.61} & \textbf{0.999} \muted{/ 0.996} & 0.002 \muted{/ 0.005} \\
HIP-UMA (unconstr.\ 100\,\AA) & 74.3 \muted{/ 124.7} & 0.55 \muted{/ 0.79} & 0.991 \muted{/ 0.944} & 0.59 \muted{/ 1.16} \\
\rowcolor{mintbg} HIP-UMA (100\,\AA{} $1/r$) & 71.8 \muted{/ 120.0} & 0.54 \muted{/ 0.79} & 0.993 \muted{/ 0.847} & 0.27 \muted{/ 0.56} \\
\rowcolor{mintbg} HIP-UMA-DFT (20\,\AA{} $1/r$) & \textbf{35.1} \muted{/ 84.0} & 0.50 \muted{/ 0.74} & 0.984 \muted{/ 0.847} & 0.25 \muted{/ 0.55} \\
\midrule
OrbMol-v2 autograd & 78.2 \muted{/ 123.1} & 0.45 \muted{/ 0.66} & \textbf{0.999} \muted{/ 0.995} & 0.002 \muted{/ 0.005} \\
HIP-Orb (unconstr.\ all-pair, legacy) & 85.4 \muted{/ 135.4} & 1.00 \muted{/ 1.24} & 0.964 \muted{/ 0.768} & 1.08 \muted{/ 2.59} \\
HIP-Orb (12\,\AA, legacy) & 116.2 \muted{/ 163.8} & 1.34 \muted{/ 1.56} & 0.951 \muted{/ 0.672} & 0.70 \muted{/ 1.43} \\
HIP-Orb-DFT (12\,\AA, legacy) & 121.5 \muted{/ 174.5} & 1.35 \muted{/ 1.57} & 0.930 \muted{/ 0.709} & 0.73 \muted{/ 1.41} \\
\rowcolor{mintbg} HIP-Orb (Cartesian, 1M)$^\ddagger$ & 84.5 \muted{/ 131.3} & 0.65 \muted{/ 0.87} & 0.997 \muted{/ 0.944} & 0.11 \muted{/ 0.23} \\
\rowcolor{mintbg} HIP-Orb-DFT (Cartesian, 1M)$^\ddagger$ & 35.2 \muted{/ 85.6} & 0.57 \muted{/ 0.80} & 0.997 \muted{/ 0.959} & \textbf{$<10^{-4}$} \muted{/ $<10^{-4}$} \\
\bottomrule
\end{NiceTabular*}
\begin{minipage}{\textwidth}
\vspace{3pt}\scriptsize
Top panel runs in \ac{FP32} across 65 $\omega$B97M-V and 7 solvated $\omega$B97M-D4 structures ($q=-4$ to $+9$), and $N>350$ \ac{HVP} vs.\ teacher reports median vibrational error across 15 probes. Bottom panel evaluates 20 quality-checked 100 to 140 atom analytical \ac{DFT} structures (mass-weighted $n=36$ results appear in Table~\ref{tab:orb_cart_v2_ablation}).\\
$^*$Mixed-precision HIP-UMA-DFT reaches 1.50\% median error ($n=71$) and 0.97\% at $N=675$. $^\dagger$In mass-weighted Eckart units, HIP-UMA-DFT cuts eigenvalue \ac{MAE} $3.1\times$ below autograd (11.7 vs.\ 36.7\,meV/(\AA$^2$\,amu)). $^\ddagger$Strict \ac{FP32} (\ac{TF32} off) with rigid-body projection on Cartesian HIP-Orb-DFT.
\end{minipage}
\end{table}

\subsection{Error Regimes and Low-Mode Diagnostics}
To separate head approximation error from backbone error against \ac{DFT}, we compare head-to-autograd and autograd-to-\ac{DFT} Hessian \acp{RMSE} across all 1{,}018 valid reference structures. For self-distilled checkpoints on the 595 \ac{RKS} singlets, head error exceeds backbone error in 45\% of HIP-UMA structures and 31\% of HIP-Orb structures. On the 254 open-shell structures ($2S+1>1$), backbone relative Frobenius error rises more than fivefold (Table~\ref{tab:accuracy_subsets}), so those exceedance rates drop to 33\% and 21\%. After \ac{DFT} fine-tuning, both \ac{HIP}-DFT heads move closer to \ac{DFT} and away from their autograd teachers, raising exceedance rates against autograd to 92\% on \ac{RKS} singlets and 47\% on open-shell states for HIP-UMA-DFT (87\% and 40\% for HIP-Orb-DFT).

On the three lowest modes across all 1{,}018 structures, median head-to-autograd subspace overlap reaches 0.932 for distilled HIP-UMA (0.904 after \ac{DFT} fine-tuning) and 0.962 for distilled HIP-Orb (0.955 after fine-tuning). When the lowest three modes are well separated from the fourth mode (top quartile of the third-to-fourth eigenvalue gap, $n=255$), median three-mode overlap against \ac{DFT} reaches 0.991 for HIP-UMA-DFT and 0.993 for HIP-Orb-DFT. Appendix~\ref{app:scf_charge_spin} stratifies accuracy further by electronic reference, charge, multiplicity, and molecular size.
\FloatBarrier

\section{Electronic Reference, Spin, Charge, and Low-Mode Accuracy}
\label{app:scf_charge_spin}

In Kohn-Sham \ac{DFT}, a singlet molecule ($2S+1=1$) can be modeled with a restricted closed-shell wavefunction, denoted \ac{RKS}, in which spin-up and spin-down electrons share spatial orbitals. Alternatively, an \ac{UKS} wavefunction allows spin polarization and can converge to a lower-energy broken-symmetry solution with $\langle S^2\rangle > 0$. Because \ac{OMol25} contains both \ac{RKS} and \ac{UKS} singlets~\citep{levine2025omol}, a single geometry can yield two distinct reference Hessians depending on the electronic treatment. We separate the effects of net charge, spin multiplicity, molecular size, and \ac{RKS} versus \ac{UKS} reference treatment on \ac{HIP} accuracy. Switching the \ac{SCF} reference at fixed coordinates flips which predictions pass the lowest-mode criterion, with the effect concentrated in singlets whose \ac{UKS} calculation breaks spin symmetry.

\subsection{Accuracy by Charge, Multiplicity, and Size}
\begin{figure}[tbp]
\centering
\includegraphics[width=\linewidth]{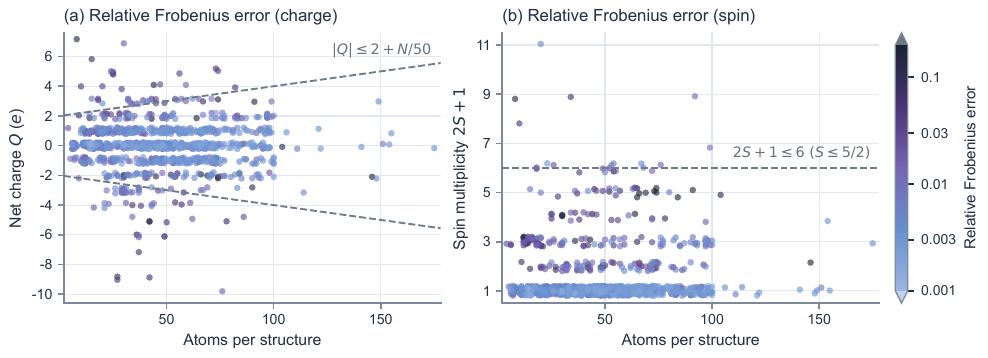}
\caption{HIP-UMA-DFT accuracy across the 1{,}018 valid \ac{DFT} Hessians, with dashed lines marking the filtered test cutoffs $|Q| \le 2 + N/50$ and $2S + 1 \le 6$ (Appendix~\ref{app:reasonable_chemistry}). Panels plot structures by (a) net charge $Q$ and (b) spin multiplicity $2S + 1$ versus atom count, colored by logarithmic relative Frobenius error in the mass-weighted Eckart basis. Relative Frobenius error is largest for small molecules and open-shell states.}
\label{fig:scf_charge_spin_accuracy}
\end{figure}

The full off-equilibrium benchmark contains 1{,}018 structures with valid $\omega$B97M-D4/def2-TZVPD Hessians, including the one structure where GFN2-xTB fails to converge. These comprise 595 \ac{RKS} singlets, 169 \ac{UKS} singlets, and 254 open-shell structures ($2S+1 > 1$). Figure~\ref{fig:scf_charge_spin_accuracy} maps HIP-UMA-DFT relative Frobenius error across net charge, spin multiplicity, and atom count alongside the test-set filter cutoffs (Appendix~\ref{app:reasonable_chemistry}). Matrix Frobenius errors concentrate at small atom counts and open-shell states.

Table~\ref{tab:joint_chemical_strata} stratifies both \ac{HIP}-DFT default heads jointly by electronic reference, charge, multiplicity, and molecular size for every stratum with at least 20 structures. Both heads exceed 0.972 median lowest-mode overlap across all nine strata, with HIP-Orb-DFT matching or exceeding HIP-UMA-DFT throughout. On the 248 neutral \ac{RKS} singlets, median subspace overlaps on the three lowest modes reach 0.929 for HIP-UMA-DFT and 0.979 for HIP-Orb-DFT versus 0.803 for g-xTB, close to the UMA-S-1.2 and OrbMol-v2 backbones (0.991 and 0.988). On the 61 larger cationic \ac{RKS} singlets (charge $+1$, 50 to 74 atoms), both heads stay above 0.906 and 0.950 (versus 0.969 and 0.975 for autograd).

Raw pooled averages make \ac{UKS} singlets appear easier than \ac{RKS} singlets only because \ac{UKS} singlets in the benchmark are much smaller. Nearly all \ac{UKS} singlets have at most 29 atoms, where both heads achieve median three-mode overlaps at or above 0.995 (Table~\ref{tab:joint_chemical_strata}), whereas \ac{UKS} triplets in the same size range drop to 0.814 for HIP-UMA-DFT and 0.858 for HIP-Orb-DFT. Across all singlets, the unadjusted \ac{UKS}-minus-\ac{RKS} mean three-mode overlap is $+0.059$ for HIP-UMA-DFT and $+0.030$ for HIP-Orb-DFT. Reweighting by the minimum count across shared signed-charge and size cells shifts the HIP-UMA-DFT difference to $-0.006$, and matching chemical domain leaves only three \ac{RKS} and ten \ac{UKS} structures. Pooled \ac{UKS}-versus-\ac{RKS} comparisons therefore reflect differences in molecular size and composition rather than an intrinsic advantage on \ac{UKS} states.

\begin{table}[tbp]
\centering\footnotesize
\setlength{\tabcolsep}{4pt}
\caption{Lowest-mode cosine agreement $|\cos \mathbf{v}_1|$ against \ac{DFT} across electronic reference, charge, spin multiplicity, and atom count on the 1{,}018 valid off-equilibrium structures for strata with $n \ge 20$. Both equivariant \ac{HIP}-DFT heads exceed 0.97 across every stratum, with Cartesian HIP-Orb-DFT (1M) matching or exceeding HIP-UMA-DFT across all nine cohorts.}
\label{tab:joint_chemical_strata}
\begin{tabular}{lrrrrccr}
\toprule
Reference & Charge & Mult. & Atoms & $n$ & HIP-UMA-DFT & HIP-Orb-DFT & Both pass\\
\midrule
\acs{RKS} & $-1$ & 1 & 30 to 59 & 63 & 0.987 & 0.993 & 30/63\\
\acs{RKS} & $-1$ & 1 & 60 to 99 & 44 & 0.989 & 0.993 & 18/44\\
\acs{RKS} & $0$ & 1 & 30 to 59 & 136 & 0.993 & 0.997 & 81/136\\
\acs{RKS} & $0$ & 1 & 60 to 99 & 92 & 0.994 & 0.997 & 41/92\\
\acs{RKS} & $+1$ & 1 & 30 to 59 & 66 & 0.972 & 0.993 & 29/66\\
\acs{RKS} & $+1$ & 1 & 60 to 99 & 51 & 0.993 & 0.995 & 26/51\\
\acs{UKS} & $0$ & 1 & 4 to 29 & 59 & 0.998 & 0.999 & 50/59\\
\acs{UKS} & $0$ & 3 & 4 to 29 & 21 & 0.982 & 0.982 & 8/21\\
\acs{UKS} & $+1$ & 1 & 4 to 29 & 34 & 0.991 & 0.991 & 21/34\\
\bottomrule
\end{tabular}
\par\vspace{3pt}
\begin{minipage}{\linewidth}\scriptsize
Model columns report median $|\cos \mathbf{v}_1|$ (Cartesian 1M for HIP-Orb-DFT). Both pass counts structures where both heads achieve $|\cos \mathbf{v}_1| \ge 0.90$ and lowest-three-mode overlap $\ge 0.80$.
\end{minipage}
\end{table}

\subsection{Paired \acs{RKS} and \acs{UKS} Hessians at Fixed Coordinates}
To isolate electronic reference choice without confounding by size or composition, we select 100 off-equilibrium \ac{OMol25} singlet geometries spanning 7 to 122 atoms and compute paired \ac{RKS} and \ac{UKS} Hessians at fixed coordinates, charge, and multiplicity. Both calculations use ORCA 6.1.1 at the $\omega$B97M-D4/def2-TZVPD level of theory. Each \ac{UKS} calculation starts from a $20^\circ$ occupied-virtual orbital rotation, the initial perturbation protocol used for selected \ac{OMol25} singlets~\citep{levine2025omol}. We compare mass-weighted Hessians in the same Eckart basis and report lowest-mode overlap (absolute cosine), three-mode overlap (mean squared principal cosine), and the imaginary index (projected frequencies below $-30$~cm$^{-1}$).

All 100 paired calculations completed, including all four structures with at least 100 atoms. Twelve of the 100 \ac{UKS} solutions break spin symmetry, defined as $\langle S^2\rangle > 0.01$ with energy at least 0.01~eV below the paired \ac{RKS} energy. These 12 broken-symmetry singlets span anions, neutral species, and cations across all size bands under this \ac{UKS} starting protocol.

Where \ac{UKS} breaks spin symmetry, the median absolute shift in the lowest signed frequency between \ac{RKS} and \ac{UKS} jumps to 62~cm$^{-1}$ across the 12 broken-symmetry singlets, compared with 0.3~cm$^{-1}$ across the other 88 pairs. Individual shifts can be severe. One broken-symmetry anion shifts by 798~cm$^{-1}$ while moving from zero to three modes below $-30$~cm$^{-1}$, and one neutral geometry shifts by roughly 10{,}000~cm$^{-1}$ while triggering an ORCA translational and rotational symmetry warning. We keep that outlier in the primary counts and check sensitivity to its exclusion below.

\subsection{Fixed Predictions Against Both References}
We evaluate the same predicted Hessian for each model against both \ac{RKS} and \ac{UKS} references at identical coordinates, nuclear species, charge, and multiplicity across all 100 panel geometries. At an overlap threshold of 0.8, switching from \ac{RKS} to \ac{UKS} flips the lowest-mode pass decision for each \ac{HIP} head on 4 of the 12 broken-symmetry singlets (Table~\ref{tab:scf_pass_switch}). On the 88 symmetric singlets, switching flips zero decisions for both HIP-UMA heads and HIP-Orb-DFT, and 2 of 88 for distilled HIP-Orb. Excluding the neutral geometry flagged with an ORCA warning leaves 3 flips out of 11 for each head.

\begin{table}[tbp]
\centering\small
\caption{Lowest-mode pass counts at overlap $\ge 0.8$ when scoring a fixed predicted Hessian against paired \ac{RKS} and \ac{UKS} references at identical coordinates across all 100 panel geometries. A flipped decision indicates a pass under only one reference. Reference choice flips pass decisions on roughly one-third to one-half of the broken-symmetry singlets for both autograd backbones and \ac{HIP} heads, while leaving symmetric singlets almost unaffected.}
\label{tab:scf_pass_switch}
\begin{tabular}{@{}lrrrr@{}}
\toprule
& \multicolumn{3}{c}{Broken-symmetry ($n=12$)} & Other ($n=88$) \\
\cmidrule(lr){2-4}\cmidrule(l){5-5}
Model & \acs{RKS} pass & \acs{UKS} pass & Flipped & Flipped \\
\midrule
HIP-UMA (distilled) & 9 & 5 & 4 & 0 \\
HIP-UMA-DFT         & 9 & 5 & 4 & 0 \\
HIP-Orb (distilled) & 9 & 5 & 4 & 2 \\
HIP-Orb-DFT         & 10 & 6 & 4 & 0 \\
UMA-S-1.2 autograd     & 9 & 7 & 6 & 1 \\
OrbMol-v2 autograd     & 7 & 6 & 7 & 2 \\
\bottomrule
\end{tabular}
\end{table}

Across the 12 broken-symmetry singlets, the benchmark \ac{DFT} Hessians (seven \ac{RKS} and five \ac{UKS}) achieve a median lowest-mode overlap of 1.00 with a recalculation using their assigned treatment, versus 0.58 against the alternative treatment. Comparing heads and autograd backbones on the same pairs separates reference mismatch from head error. On the broken-symmetry anion with the 798~cm$^{-1}$ shift, both autograd backbones and all four \ac{HIP} heads match \ac{RKS} at 1.00 overlap and drop to 0.03 against \ac{UKS}. Conversely, on a broken-symmetry anion with a 62~cm$^{-1}$ shift, OrbMol-v2 autograd reaches 0.999 against \ac{UKS} and all four \ac{HIP} heads track it closely (0.989 to 0.995). Across all 12 broken-symmetry geometries, median lowest-mode overlaps between the heads and autograd stay between 0.94 and 0.97 across all four \ac{HIP} checkpoints. Pass flips therefore reflect electronic branch choice rather than head error.

Because autograd Hessians are derivatives of the frozen foundation models, this paired test measures agreement with each \ac{DFT} branch rather than the error rate of the original \ac{OMol25} $\omega$B97M-V labels. For off-equilibrium Hessian validation, electronic reference treatment should therefore be reported alongside charge, multiplicity, and size, with separate reporting wherever \ac{RKS} and broken-symmetry \ac{UKS} produce different curvature.

\section{Spatial Range of Molecular Curvature}
\label{app:range}
\label{app:electrostatic_range}

A Hessian head with a finite cutoff predicts zero for every atom pair beyond it. To measure the error this causes, we remove all off-diagonal blocks beyond a cutoff from complete autograd Hessians while holding diagonal blocks fixed. We then apply the same mass weighting and Eckart projection to compare the truncated and complete Hessians.

\begin{figure}[htbp]
\centering
\includegraphics[width=0.86\linewidth]{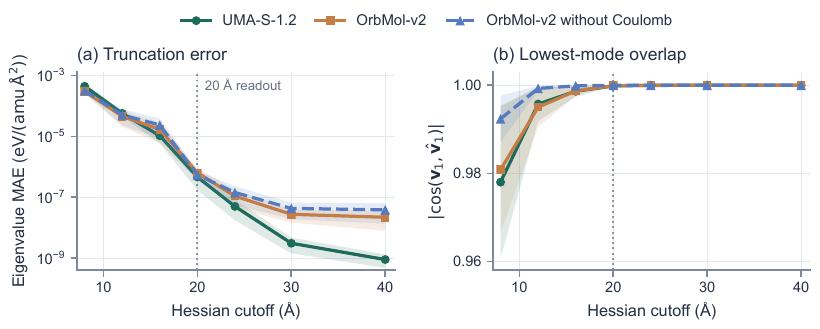}
\caption{Pair-distance truncation of autograd Hessians across 2{,}000 structures from 2 to 350 atoms (means and $\pm 1$ standard error bands across five 400-structure size groups). Panels report (a) eigenvalue \ac{MAE} of the mass-weighted, Eckart-projected Hessian on a logarithmic scale and (b) lowest-mode overlap $|\cos(\mathbf v_1,\hat{\mathbf v}_1)|$ against the untruncated Hessian of UMA-S-1.2, OrbMol-v2, and OrbMol-v2 without its Coulomb energy, with off-diagonal blocks beyond the cutoff set to zero and diagonal blocks held fixed. Truncating near 8~\AA{} degrades both eigenvalues and the lowest mode, whereas the 20~\AA{} readout cutoff (vertical dotted line) lowers UMA-S-1.2 eigenvalue \ac{MAE} below $10^{-6}$~eV/(\AA$^2$\,amu) and recovers a lowest-mode overlap of 1.0.}
\label{fig:cutoff}
\end{figure}

Figure~\ref{fig:cutoff} reports matched-geometry diagnostics for 2{,}000 structures labelled with autograd Hessians from 2 to 350 atoms, with 400 structures in each of five atom-count groups. We compare UMA-S-1.2, full OrbMol-v2, and OrbMol-v2 with its complete Coulomb energy disabled, which removes charge-response derivatives and fixed-charge curvature unlike the analytical decomposition in Eq.~\ref{eq:coulomb}. The plots isolate spatial truncation before \ac{HIP} prediction error enters.

\begin{figure}[htbp]
\centering
\includegraphics[width=\linewidth]{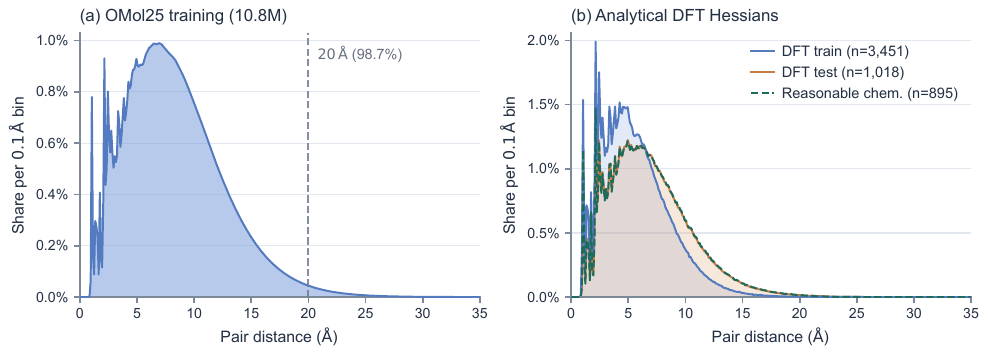}
\caption{Unordered interatomic pair-distance distributions for (a) the \ac{OMol25} training geometries and (b) the analytical \ac{DFT} fine-tuning, full test, and filtered test cohorts. Over 98.7\% of training pairs and 99.6\% of \ac{DFT} pairs lie within the 20~\AA{} readout cutoff (vertical dashed line), and the filtered subset tracks the full test distribution closely.}
\label{fig:pairwise_distances}
\end{figure}

We also inspect the interatomic pair-distance distributions of the training and analytical \ac{DFT} cohorts (Figure~\ref{fig:pairwise_distances}). Across 10.8~million \ac{OMol25} training geometries (26~billion unordered atom pairs), 98.7\% of all pairs lie within 20~\AA{} with a median separation of 7.8~\AA{}. The analytical \ac{DFT} fine-tuning set ($n=3{,}451$) and quality-checked test set ($n=1{,}018$) are even more compact. Over 99.6\% of their pairs lie inside 20~\AA{}, with medians of 5.2 and 6.4~\AA{}. Restricting the test set to the 895-structure primary subset preserves the same distance distribution.

\section{High-Throughput Reaction Discovery Protocol and Solver Details}
\label{app:reaction_discovery}

\begin{table}[tbp]
\centering\scriptsize
\setlength{\tabcolsep}{2.8pt}
\caption{Single-ended reaction discovery, bidirectional \ac{IRC} verification, and quasi-\ac{RRHO} thermochemistry on held-out \ac{OMol25} molecules (20 to 75 atoms, 6 seeds/molecule) on one \ac{GPU}. Batched HIP-UMA-DFT cuts M-30 runtime $61\times$ and discovers 247 verified reactions across 600 molecules, while Cartesian HIP-Orb-DFT discovers 626 verified reactions.}
\label{tab:reaction_discovery}
\begin{NiceTabular*}{\textwidth}{@{\extracolsep{\fill}}lrrrrrr@{}}
\toprule
Metric & Default Sella & Sella+\acs{HIP} & HIP-UMA-DFT & HIP-UMA-DFT & HIP-Orb-DFT$^\dagger$ & Speedup \\
& (M-30) & (M-20) & (M-30) & (S-600) & (S-600) & (M-30) \\
\midrule
\multicolumn{7}{@{}l}{\textbf{Stage wall time (s / molecule)}} \\
Precursor relaxation & 5.77 & 5.82 & 0.56 & 0.28 & 0.30 & 10.3$\times$ \\
Saddle search (6 seeds/mol) & 106.98 & 28.41 & 1.86 & 1.89 & 1.78 & 57.4$\times$ \\
Saddle index validation & 32.76 & 26.23 & 0.00\textsuperscript{a} & 0.00\textsuperscript{a} & 0.00\textsuperscript{a} & $>$1{,}000$\times$ \\
Bidirectional \acs{IRC} + polish & 71.39 & 78.31 & 1.18 & 0.74 & 1.24 & 60.3$\times$ \\
Quasi-\acs{RRHO} thermochemistry & 3.42 & 4.34 & 0.005 & 0.003 & 0.010 & 644$\times$ \\
\rowcolor{mintbg} \textbf{Total wall time (s / mol)} & \textbf{220.32} & \textbf{143.11} & \textbf{3.62} & \textbf{2.92} & \textbf{3.35} & \textbf{60.8$\times$} \\
\midrule
\multicolumn{7}{@{}l}{\textbf{Convergence and throughput}} \\
\acs{IRC} both-branch conv. (\%) & 42.3 \muted{(41/97)} & \na & 95.5 \muted{(21/22)} & 95.3 \muted{(305/320)} & 98.2 \muted{(751/765)} & +53.2~pts \\
\acs{IRC} errors & 6 & \na & 0 & 0 & 0 & \na \\
Verified unique reactions & 9 & 10 & 16 & 247 & 626 & +78\% \\
\rowcolor{mintbg} \textbf{Verified reactions / \acs{GPU}-h} & \textbf{4.90} & \textbf{12.58} & \textbf{529.9} & \textbf{508.0} & \textbf{1{,}122.6} & \textbf{108.1$\times$} \\
\midrule
\multicolumn{7}{@{}l}{\textbf{Independent accuracy audits on Scale-600 (100 random reactions or saddles each)}} \\
HIP-UMA-DFT autograd index-1 & \multicolumn{6}{r}{97 / 100 (97.0\%), median $|\cos(\mathbf{v}_1,\hat{\mathbf{v}}_1)| = 0.9968$} \\
HIP-UMA-DFT $\Delta G^\ddagger$ / \acs{ZPE} \acs{MAE} & \multicolumn{6}{r}{0.276 / 0.406~kcal/mol, median $|\Delta\log_{10} k_{298\text{K}}| = 0.202$ (1.59$\times$)} \\
HIP-Orb-DFT autograd index-1 & \multicolumn{6}{r}{99 / 100 (99.0\%, 100/100 imag.), median $|\cos(\mathbf{v}_1,\hat{\mathbf{v}}_1)| = 0.9984$, $\Delta G^\ddagger$ \acs{MAE} 0.521~kcal/mol} \\
HIP-Orb (distilled) autograd index-1 & \multicolumn{6}{r}{100 / 100 (100\%), median $|\cos(\mathbf{v}_1,\hat{\mathbf{v}}_1)| = 0.9985$, $\Delta G^\ddagger$ / \acs{ZPE} \acs{MAE} 0.326 / 0.208~kcal/mol} \\
ORCA $\omega$B97M-D4/def2-TZVP index-1 & \multicolumn{6}{r}{97 / 100 (97.0\%, 100/100 imag.), med.\ $|\Delta\nu_1| = 43.7~\text{cm}^{-1}$, \acs{ZPE} \acs{MAE} 0.141~kcal/mol} \\
\bottomrule
\end{NiceTabular*}
\par\vspace{3pt}
\begin{minipage}{\linewidth}\scriptsize
\textsuperscript{a}Fresh \ac{HIP} index verification is fused into the final saddle and endpoint polish steps. $^\dagger$Cartesian HIP-Orb-DFT (1M, projected) on one A100 80\,GB \ac{GPU} in \ac{FP32} (28 verified reactions, 94.7\% \ac{IRC} conv., 3.64\,s/mol, and 922.9 reactions/\ac{GPU}-h on Matched-30).
\end{minipage}
\end{table}

\subsection{Dataset, Seeding, and Batched Solvers}
We sample 600 unique, closed-shell, single-component organic and groups 13 to 17 main-group molecules from the held-out \ac{OMol25} test set. This Scale-600 cohort stratifies evenly into three atom-count bins of 200 molecules each (20 to 34, 35 to 54, and 55 to 75 atoms), and a 30-molecule subset of 10 molecules per bin (Matched-30) supports matched H100 comparisons. Each precursor relaxes to $F_{\max} \le 0.015$\,eV/\AA{} before generating six displaced seeds per molecule. Those seeds combine coupled hydrogen-transfer displacements with zero center-of-mass shift (prioritizing 0.70 over 0.45 fractional transfer coordinates), stretched covalent bonds, and soft-mode perturbations, deduplicated to target distinct reactive coordinates. All methods enforce identical transition-state convergence thresholds ($F_{\max} \le 0.035$\,eV/\AA{} and one internal imaginary frequency below $-30$\,cm$^{-1}$), candidate deduplication, bidirectional \ac{IRC} connectivity verification, and Grimme quasi-\ac{RRHO} thermochemistry~\citep{grimme2012rrho} at 298.15\,K and 1\,bar with a 100\,cm$^{-1}$ rotor interpolation frequency.

\textbf{Batched Newton-Marquardt relaxation.}
In Stage~1 (precursor relaxation) and Stage~5 (endpoint polishing after \ac{IRC}), we replace serial quasi-Newton optimizers with a damped Newton-Marquardt optimizer batched on the \ac{GPU}, capped at 25 steps for precursors to reach $F_{\max} \le 0.015$\,eV/\AA{}. Each iteration returns energies, forces, and \ac{HIP} Hessians in one forward pass across variable-sized batches up to 128 structures or 4{,}096 atoms. For speed, we combine homogeneous graph collation, cached packing metadata, low-rank $O(6d^2)$ Eckart rigid-mode projection, and scoped \ac{TF32} matrix multiplications in the Hessian head. Taking full second-order steps from step zero cuts precursor relaxation tenfold on Matched-30 (Table~\ref{tab:reaction_discovery}) and gives fresh endpoint Hessians for thermochemistry at no extra cost.

\textbf{Continuous-batch \acs{P-RFO} and early exit.}
Stage~3 searches for first-order saddles with a Cartesian \ac{P-RFO} solver~\citep{banerjee1985prfo} batched on the \ac{GPU} and coupled to a continuous refill queue. Whenever any trajectory finishes, a new seed enters the active batch alongside surviving trial steps in the same fused energy, force, and \ac{HIP} Hessian pass to prevent idle batch slots from tail latency. Each step tracks the ascent mode by eigenvector overlap and applies a signed \ac{P-RFO} shift over at most 40 steps with trust-radius bounds (initial trust radius $0.15$\,\AA{}, maximum $0.35$\,\AA{}). Inside the verified quadratic basin, the solver switches to an undamped Newton step with an acceptance rule tolerant of \ac{HIP} curvature noise that prevents premature trust-radius collapse. To stop unphysical climbs and non-reactive basins early, physics-guided pruning terminates a trajectory from step $t \ge 8$ after three consecutive steps with $\Delta E > 5.0$\,eV above the relaxed precursor, or after ten consecutive steps with a positive tracked ascent eigenvalue ($\lambda_{\text{ascent}} > 0$). Five-fold cross-validation grouped by molecule over 13{,}433 \ac{P-RFO} steps calibrated these thresholds at 100\% recall on verified reactions.

\textbf{Pre-\acs{IRC} torsional screening and batched \acs{IRC} verification.}
Before launching \ac{IRC} paths, Stage~4 deduplicates converged saddles and scores the lowest internal eigenvector of each mass-weighted Hessian against covalent distance gradients. We define $f_{\text{stretch}}$ as the squared projection of the unit mass-weighted imaginary mode onto the row space of the Jacobian of covalent bond distances (pairs within $1.25\times$ the sum of covalent radii). Likewise, $r_{\text{bond}}$ and $r_{\text{contact}}$ denote the maximum pairwise distance rates normalized by covalent radii over covalent bonds and non-bonded contacts (up to $2.2\times$ covalent radii). Candidates with $f_{\text{stretch}} < 0.08$, $r_{\text{bond}} < 0.08$, and $r_{\text{contact}} < 0.12$ are conformational torsions and skip \ac{IRC}, which removes 193 of 513 unique Scale-600 candidates in 1.3\,s without losing verified reactions. Remaining candidates enter a \ac{GPU}-batched \ac{IRC} integrator using local quadratic approximations ($dx = 0.10$, maximum step size 0.40, $F_{\max} \le 0.035$\,eV/\AA{}). We evaluate \ac{IRC} forces in \ac{FP32} to avoid \ac{FP16} gradient noise near the stopping threshold, and then polish endpoints with batched Newton-Marquardt to $F_{\max} \le 0.015$\,eV/\AA{}.

\subsection{Backbone Sensitivity and Fairness Ablations}
On Scale-600 (3{,}600 seeds), Batched HIP-Orb-DFT (projected, on one A100 80\,GB \ac{GPU} in \ac{FP32}) recovers 626 verified unique reactions across 410 molecules, with 600 reactant-connected and balanced yield across the three size bins (233, 201, and 192, Table~\ref{tab:reaction_discovery}). Extending the search cap from 40 to 56 \ac{P-RFO} steps raises yield to 698 reactions across 436 molecules (1{,}125 reactions/\ac{GPU}-hour). Without rigid-body projection, raw HIP-Orb-DFT recovers 516 reactions (604 at 56 steps, 99 of 100 autograd index-1), and self-distilled HIP-Orb recovers 480 reactions (553 at 56 steps).

For comparison, we ran Default Sella on all 600 Scale-600 molecules across 30 L40S \acp{GPU} (51~L40S-hours excluding precursor relaxation, 304\,s per molecule). Its runtime grows from 197\,s at 20 to 34 atoms to 447\,s at 55 to 75 atoms while verified yield drops from 104 to 22 reactions. In total, Default Sella recovers 156 verified unique reactions (138 reactant-connected) alongside 167 \ac{IRC} errors caused by internal-coordinate exceptions on bond-breaking steps and unscreened torsional saddles hitting the 150-step limit, whereas our batched Cartesian integrator records zero errors.

\textbf{Fairness ablations and reaction quality.}
To isolate precision and single-\ac{GPU} concurrency effects on Matched-30, we run two H100 controls. In strict \ac{FP32} with both \ac{FP16} forces and \ac{TF32} head multiplications disabled, Batched HIP-UMA-DFT finishes Matched-30 in 93\,s (3.1\,s per molecule, $71\times$ faster than Default Sella). All 18 \ac{IRC} paths converge to yield 16 verified unique reactions at 619 reactions/\ac{GPU}-hour ($126\times$ over Default Sella). Mixed precision therefore does not drive the speedup. Saturating one H100 with six parallel Default Sella workers finishes Matched-30 in 2{,}154\,s (17 reactions/\ac{GPU}-hour, a $3.4\times$ gain over serial Sella limited by shared-\ac{GPU} contention). Against that six-worker baseline, Batched HIP-UMA-DFT stays $20\times$ faster in runtime and delivers $32\times$ higher verified reaction throughput ($37\times$ in strict \ac{FP32}).

Comparing the 247 Batched HIP-UMA-DFT reactions against the 156 Default Sella reactions across Scale-600 confirms that the extra yield represents bond rearrangements rather than low-barrier conformational noise. Batched HIP-UMA-DFT discovers reactions across 185 molecules versus 132 for Default Sella and raises reactant connectivity from 89\% to 95\%. It also lowers median forward barriers $\Delta G^\ddagger$ from 53 to 47\,kcal/mol and raises median imaginary frequency magnitude from 466 to 878\,cm$^{-1}$ (4.9\% versus 10\% of modes below 100\,cm$^{-1}$).
\FloatBarrier

\section{Large-Protein Geometry Optimization}
\label{app:large_relaxation}

To accelerate geometry optimization above the UMA-S-1.2 autograd memory limit at 1{,}961 atoms without altering the potential energy surface, our HIP-L-BFGS solver pairs frozen UMA-S-1.2 energies and forces with a sparse Hessian preconditioner from HIP-UMA-DFT. We use a 6\,\AA{} cutoff during initial optimization and widen it to 9\,\AA{} during late-stage polishing on proteins with at most 12{,}000 atoms. At each preconditioning refresh, Lanczos with full reorthogonalization ($m=110$, or $200$ during polishing) extracts a low-mode subspace and applies an asymmetric \ac{RFO} filter~\citep{banerjee1985prfo,dauphin2014sfn} with per-atom Tikhonov damping on outliers to suppress spurious negative curvature. We then initialize a fresh \ac{L-BFGS} history of 22 vectors with 4 warm-start steps, refreshed every 24 iterations or 0.16\,\AA{} RMS step, paired with a Hermite and Strong-Wolfe line search.

Table~\ref{tab:large_relaxation} reports call counts, runtimes, peak memory overheads, and speedups across all ten proteins on NVIDIA H100 80\,GB, and Figure~\ref{fig:downstream}c plots normalized trajectories for the six converged runs. Five of six converged runs reach deeper minima than \ac{ASE} \ac{L-BFGS}. On 1E5U, non-convex curvature steps settle into a slightly higher nearby conformer under the default settings, whereas tighter initial clash damping reaches $-0.48$\,eV below \ac{ASE} at $2.2\times$ equal-energy and $1.9\times$ convergence speedup.

\begin{table}[tbp]
\caption{Large-protein geometry optimization on one H100 80\,GB \ac{GPU} above the UMA-S-1.2 autograd memory limit at 1{,}961 atoms (Appendix~\ref{app:large_relaxation}). HIP-L-BFGS minimizes the frozen UMA-S-1.2 surface with zero potential-energy drift and reaches deeper minima at $3.4\times$ to $16\times$ equal-energy speedups over \ac{ASE} \ac{L-BFGS}.}
\label{tab:large_relaxation}
\centering\scriptsize
\setlength{\tabcolsep}{1.6pt}
\begin{NiceTabular*}{\textwidth}{@{\extracolsep{\fill}}lrrrrrrrrrrr@{}}
\toprule
Protein & $N$ & $q$ & \multicolumn{3}{c}{\acs{ASE} \acs{L-BFGS}} & \multicolumn{6}{c}{HIP-L-BFGS (Shared UMA-S-1.2)} \\
\cmidrule(lr){4-6} \cmidrule(l){7-12}
 & & & E/F & Time (s) & \shortstack{Mem\\(GiB)} & \shortstack{E/F\\(\acs{HIP})} & Time (s) & \shortstack{$\Delta$ Mem\\(GiB)} & \shortstack{$\Delta E$\\(eV)} & \shortstack{Eq.-E\\(Time / E/F)} & \shortstack{Conv.\ /\\Marg.} \\
\midrule
1CFD & 2{,}262 & $-24$ & 2{,}549 & 1{,}098 & 10.6 & 783 \muted{(75)} & 433 & +0.09 & $-8.90$ & $16.4\times$ \muted{/ $20.9\times$} & $2.5\times$ \muted{conv} \\
1RCH & 2{,}455 & $+2$ & 2{,}243 & 1{,}077 & 10.8 & 395 \muted{(45)} & 249 & +0.12 & $-1.68$ & $8.9\times$ \muted{/ $12.1\times$} & $4.3\times$ \muted{conv} \\
1E5U$^*$ & 2{,}813 & $+5$ & 3{,}286 & 1{,}386 & 10.9 & 863 \muted{(120)} & 467 & +0.02 & $+3.38$ & \na & $3.0\times$ \muted{conv} \\
1F16 & 2{,}977 & $-3$ & 1{,}926 & 1{,}085 & 11.1 & 400 \muted{(51)} & 298 & +0.13 & $-3.36$ & $7.0\times$ \muted{/ $9.4\times$} & $3.7\times$ \muted{conv} \\
1G8P (A) & 4{,}968 & $-11$ & 1{,}750 & 1{,}483 & 12.2 & 825 \muted{(66)} & 815 & +0.05 & $-4.11$ & $5.9\times$ \muted{/ $7.2\times$} & $1.8\times$ \muted{conv} \\
1TIM (AB) & 7{,}516 & $0$ & 1{,}518 & 2{,}316 & 14.2 & 519 \muted{(49)} & 965 & +0.36 & $-6.12$ & $7.1\times$ \muted{/ $8.7\times$} & $2.4\times$ \muted{conv} \\
\midrule
1B0P (A) & 18{,}661 & $-7$ & 3{,}242 & 12{,}604 & 22.1 & 1{,}527 \muted{(246)} & 7{,}200 & +0.78 & $-4.00$ & $3.4\times$ \muted{/ $3.7\times$} & $2.2\times$ \muted{marg} \\
1DP0 & 31{,}768 & $0$ & 2{,}215 & 14{,}403 & 31.9 & 386 \muted{(30)} & 2{,}706 & +0.31 & $-11.24$ & $9.7\times$ \muted{/ $10.4\times$} & $11.5\times$ \muted{marg} \\
1XCK-7 & 54{,}971 & $0$ & 988 & 10{,}807 & 50.9 & 256 \muted{(20)} & 3{,}008 & +0.65 & $-57.65$ & $5.3\times$ \muted{/ $5.6\times$} & $12.5\times$ \muted{marg} \\
\rowcolor{mintbg} 1XCK-10 & 78{,}530 & $0$ & 847 & 13{,}503 & 73.2 & 336 \muted{(22)} & 5{,}719 & +1.46 & $-118.33$ & $4.3\times$ \muted{/ $4.5\times$} & $8.8\times$ \muted{marg} \\
\bottomrule
\end{NiceTabular*}
\begin{minipage}{\textwidth}
\vspace{3pt}\scriptsize
E/F counts energy and force calls (\ac{HIP} refreshes in parentheses), $\Delta$ Mem and $\Delta E$ are relative to \ac{ASE} \ac{L-BFGS}, Eq.-E gives equal-energy speedup, and Conv.\ / Marg.\ gives full-convergence (top six) or final-quintile (bottom four) speedup. $^*$With clash damping, 1E5U reaches $-0.48$\,eV below \ac{ASE} (Appendix~\ref{app:large_relaxation}).
\end{minipage}
\end{table}

\section{Vibrational Thermodynamics and Protein Calorimetry}
\label{app:large_thermo}

\textbf{Conformer ensembles.}
We evaluate harmonic vibrational thermochemistry at 298.15\,K using mass-weighted Hessians in the Eckart basis~\citep{eckart1935} and Grimme quasi-\ac{RRHO} interpolation ($\omega_0 = 100$\,cm$^{-1}$)~\citep{grimme2012rrho}. For dense matrices up to 855 atoms, full eigendecomposition takes only seconds across multi-conformer ensembles on H100 (Table~\ref{tab:large_thermo_calorimetry}), with 64-probe \ac{SLQ} reaching $24\times$ to $400\times$ speedup over matched autograd. Above 855 atoms, we apply \ac{SLQ}~\citep{ubaru2017slq,hutchinson1989} on the sparse HIP-UMA-DFT Hessian with $m=120$ Lanczos steps for paired benchmarks and $m=160$ with 64 Rademacher probes for standard runs. On close conformer pools (a 73-atom drug pool, 1AMC, and 1GB1), independent random probes introduce several kcal/mol of Monte Carlo noise in $\Delta F_{\mathrm{qRRHO}}$. Pairing common random probes across Kabsch-aligned conformers with $k=20$ low-mode deflation removes that noise and recovers dense \ac{HIP} accuracy. Across these pools, bulk stiffness differences cancel by more than an order of magnitude in $\Delta\mathrm{ZPE}$, $\Delta U_{\mathrm{vib}}$, and $\Delta C_V$, so entropy variance from soft modes in $\Delta S_{\mathrm{qRRHO}}$ sets the residual error in $\Delta F_{\mathrm{qRRHO}}$ (Table~\ref{tab:large_thermo_calorimetry}).

\begin{figure}[tbp]
\centering
\includegraphics[width=\linewidth]{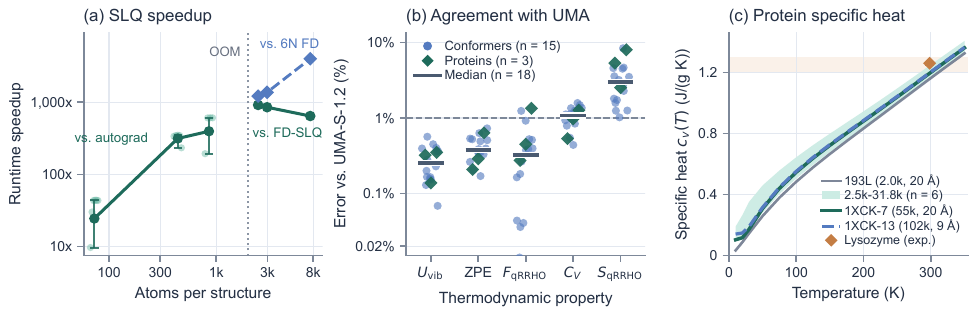}
\caption{Macromolecular vibrational thermodynamics and protein calorimetry up to 102{,}089 atoms with HIP-UMA-DFT (Table~\ref{tab:large_thermo_calorimetry}). (a) Matched H100 runtime speedup against autograd, finite-difference \ac{SLQ}, and $6N$ finite differences across 73 to 7{,}516 atoms. (b) Relative agreement against UMA-S-1.2 across 15 conformers and three proteins above the autograd memory limit at 1{,}961 atoms. (c) Constant-volume specific heat $c_v(T)$ across nine globular proteins up to 102{,}089 atoms compared with dry lysozyme calorimetry ($1.26 \pm 0.01$\,J/(g\,K)~\citep{yang1979}).}
\label{fig:large_thermo_calorimetry}
\end{figure}

\textbf{Proteins beyond the autograd memory limit and calorimetry.}
Above the autograd memory limit at 1{,}961 atoms on 1RCH, 1F16, and 1TIM (chains A and B), we compute unbiased UMA-S-1.2 references via centered finite-difference \ac{SLQ} with paired probes. We use $\varepsilon_{\mathrm{rms}} = 0.0020$\,\AA{}, capped at 0.012\,\AA{} per atom to avoid anharmonic blowup on localized vectors at 7{,}516 atoms. Evaluating identical probe matrices for UMA-S-1.2 and \ac{HIP} isolates head approximation error (Figure~\ref{fig:large_thermo_calorimetry}, Table~\ref{tab:large_thermo_calorimetry}). At 102{,}089 atoms, switching from dense 20\,\AA{} tiled blocks to sparse 9\,\AA{} \ac{CSR} assembly in \ac{FP32} keeps peak memory well within 80\,GiB while shifting protein specific heat by at most 0.4\% across all eight overlapping proteins from 1{,}960 to 54{,}971 atoms.

\textbf{Periodic molecular crystals.}
We also evaluate periodic supercells of naphthalene and urea at 298.15\,K and solid benzene at 270\,K under 10\,\AA{} periodic boundaries, each finishing in under a second with zero imaginary modes (Table~\ref{tab:large_thermo_calorimetry}). Their harmonic heat capacities at fixed volume lie below experimental NIST isobaric $C_p$~\citep{linstrom_nist} because quasi-harmonic volume expansion and lattice anharmonicity are omitted.

\begin{table}[tbp]
\caption{Vibrational thermochemistry, dry globular protein calorimetry (compared with dry lysozyme at $1.26 \pm 0.01$\,J/(g\,K)~\citep{yang1979}), and periodic molecular crystals (compared with NIST $C_p$ and $S$~\citep{linstrom_nist}) using HIP-UMA-DFT (20\,\AA{} $1/r$ readout). \ac{HIP} matches UMA-S-1.2 bulk vibrational properties within roughly 1\% while accelerating evaluation by two to three orders of magnitude.}
\label{tab:large_thermo_calorimetry}
\centering\scriptsize
\setlength{\tabcolsep}{1.8pt}
\begin{tabular*}{\textwidth}{@{\extracolsep{\fill}}l*{7}{c}@{}}
\toprule
\multicolumn{8}{@{}l}{\textit{Conformational relative differences vs.\ UMA-S-1.2 autograd ($\Delta\mathrm{ZPE}, \Delta U_{\mathrm{vib}}, \Delta F_{\mathrm{qRRHO}}$ in kcal/mol, $\Delta C_V$ in cal/(mol\,K))}} \\
System ($N$, confs) & \shortstack{$\Delta\mathrm{ZPE}$\\\acs{MAE}} & \shortstack{$\Delta U_{\mathrm{vib}}$\\\acs{MAE}} & \shortstack{$\Delta C_V$\\\acs{MAE}} & \shortstack{$\Delta F_{\mathrm{qRRHO}}$\\\acs{MAE}} & \shortstack{UMA\\Time (s)} & \shortstack{\acs{HIP} Dense\\Time (s)} & \shortstack{Ensemble\\Speedup} \\
\midrule
Drug conformers (73, 6) & 0.025 & 0.018 & 0.023 & 1.56 & 75.8 & 1.66 & $45.7\times$ \muted{($194\times$ steady)} \\
1AMC (438, 5) & 0.166 & 0.062 & 0.106 & 4.02 & 717.9 & 1.21 & $594\times$ \muted{($581\times$ steady)} \\
1GB1$^*$ (855, 4) & 0.197 & 0.129 & 0.089 & 2.35 & 2{,}557.3 & 4.95 & $517\times$ \muted{($949\times$ steady)} \\
\bottomrule
\end{tabular*}

\vspace{5pt}

\begin{NiceTabular*}{\textwidth}{@{\extracolsep{\fill}}l*{8}{c}@{}}
\toprule
\multicolumn{9}{@{}l}{\textit{Paired \acs{SLQ} beyond the autograd memory limit vs.\ unbiased UMA-S-1.2 FD-\acs{SLQ} ($K$ paired probes, $m=120$, $\varepsilon_{\mathrm{rms}}=0.0020$\,\AA)}} \\
Protein ($N$, $K$) & $n_{\mathrm{neg}}$ & \acs{ZPE} (\%) & $U_{\mathrm{vib}}$ (\%) & $C_V$ (\%) & $F_{\mathrm{qRRHO}}$ (\%) & $S_{\mathrm{qRRHO}}$ (\%) & \shortstack{\acs{HIP} / UMA\\FD-\acs{SLQ} (s)} & \shortstack{Speedup\\(FD-\acs{SLQ} / 6$N$ FD)} \\
\midrule
1RCH (2{,}455, 32) & 8 & $+0.02$ & $-0.14$ & $-0.91$ & $+0.46$ & $-5.34$ & 2.9 \muted{/ 2{,}690} & $917\times$ \muted{/ $1{,}214\times$} \\
1F16 (2{,}977, 32) & 10 & $+0.17$ & $+0.03$ & $-0.92$ & $+0.39$ & $-3.13$ & 3.8 \muted{/ 3{,}245} & $853\times$ \muted{/ $1{,}374\times$} \\
\rowcolor{mintbg} 1TIM (AB)$^\dagger$ (7{,}516, 12) & 5 & $+0.63$ & $+0.34$ & $-1.32$ & $+1.32$ & $-7.94$ & 10.6 \muted{/ 9{,}955} & $644\times$ \muted{/ $4{,}007\times$} \\
\bottomrule
\end{NiceTabular*}

\vspace{5pt}

\begin{NiceTabular*}{\textwidth}{@{\extracolsep{\fill}}l*{7}{c}@{}}
\toprule
\multicolumn{8}{@{}l}{\textit{Dry globular protein specific heat $c_v(298.15\,\mathrm{K})$ scaling (J/(g\,K))}} \\
Protein ($N$) & $c_v$ (20\,\AA) & \shortstack{Time\\(20\,\AA, s)} & \shortstack{Mem\\(20\,\AA, GiB)} & Sparse Mode & $c_v$ (Sparse) & \shortstack{Time\\(Sparse, s)} & \shortstack{Mem\\(Sparse, GiB)} \\
\midrule
193L (teth., 1{,}960) & 1.157 \muted{$\pm$ 0.002} & 3.8 & \na & 12\,\AA\ Block & 1.156 \muted{$\pm$ 0.002} & 5.9 & \na \\
193L (cryst., 1{,}960) & 1.340 \muted{$\pm$ 0.003} & 3.8 & 4.9 & 12\,\AA\ Block & 1.337 \muted{$\pm$ 0.002} & 6.0 & 4.7 \\
1RCH (2{,}455) & 1.186 \muted{$\pm$ 0.002} & 4.8 & 4.9 & 12\,\AA\ Block & 1.191 \muted{$\pm$ 0.002} & 7.2 & 4.7 \\
1F16 (2{,}977) & 1.245 \muted{$\pm$ 0.002} & 5.7 & 4.9 & 12\,\AA\ Block & 1.244 \muted{$\pm$ 0.002} & 8.3 & 4.8 \\
1TIM (AB) (7{,}516) & 1.189 \muted{$\pm$ 0.002} & 18.1 & 14.0 & 12\,\AA\ Block & 1.192 \muted{$\pm$ 0.001} & 24.1 & 5.0 \\
5CSC (13{,}212) & 1.186 \muted{$\pm$ 0.001} & 34.9 & 26.6 & 12\,\AA\ Block & 1.186 \muted{$\pm$ 0.001} & 44.1 & 8.1 \\
1B0P (A) (18{,}661) & 1.175 \muted{$\pm$ 0.001} & 46.3 & 34.4 & 12\,\AA\ Block & 1.177 \muted{$\pm$ 0.001} & 60.0 & 10.4 \\
1DP0 (31{,}768) & 1.162 \muted{$\pm$ 0.001} & 79.0 & 41.5 & 9\,\AA\ \acs{CSR} & 1.166 \muted{$\pm$ 0.001} & 69.1 & 10.5 \\
1XCK-7 (54{,}971) & 1.194 \muted{$\pm$ 0.001} & 198.2 & 64.5 & 9\,\AA\ \acs{CSR} & 1.199 \muted{$\pm$ 0.001} & 100.7 & 17.2 \\
\rowcolor{mintbg} 1XCK-13 (102{,}089) & \acs{OOM} & \na & \na & 9\,\AA\ \acs{CSR} & 1.198 \muted{$\pm$ 0.0003} & 219.7 & 30.9 \\
\bottomrule
\end{NiceTabular*}

\vspace{5pt}

\begin{tabular*}{\textwidth}{@{\extracolsep{\fill}}l*{7}{c}@{}}
\toprule
\multicolumn{8}{@{}l}{\textit{Periodic molecular crystals (supercell atoms $N$, $n_{\mathrm{neg}}=0$, molar quantities in J/(mol\,K))}} \\
Crystal ($N$, $n_{\mathrm{mols}}$) & $f_{\max}$ (eV/\AA) & \acs{HIP} Time (s) & $n_{\mathrm{neg}}$ & \acs{HIP} $C_V$ & NIST $C_p$ & \acs{HIP} $S$ & NIST $S$ \\
\midrule
Naphthalene C$_{10}$H$_8$ (288, 16) & 0.0044 & 0.24 & 0 & 139.3 & 165.7 & 124.5 & 167.5 \\
Urea CH$_4$N$_2$O (432, 54) & 0.0038 & 0.33 & 0 & 76.6 & 92.8 & 77.4 & 104.6 \\
Benzene C$_6$H$_6$ (384, 32, 270\,K) & 0.0043 & 0.25 & 0 & 84.5 & 114.0 & 96.4 & \na \\
\bottomrule
\end{tabular*}
\begin{minipage}{\textwidth}
\vspace{3pt}\scriptsize
Grimme quasi-\ac{RRHO} at 298.15\,K on H100 80\,GB (solid C$_6$H$_6$ at 270\,K under 10\,\AA{} periodic boundaries). $^*$1GB1 autograd uses full-H100 timing (639.3\,s/conformer). $^\dagger$1TIM (AB) FD-\ac{SLQ} ran on a partitioned H100 slice (6{,}842\,s full-H100 equivalent), and $4{,}007\times$ compares 64-probe HIP-SLQ (17.2\,s) against full-H100 6$N$ FD (68{,}799\,s).
\end{minipage}
\end{table}

\section{Preconditioned Normal-Mode Analysis}
\label{app:large_nma}

To extract converged low-frequency normal modes on the frozen UMA-S-1.2 surface past autograd memory failure, we precondition a matrix-free Davidson eigensolver~\citep{davidson1975} using centered finite-difference \acp{HVP} ($\varepsilon = 10^{-4}$\,\AA{} max-atom scaling). Preconditioning uses a shift-invert Krylov solve over the sparse HIP-UMA-DFT Hessian at a 20\,\AA{} cutoff ($\sigma = 0.01$, Tikhonov damping $\mu = 0.005$, inner Krylov dimension 140, Olsen correction~\citep{olsen1990}, three warm-start sweeps, block size 4, tolerance $10^{-4}$).

Table~\ref{tab:large_nma} compares HIP-Davidson against UMA-S-1.2 autograd, standalone sparse \ac{HIP} diagonalization, Block-Jacobi Davidson, and unpreconditioned finite-difference Lanczos across all five proteins (438 to 7{,}516 atoms, convergence curves in Figure~\ref{fig:downstream}d). Standalone \ac{HIP} runs in seconds but introduces spurious imaginary modes and frequency errors, while Block-Jacobi preconditioning stalls above $5 \times 10^{-3}$ and unpreconditioned Lanczos fails to converge above 438 atoms. Pairing approximate \ac{HIP} curvature with UMA finite-difference \acp{HVP} converges all lowest modes across every tested protein (Table~\ref{tab:large_nma}).

\begin{table}[tbp]
\caption{Preconditioned normal-mode analysis (HIP-Davidson) versus autograd, standalone \ac{HIP}, and unpreconditioned FD-Lanczos across five proteins (438 to 7{,}516 atoms). HIP-Davidson converges the lowest $k$ frozen UMA-S-1.2 vibrational eigenpairs below $10^{-4}$ residual on every protein. It runs $4.4\times$ to $11\times$ faster than autograd below memory limits and converges up to 22{,}548 degrees of freedom where autograd runs \acl{OOM} and unpreconditioned Lanczos stalls.}
\label{tab:large_nma}
\centering\scriptsize
\setlength{\tabcolsep}{1.2pt}
\begin{NiceTabular*}{\textwidth}{@{\extracolsep{\fill}}lrrlrrrrrr@{}}
\toprule
Protein ($N$, DOFs) & $k$ & \acs{GPU} & Solver & \acsp{HVP} & Time (s) & Max Res. & \shortstack{Freq.\ \acs{MAE}\\(cm$^{-1}$)} & \shortstack{Subspace\\Ov.} & \shortstack{Speedup /\\Gain} \\
\midrule
1AMC (438, 1{,}314) & 10 & H100 & UMA-S-1.2 autograd & \na & 148 & 0 & 0 & 1.000 & $1.0\times$ \\
\rowcolor{mintbg}  &  & H100 & HIP-Davidson & 96 & 33 & $5.0\times 10^{-5}$ & 0.002 & 1.000 & $4.4\times$ autograd \\
 &  & H100 & Standalone \acs{HIP} & \na & 2.0 & $3.5\times 10^{-2}$ & 23.2 & 0.646 & 8 vs.\ 0 imag. \\
\rowcolor{mintbg}  &  & A100 & HIP-Davidson & 96 & 60 & $5.1\times 10^{-5}$ & 0.002 & 1.000 & $13.5\times$ less \acs{HVP} \\
 &  & A100 & Unprecond.\ FD-Lanczos & 1{,}300 & 626 & $6.1\times 10^{-7}$ & conv. & conv. & $13.5\times$ more \acs{HVP} \\
\midrule
1GB1 (855, 2{,}565) & 10 & A100 & UMA-S-1.2 autograd & \na & 1{,}620 & 0 & 0 & 1.000 & $1.0\times$ \\
\rowcolor{mintbg}  &  & A100 & HIP-Davidson & 117 & 144 & $8.8\times 10^{-5}$ & 0.002 & 1.000 & $11.3\times$ autograd \\
 &  & A100 & Standalone \acs{HIP} & \na & 4.0 & $7.9\times 10^{-2}$ & 25.4 & 0.536 & 6 vs.\ 1 imag. \\
 &  & A100 & Unprecond.\ FD-Lanczos & 847 & 901 & $1.1\times 10^{-2}$ & not conv. & not conv. & $131\times$ worse res. \\
\midrule
\rowcolor{mintbg} 1RCH (2{,}455, 7{,}365) & 10 & A100 & HIP-Davidson & 199 & 682 & $9.4\times 10^{-5}$ & $1.3\times 10^{-5*}$ & conv. & \acs{OOM} \muted{($1.3\times$)} \\
 &  & A100 & Standalone \acs{HIP} & \na & 19 & $3.5\times 10^{-2}$ & 15.6 & 0.334 & 8 vs.\ 2 imag. \\
 &  & A100 & Unprecond.\ FD-Lanczos & 375 & 1{,}203 & $7.2\times 10^{-2}$ & not conv. & not conv. & $765\times$ worse res. \\
\midrule
\rowcolor{mintbg} 1F16 (2{,}977, 8{,}931) & 10 & A100 & HIP-Davidson & 189 & 787 & $9.7\times 10^{-5}$ & $8.8\times 10^{-6*}$ & conv. & \acs{OOM} \muted{($1.5\times$)} \\
 &  & A100 & Standalone \acs{HIP} & \na & 28 & $4.0\times 10^{-2}$ & 17.0 & 0.591 & 10 vs.\ 2 imag. \\
 &  & A100 & Unprecond.\ FD-Lanczos & 309 & 1{,}201 & $1.1\times 10^{-1}$ & not conv. & not conv. & $1{,}115\times$ worse res. \\
\midrule
\rowcolor{mintbg} 1TIM (AB) (7{,}516, 22{,}548) & 8 & A100 & HIP-Davidson & 247 & 2{,}756 & $9.8\times 10^{-5}$ & $2.4\times 10^{-6*}$ & conv. & $1.1\%^\dagger$ \muted{($3.8\times$ \acs{OOM})} \\
 &  & A100 & Standalone \acs{HIP} & \na & 61 & $3.7\times 10^{-2}$ & 11.0 & 0.279 & 5 vs.\ 1 imag. \\
 &  & A100 & Unprecond.\ FD-Lanczos & 142 & 1{,}502 & $3.0\times 10^{-1}$ & not conv. & not conv. & $3{,}085\times$ worse res. \\
\bottomrule
\end{NiceTabular*}
\begin{minipage}{\textwidth}
\vspace{3pt}\scriptsize
HIP-Davidson pairs matrix-free UMA-S-1.2 FD-\acp{HVP} with a sparse 20\,\AA{} HIP-UMA-DFT shift-invert Krylov preconditioner (Appendix~\ref{app:large_nma}). $^*$Maximum finite-difference audit error across five modes. $^\dagger$247 \acp{HVP} out of 22{,}542 vibrational degrees of freedom (1.10\%).
\end{minipage}
\end{table}

\end{document}